\documentclass[11pt]{article}
\usepackage{mydef2col}
\usepackage{markArticle}
\usepackage{tikz}

\title{Spectral pricing of Parisian options under piecewise-constant local volatility}

\shorttitle{Parisian options under piecewise-constant local volatility}

\author{
    \authorstyle{ Andrey Itkin}
    \newline \newline
    \institution{FRE Department, Tandon School of Engineering, New York University, email: \url{aitkin@nyu.edu}} \\
}

\graphicspath{{figs/}}

\date{\vspace{-2.\baselineskip}\today}

\begin{document}

\maketitle

\lettrineabstract{We develop spectral methods for pricing cumulative and consecutive European Parisian options under local volatility that is piecewise constant in price and time. Exploiting the layered structure of the diffusion, we propose two constructions. For cumulative contracts, Fourier transformation in occupation time combined with multidomain Chebyshev approximation reduces the pricing problem to a family of one-dimensional problems with banded spatial systems. For consecutive contracts, spectral representations of first-passage probabilities yield a scalar Volterra equation for the barrier value. We establish a comparison principle and, for zero drift, prove well-posedness of the equation and identify its unique solution with the probabilistic barrier value. We characterize the leading square-root term at the onset of possible knockout and establish regularity of the residual. A numerical scheme treating the weakly singular kernel exhibits approximately second-order temporal convergence. Both pricing constructions accommodate nonzero drift and permit computational reuse across strikes, Parisian durations and maturities. Comparisons with finite-difference and continuous-time Markov chain implementations demonstrate the competitiveness of the cumulative method and substantial computational advantages for consecutive contracts at comparable accuracy.}

%
%

\section{Introduction} \label{sec:intro}

Parisian options modify the knock-in or knock-out provision of a barrier option by requiring the underlying price to spend a prescribed time on one side of the monitoring barrier. The contract is therefore less sensitive to a brief passage through the barrier than a continuously monitored standard barrier option. There are two principal conventions. A consecutive Parisian contract records the duration of the current uninterrupted excursion beyond the barrier and resets its clock when the price returns to the barrier. A cumulative Parisian contract, also called a Parasian option, records the total time spent beyond the barrier, including visits separated by returns. The distinction matters for valuation and hedging. A price path that crosses the barrier repeatedly may trigger the cumulative contract without ever triggering the consecutive contract. Cumulative monitoring limits total exposure to an adverse price region, whereas consecutive monitoring allows the exposure allowance to be restored after a recovery. For European exercise, the activation condition determines whether the terminal payoff is delivered.

The original probabilistic approach to consecutive Parisian options was developed in \cite{ChesneyJeanblancYor1997}. Under geometric Brownian motion, excursion theory and a change of measure give Laplace-transform representations of the stopping-time distribution and the option price. Subsequent work has addressed the numerical inversion of these transforms, \cite{BernardLeCourtoisQuittardPinon2005}, and derived recursive formulas for the density of the one-sided Parisian stopping time, \cite{DassiosLim2013}. Related transforms describe contracts with two Parisian barriers, \cite{AnderluhVanDerWeide2009}, and contracts combining Parisian and ordinary hitting conditions, \cite{DassiosZhang2016}. These results are particularly useful as analytical benchmarks. Their derivations exploit the structure of Brownian excursions, often after a transformation of the underlying process. Under a volatility surface that varies with both price and calendar time, excursion distributions depend on the time at which the excursion begins as well as its duration. The convolution structure of the time-homogeneous problem is then generally lost.

Cumulative contracts belong to the broader class of occupation-time derivatives. The Feynman--Kac representation for claims depending jointly on the occupation time and terminal price is studied in \cite{Hugonnier1999}. Step options with a payoff reduced according to the accumulated occupation time are considered in \cite{Linetsky1999}, and analytical formulas for cumulative Parisian options are derived in \cite{Moraux2002}. Unlike the excursion duration, occupation time is an additive functional of the underlying process. Its transform can be propagated using a diffusion operator with a piecewise constant multiplication term. This observation provides a natural connection between cumulative Parisian pricing and the valuation of nonlinear range accruals, \cite{Itkin2026NRA}. For a Parisian option, however, the occupation-time threshold acts on a terminal payoff that is itself a function of the price. The required transform must therefore retain the dependence between the terminal price and the occupation time.

An alternative to excursion theory is to augment the price state with the occupation time or the excursion age and formulate the pricing problem as a system of partial differential equations. The finite-difference construction of \cite{HaberSchonbucherWilmott1999} treats the two clock conventions through their respective pricing and transmission conditions. A trinomial lattice is developed in \cite{AvellanedaWu1999}, while \citet{VetzalForsyth1999} consider discretely monitored Parisian and delayed-barrier contracts. More recently, \citet{WuWu2026} extend binomial and trinomial trees by retaining a vector of option values at each price node to represent the possible clock states, including for American exercise. Such methods are flexible with respect to the volatility and contract specification. For continuous monitoring, the additional clock variable requires either a discretization or an analytical reduction of the augmented equation. In Monte Carlo simulation, crossings between observation times must also be accounted for to avoid a monitoring bias. \citet{ZhuChen2013} reduce the Black--Scholes pricing systems using the shape of the pricing domain. For consecutive contracts they combine Laplace transforms with a moving-window construction, whereas the cumulative case is handled by a double Laplace transform. This work illustrates why the same reduction cannot generally be used for the two clocks, and motivates treating them separately even under a common model for the underlying price.

\citet{ZhangLi2023} approximate a general one-dimensional Markov process by a continuous-time Markov chain (CTMC), derive stopping-time and pricing formulas for the approximating process and analyze convergence as the chain grid is refined. Their analysis provides guidance on spatial grid design. The approach is not limited to constant-volatility diffusions. In \cite{LiuYangZhang2026}, CTMC approximation is extended to American Parisian options under general time-inhomogeneous Markov models. For the knock-in problem, conditioning on the Parisian stopping time reduces the subsequent valuation to American options with different remaining maturities. For knock-out contracts, the excursion age is retained as a state variable and the authors solve a sequence of variational inequalities. These methods cover a substantially broader class of dynamics and exercise provisions than we consider here. Our objective is different. We restrict the underlying to a layered diffusion and European exercise in order to exploit its spatial structure and reduce the cost of repeated valuation. Since a nearest-neighbor chain has a tridiagonal generator, CTMC is also a particularly relevant computational benchmark for the proposed spectral methods.

An interface-aligned spectral approach to cumulative Parisian options is developed in \cite{PindzaMoutsinga2026}. The authors place the strike and monitoring barrier at element interfaces, discretize the diffusion using a multidomain Chebyshev integral-tau method and advance the price and occupation-time variables by operator splitting. In the occupation direction, transport reduces to a shift of grid indices. The resulting spatial linear systems have a bordered-banded structure. This is closely related to our use of local polynomial approximations, but the treatment of path dependence is different. We transform the occupation variable before discretizing the spatial operator. Thus the shifted equations depend on price alone, with the occupation indicator entering as a frequency-dependent multiplication term. The choice between the two constructions involves a trade-off. The transform method avoids an occupation-time mesh and allows different thresholds to be priced from a common set of transforms, while a direct splitting method avoids the repeated solution of frequency-dependent systems. Neither advantage alone determines which method is faster.

Here the local volatility is piecewise constant in both price and time. The use of multilayer representations for solving parabolic equations in mathematical finance was developed in \cite{ItkinLiptonMuraveyMulti}, with applications to barrier option pricing and the Dupire equation. Piecewise-flat local volatility specifications have also been considered in the context of vanilla option calibration, \cite{LiptonSepp2011}. We use the specification of \cite{ItkinMuravey2026, Itkin2026NRA, ItkinMuraveyAsian2026}, which permits the level, skew and term structure of volatility to be represented through the volatility values assigned to the spatial layers in each time bucket. Each time interval over which these values remain fixed is called a time bucket. A fixed monitoring barrier may be inserted as an additional spatial interface without changing the diffusion. A nonzero drift arising from interest and dividend rates can be included without moving the contractual barriers or the volatility interfaces. This is important for spot-defined path-dependent options because a change to forward coordinates would generally change the spatial interfaces and the monitoring condition.

For cumulative Parisian options, additivity of occupation time gives a direct probabilistic reduction. The payoff-weighted occupation-time measure retains the dependence between the terminal payoff and the occupation time, while its Fourier transform satisfies a family of one-dimensional Feynman--Kac equations. We characterize its endpoint masses through killed diffusion propagators and justify filtered cosine inversion for finite residual measures at continuity points of their distribution functions. This representation is independent of the spatial approximation.

The layered coefficients permit the transformed equation to be approximated separately on intervals bounded by volatility interfaces, the monitoring barrier and the terminal-payoff kinks. Matching the values and first derivatives gives a banded system, in contrast to the dense matrices arising from a global Galerkin projection of the discontinuous occupation indicator. Time propagation uses the partial-fraction form of a subdiagonal Pad\'e approximation, related to the rational time-stepping constructions of \cite{KhaliqVossYousuf2007}. Prices are recovered using the Fourier-cosine principle of \cite{FangOosterlee2008}. The global Galerkin construction provides an alternative spatial approximation and allows the effects of spatial discretization and exponential evaluation to be distinguished.

For consecutive contracts, the reset condition at the monitoring barrier requires a different probabilistic reduction. Conditioning on the first return to the barrier represents the value on each side in terms of killed diffusion propagators and a single unknown function, the barrier value. The propagators are composed across calendar buckets using the spectral representation of \cite{ItkinMuravey2026}, so an excursion may span several changes in volatility. Integration by parts before taking the inward derivatives at the barrier yields a scalar backward Volterra equation whose kernels have an integrable inverse-square-root singularity. This equation, together with its terminal history, is the analytical basis of the consecutive pricing construction. Its singularity structure motivates subtraction of the leading terms in the barrier value and the use of piecewise-quadratic product integration. For nonzero drift, a smooth conjugation and bucketwise harmonic lifting improve the approximation of the boundary derivatives.

The main analytical objective is to characterize these two reductions under a common time-dependent diffusion model, including the transmission conditions at volatility interfaces. For the cumulative problem we justify inversion of the payoff-weighted occupation measure. For the consecutive problem we establish uniform first-passage kernel estimates across calendar buckets and a comparison principle for the continuous barrier equation in a specified class of barrier values. In the driftless case, an exact representation through Brownian motion in a strip gives an exponentially small remainder in the local half-line kernel approximation. Abel inversion on short calendar intervals then gives a constructive existence and regularity argument. A probabilistic maximum principle based on exits from small neighborhoods of the barrier identifies the unique solution with the option value, without assuming regularity of that value in advance. We also characterize the leading square-root term at the onset of possible knockout and establish H\"older regularity after its subtraction.

The numerical constructions exploit these analytical properties. We characterize the differential part of the constrained collocation pencil and establish a discrete maximum principle and conditional convergence estimates for linear product integration with exact kernels. The regularity hypothesis of the latter is satisfied for zero drift when the terminal history is sufficiently regular. We investigate the higher-order discretizations numerically and compare the cost of pricing individual options and surfaces of strikes, durations and maturities. The multidomain construction reduces the cost of global Galerkin propagation and is competitive with our FD and CTMC implementations. The spectral--Volterra method achieves substantial computational savings for consecutive contracts in the tested configurations. The experiments also cover nonzero drift and different locations of the monitoring barrier and initial price. Extending the continuous well-posedness analysis to nonzero drift and establishing uniform stability and convergence of the higher-order discretizations remain open.

The rest of the paper is organized as follows. \Cref{sec:model} introduces the model and the Parisian contracts. \Cref{sec:spectral} presents the layered diffusion propagators and their spectral representation. \Cref{sec:cumulative} develops the occupation-time transform, cosine inversion and multidomain Chebyshev--Pad\'e propagation for cumulative contracts. \Cref{sec:consecutive} derives the first-passage representation, the barrier integral equation and its numerical solution for consecutive contracts, and proves well-posedness of the barrier equation for zero drift. \Cref{sec:numerics} discusses computational cost and reports the numerical experiments and \cref{sec:conclusion} concludes. \Cref{app:krylov} gives the alternative global Galerkin construction, rational Krylov propagation and the associated numerical comparisons. \Cref{app:wellposed} contains the proofs of the results on well-posedness.

\section{Model and contracts} \label{sec:model}

Let $B_- < B_+$ be absorbing barriers and $D = (B_-, B_+)$ the price interval. The outer barriers may be contractual or artificial. Fix a partition $B_- = Y_0 < Y_1 < \dots < Y_N = B_+$ of the price interval and a partition $0 = t_0 < t_1 < \dots < t_K = T$ of the time interval. Write $\Delta t_k = t_k - t_{k - 1}$ for the length of bucket $k$. Under the pricing measure the underlying follows
\begin{equation} \label{eq:sde}
\dd S_t = b_k(S_t) \, \dd t + \varsigma_k(S_t) \, \dd W_t, \qquad t \in (t_{k - 1}, t_k),
\end{equation}
where $W_t$ is a standard Brownian motion, $S_0 = S_* \in D$ and
\begin{equation} \label{eq:tiles}
\varsigma_k(s) = \varsigma_{i,k}, \qquad s \in (Y_{i - 1}, Y_i), \qquad 0 < \underline{\varsigma} \le \varsigma_{i,k} \le \overline{\varsigma} < \infty.
\end{equation}
The local volatility is expressed in price units. The drift $b_k$ is bounded, continuous and piecewise continuously differentiable on the closed price interval. For a spot price with deterministic interest and dividend rates that are constant within each bucket, $b_k(s) = (r_k - q_k) s$. The driftless model describes, for example, a spot whose interest and dividend rates coincide, or a fixed-maturity forward under deterministic rates. We use the usual nonsticky diffusion without a local-time term at the volatility interfaces. In particular, backward solutions have continuous values and first derivatives there.

Let $\tau_D = \inf\{t \ge 0 : S_t \notin D\}$ be the outer exit time. A constant monitoring barrier $B \in D$ defines the two subintervals
\[
D^- = (B_-, B), \qquad D^+ = (B, B_+).
\]
We consider down-and-out contracts first. The up-and-out construction follows by interchanging the two sides of $B$. If $B$ lies inside a volatility layer, that layer is subdivided at $B$ without changing its volatility. This does not change the underlying diffusion. In particular, the monitoring barrier is not an absorbing barrier for the original process.

Let $g$ be a bounded, continuous and piecewise smooth terminal payoff on $D$. A European Call and Put with strike $K_S$ have $g(s) = (s - K_S)^+$ and $g(s) = (K_S - s)^+$, respectively. The payoff is bounded on the truncated domain. The interest rate is deterministic, and we denote the discount factor by $P(0,T) = \exp(-\int_0^T r(u) \, \dd u)$. All intermediate value functions in the paper are undiscounted expectations of the payoff at the same maturity $T$. This convention avoids introducing discount terms into the intermediate equations.

\subsection{Cumulative and consecutive clocks}

The cumulative occupation time below $B$ is
\begin{equation} \label{eq:cumclock}
A_t = \int_0^t \one_{\{S_u < B\}} \, \dd u.
\end{equation}
With a prescribed duration $\ell > 0$, the cumulative Parisian stopping time is $\tau_{\mathrm{cum}} = \inf\{t \ge 0 : A_t \ge \ell\}$. For an option initiated with a zero clock, monotonicity of $A_t$ gives the down-and-out price
\begin{equation} \label{eq:cumprice}
V_{\mathrm{cum}} = P(0,T) \, \EE\left[g(S_T) \, \one_{\{\tau_D > T\}} \, \one_{\{A_T < \ell\}}\right].
\end{equation}

\begin{figure}[!htb]
\centering
\includegraphics[width=0.87\textwidth]{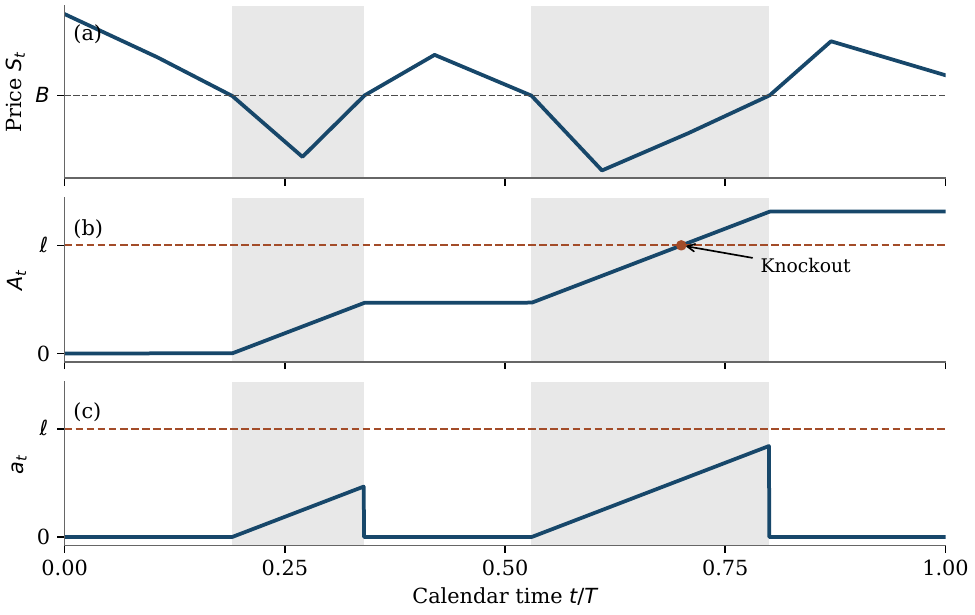}
\caption{Schematic price path and its two Parisian clocks. The cumulative clock retains its attained value above $B$, while the consecutive clock resets at each return to $B$. In this example the cumulative clock reaches $\ell$ but the consecutive clock does not. The clocks are displayed without stopping the path at knockout.}
\label{fig:clocks}
\end{figure}

For the consecutive contract, assume for the moment that the initial clock is zero. Define the excursion age
\begin{equation} \label{eq:age}
a_t = \begin{cases}
t - \sup\big(\{u \in [0,t] : S_u \ge B\} \cup \{0\}\big), & S_t < B, \\
0, & S_t \ge B.
\end{cases}
\end{equation}
The consecutive Parisian stopping time and down-and-out price are
\begin{equation} \label{eq:conprice}
\tau_{\mathrm{con}} = \inf\{t \ge 0 : a_t \ge \ell\}, \qquad
V_{\mathrm{con}} = P(0,T) \, \EE\left[g(S_T) \, \one_{\{\tau_D > T\}} \, \one_{\{\tau_{\mathrm{con}} > T\}}\right].
\end{equation}
The stopping-time definitions are used with knockout at the threshold, including at maturity. For a continuous nonsticky diffusion the distinction between an excursion ending exactly at the prescribed duration and one exceeding it has probability zero, apart from deterministic initial-clock conventions. We also consider valuation of a live consecutive contract with nonzero initial age below $B$. \Cref{fig:clocks} illustrates the distinction between the two clocks.

For either clock the corresponding European down-and-in price with the same payoff and no rebate is obtained by subtracting the down-and-out price from
\begin{equation} \label{eq:vanilla}
V_D = P(0,T) \, \EE\left[g(S_T) \, \one_{\{\tau_D > T\}}\right].
\end{equation}
The outer barriers remain in force for both the in and the out contract. For nonnegative $g$ and the same initial clock equal to zero, a consecutive excursion of length $\ell$ implies at least $\ell$ units of cumulative occupation. Hence
\begin{equation} \label{eq:ordering}
0 \le V_{\mathrm{cum}} \le V_{\mathrm{con}} \le V_D.
\end{equation}
Both out prices are nondecreasing in $\ell$. These inequalities also serve as numerical checks. If the outer barriers are artificial, the error relative to the unrestricted model is bounded above, for a nonnegative payoff, by $P(0,T) \EE[g(S_T) \one_{\{\tau_D \le T\}}]$, provided the unrestricted diffusion agrees with \eqref{eq:sde} inside $D$. Exit probability alone does not bound the truncation error for an unbounded payoff.

\FloatBarrier

\section{Spectral representation of the diffusion propagators} \label{sec:spectral}

The spatial construction is common to both Parisian clocks. We first describe it on an interval $\Omega$ which is one of $D$, $D^-$ or $D^+$. In this section both endpoints of $\Omega$ absorb. Write $G_k f = \frac{1}{2} \varsigma_k^2 f''$ for the driftless diffusion operator and $\mathcal{L}_k f = G_k f + b_k f'$ for the full operator. At interior breakpoints, functions in the operator domain and their first derivatives are continuous. On $\Omega$ define the speed measure of the driftless diffusion by
\[
m_k(\dd s) = \frac{2}{\varsigma_k^2(s)} \, \dd s.
\]
The operator $G_k$ is self-adjoint in $L^2(\Omega,m_k)$. Its eigenpairs satisfy
\begin{equation} \label{eq:eigenproblem}
G_k e_n^{(k,\Omega)} = -\mu_n^{(k,\Omega)} e_n^{(k,\Omega)}, \qquad
\int_\Omega e_m^{(k,\Omega)}(s) e_n^{(k,\Omega)}(s) \, m_k(\dd s) = \delta_{mn}.
\end{equation}
The eigenvalues are positive and ordered increasingly. Within a layer, the eigenfunctions solve $e_n'' + (2 \mu_n / \varsigma_{i,k}^2) e_n = 0$ and are combinations of sines and cosines. Matching the values and first derivatives at the breakpoints and imposing the endpoint conditions determines the spectrum. The layered construction is given in \cite{ItkinMuravey2026}. For completeness, propagation of the pair $(e,e')^\top$ across a layer of width $d_i$ is given by
\begin{equation} \label{eq:layertransfer}
\begin{pmatrix}e(Y_i) \\ e'(Y_i)\end{pmatrix} =
\begin{pmatrix}
\cos(\omega_i d_i) & \sin(\omega_i d_i) / \omega_i \\
-\omega_i \sin(\omega_i d_i) & \cos(\omega_i d_i)
\end{pmatrix}
\begin{pmatrix}e(Y_{i - 1}) \\ e'(Y_{i - 1})\end{pmatrix}, \qquad
\omega_i = \frac{\sqrt{2 \mu}}{\varsigma_{i,k}}.
\end{equation}
Starting with zero value and unit derivative at the left endpoint, the eigenvalues are the zeros of the resulting value at the right endpoint. The eigenfunctions are then normalized in $L^2(\Omega,m_k)$.

\subsection{Galerkin projection and change of basis}

For a real bounded integrand $c(s)$ consider the transformed operator $\mathcal{L}_k + \iu \xi c(s)$, where $\xi \in \mathbb{R}$. Retain the first $M$ eigenfunctions on $\Omega$. Suppress $\Omega$ in the matrix notation when no ambiguity is possible. Define
\begin{align}
\Lambda_k &= \operatorname{diag}(\mu_1^{(k,\Omega)}, \dots, \mu_M^{(k,\Omega)}), \nonumber \\
(D_k)_{mn} &= \int_\Omega e_m^{(k,\Omega)}(s) \, b_k(s) \, e_n^{(k,\Omega)\prime}(s) \, m_k(\dd s), \label{eq:driftmatrix} \\
(C_k[c])_{mn} &= \int_\Omega e_m^{(k,\Omega)}(s) \, c(s) \, e_n^{(k,\Omega)}(s) \, m_k(\dd s). \label{eq:cmatrix}
\end{align}
Projection of the backward evolution in elapsed time onto the diffusion eigenbasis gives the coefficient equation
\begin{equation} \label{eq:matrixgenerator}
\frac{\dd z}{\dd \theta} = H_k(\xi) z, \qquad H_k(\xi) = -\Lambda_k + D_k + \iu \xi C_k[c].
\end{equation}
For $0 \le \theta \le \Delta t_k$, the coefficient vector is propagated by $E_k(\theta,\xi) = e^{\theta H_k(\xi)}$. In the absence of drift and with $\xi = 0$, the matrix is diagonal. For linear drift and piecewise-constant $c$, the integrals in \eqref{eq:driftmatrix} and \eqref{eq:cmatrix} involve only trigonometric functions and polynomials and can be evaluated layer by layer.

The transfer matrix at $t_k$ is
\begin{equation} \label{eq:transfer}
(R_k)_{mn} = \int_\Omega e_m^{(k,\Omega)}(s) e_n^{(k + 1,\Omega)}(s) \, m_k(\dd s).
\end{equation}
It re-expands a function represented in the basis of bucket $k + 1$ in the basis of bucket $k$. The measure in this integral is that of the receiving bucket. Let $P^\Omega_{t,u}$ be the undiscounted diffusion propagator killed at the endpoints of $\Omega$. Thus, if $\tau_\Omega^{(t)}$ denotes the first exit from $\Omega$ after time $t$,
\[
[P^\Omega_{t,u} f](s) = \EE_{t,s}\left[f(S_u) \, \one_{\{\tau_\Omega^{(t)} > u\}}\right].
\]
For $t < u$, let $t$ be in bucket $k$ and $u$ in bucket $j$, taking the bucket immediately to the right of $t$ and to the left of $u$ if these times are bucket endpoints. Set $c = 0$ and abbreviate $E_k(\theta,0)$ by $E_k(\theta)$. The coefficient matrix for propagation from $u$ to $t$ is
\begin{equation} \label{eq:multi}
\mathcal{E}_{t,u}^\Omega = \begin{cases}
E_k(u - t), & j = k, \\
E_k(t_k - t) R_k E_{k + 1}(\Delta t_{k + 1}) R_{k + 1} \cdots R_{j - 1} E_j(u - t_{j - 1}), & j > k.
\end{cases}
\end{equation}
The exact propagator is the composition of the corresponding killed diffusion semigroups. Equation \eqref{eq:multi} is its approximation in the truncated bases. Define the column $\boldsymbol{e}_k^\Omega(s)$ of retained eigenfunctions and the terminal coefficient vector $\boldsymbol{f}_j^\Omega$, with entries $\int_\Omega e_n^{(j,\Omega)} f \, m_j(\dd s)$. Then
\begin{equation} \label{eq:eval}
[P^\Omega_{t,u} f](s) \simeq \boldsymbol{e}_k^\Omega(s)^\top \mathcal{E}_{t,u}^\Omega \boldsymbol{f}_j^\Omega.
\end{equation}
In particular, the consecutive Parisian construction will require propagation between arbitrary times, not only between bucket endpoints. The two partial-bucket factors in \eqref{eq:multi} account for this requirement. The transfer matrices and full-bucket exponentials can be precomputed.

\section{Cumulative Parisian options} \label{sec:cumulative}

The valuation of a cumulative Parisian option requires information about the joint distribution of the terminal asset price and the occupation time below the monitoring barrier. For a given terminal payoff, however, it is sufficient to determine the distribution of the occupation time weighted by this payoff. We derive a Fourier representation of the resulting measure, which reduces the pricing problem to a family of one-dimensional parabolic equations. The layered structure of the diffusion is then exploited to construct an efficient spectral approximation of their solutions. The option price is recovered by cosine inversion.

\subsection{Fourier representation of the cumulative Parisian price}

To represent the cumulative Parisian price in \eqref{eq:cumprice}, introduce the payoff-weighted occupation-time measure
\[
\nu_g(U) = \EE\left[g(S_T) \, \one_{\{\tau_D > T\}} \, \one_{\{A_T \in U\}}\right],
\]
where $U$ is a Borel subset of $\mathbb{R}$. The measure is supported on $[0,T]$ and is nonnegative for a nonnegative terminal payoff $g$. In terms of this measure, the option price is
\[
V_{\mathrm{cum}} = P(0,T) \, \nu_g([0,\ell)).
\]
Thus, for a given payoff $g$, the same measure determines the prices of contracts with different Parisian durations $\ell$.

Define the Fourier transform of $\nu_g$ by
\begin{equation} \label{eq:weightedcf}
\Phi_g(\xi) = \int_{[0,T]} e^{\iu \xi a} \, \nu_g(\dd a) = \EE\left[e^{\iu \xi A_T} g(S_T) \, \one_{\{\tau_D > T\}}\right].
\end{equation}
In particular, $\Phi_g(0) = V_D / P(0,T)$.

To derive an equation for $\Phi_g(\xi)$, let $c(s) = \one_{\{s < B\}}$. Within time bucket $k$, the backward generator of the augmented process $(S_t,A_t)$ is $\mathcal{L}_k + c(s) \partial_a$. Since the coefficients of this operator are independent of $a$, the backward solution with terminal condition $e^{\iu \xi a} g(s)$ admits the representation $e^{\iu \xi a} w(t,s;\xi)$, where
\[
w_t + \mathcal{L}_k w + \iu \xi c(s) w = 0, \qquad w(T,s;\xi) = g(s).
\]
The function $w$ satisfies homogeneous Dirichlet conditions at the outer barriers, while $w$ and its first spatial derivative are continuous across the volatility interfaces and the monitoring barrier for $t < T$. The solution is continuous in time at the bucket boundaries. By the Feynman--Kac formula, $\Phi_g(\xi) = w(0,S_*;\xi)$.

Consequently, the computation of the occupation-time measure reduces to solving a one-dimensional backward equation for each Fourier frequency. The option price can then be recovered from the transform as described below.

\subsection{Endpoint masses and cosine inversion}

The measure $\nu_g$ can have point masses at $0$ and $T$. They represent paths that remain on one side of the monitoring barrier for the entire life of the option. Let $p_0(g)$ and $p_T(g)$ denote their respective masses.

\begin{proposition}[Endpoint masses and occupation-time inversion] \label{prop:cos}
For the regular diffusion of \cref{sec:model} and bounded nonnegative $g$, the endpoint masses are
\begin{equation} \label{eq:atoms}
p_0(g) = \begin{cases}[P^{D^+}_{0,T} g](S_*), & S_* > B, \\ 0, & S_* \le B,\end{cases}
\qquad
p_T(g) = \begin{cases}[P^{D^-}_{0,T} g](S_*), & S_* < B, \\ 0, & S_* \ge B.\end{cases}
\end{equation}
Remove these point masses by setting
\begin{equation} \label{eq:rescf}
\widetilde{\Phi}_g(\xi) = \Phi_g(\xi) - p_0(g) - p_T(g) e^{\iu \xi T}.
\end{equation}
Let $c_n(g) = \operatorname{Re}\widetilde{\Phi}_g(n \pi / T)$ for $n \ge 0$. These are the cosine moments of the remaining measure on $[0,T]$. For $0 < \ell < T$, define the truncated cosine approximation by
\begin{equation} \label{eq:cosprice}
V_F/P(0,T) = p_0(g) + \frac{\ell}{T} c_0(g) + \frac{2}{\pi} \sum_{n = 1}^F \frac{c_n(g)}{n} \sin\left(\frac{n \pi \ell}{T}\right).
\end{equation}
If the remaining measure has an $L^2(0,T)$ density, then $V_F \to V_{\mathrm{cum}}$. For an arbitrary finite remaining measure, Fej\'er weighting of the nonconstant terms, with weights $1 - n / (F + 1)$, gives convergence at every continuity point of its distribution function. At an interior point mass it gives the midpoint of the jump instead. For $\ell = T$ the exact price is $P(0,T)(\Phi_g(0) - p_T(g))$, and for $\ell > T$ it is $V_D$.
\end{proposition}

\begin{proof}
Indeed, a path started strictly on one side accumulates no occupation on the other side before its first hit of $B$. After a hit strictly before $T$, a nonsticky, nondegenerate diffusion visits both sides immediately and spends positive time on each side. Hitting exactly at $T$ has probability zero. Starting at $B$ gives neither endpoint mass. The two probabilities weighted by the payoff in \eqref{eq:atoms} are evaluated by the killed propagators, with no Fourier inversion.
The cosine moments of the residual measure are the real parts of \eqref{eq:rescf}. If it has an $L^2$ density, its cosine series converges in $L^2$ and integration against the indicator of $[0,\ell)$ yields \eqref{eq:cosprice} in the limit. For a finite measure, extend the measure evenly to the circle of length $2T$, assigning half of each mass to each reflected location. Fej\'er convolution is a positive approximate identity. Integration over $(-\ell,\ell)$ converges to the measure of this interval when neither endpoint carries mass, and gives half weight to point masses at its endpoints otherwise. This gives the asserted limit and explains why a strict threshold at a point mass requires the left limit rather than the midpoint. The two endpoint cases follow directly from \eqref{eq:cumprice}.
\end{proof}

Following \cite{FangOosterlee2008}, we refer to the cosine inversion \eqref{eq:cosprice} and its filtered form below as the COS method. The discontinuity of the Parisian payoff as a function of the clock makes the coefficients of the integrated cosine series decay only algebraically. In the numerical experiments we multiply each nonzero-frequency term in \eqref{eq:cosprice} by
\begin{equation} \label{eq:cosfilter}
\omega_n = \exp\left[-36 \left(\frac{n}{F}\right)^8\right], \qquad 1 \le n \le F.
\end{equation}
The constant term and the separately evaluated endpoint masses are not filtered. The filter suppresses oscillations at finite $F$ but introduces a smoothing error. If the residual measure has an $L^2$ density, Parseval's identity, the Cauchy--Schwarz inequality and the bound $1 - \omega_n \le 36 (n/F)^8$ show that the absolute inversion error with exact moments is $O(F^{-1/2})$.

This rate does not apply to the experiments of \cref{sec:numerics}, where $S_* = B$. For Brownian motion started at the barrier, the residual density is the arcsine density $1/(\pi\sqrt{a(T - a)})$, which is not square integrable. Convergence of the filtered approximation nevertheless holds for every finite residual measure without mass at $\ell$. Write $\omega_n = \sigma(n/F)$ with $\sigma(x) = \exp(-36x^8)$, and let $\widetilde\nu_g$ be the residual measure. With exact moments, the filtered approximation divided by $P(0,T)$ equals $p_0(g) + \int_{[0,T]}\chi_F(a)\,\widetilde\nu_g(\dd a)$, where
\[
\chi_F(a) = \frac{\ell}{T} + \frac{2}{\pi}\sum_{n = 1}^F \frac{\omega_n}{n}\sin\left(\frac{n\pi\ell}{T}\right)\cos\left(\frac{n\pi a}{T}\right)
\]
is the filtered cosine series of the indicator of $[0,\ell)$. Let $\sigma_*$ be an even, infinitely differentiable function supported in $[-2,2]$ that coincides with $\sigma$ on $[-1,1]$ and decreases on $[1,2]$. Define $\chi_F^*$ as $\chi_F$ with $\omega_n$ replaced by $\sigma_*(n/F)$ for all $n \ge 1$. By Poisson summation, the periodic kernel $1 + 2\sum_{n \ge 1}\sigma_*(n/F)\cos(n\pi x/T)$ is a periodization of $F$ times a rescaled Fourier transform of $\sigma_*$, which decreases faster than any power. Its $L^1$ norm over a period is therefore bounded uniformly in $F$, and its mass outside any fixed neighborhood of zero tends to zero. Consequently $\chi_F^*$ is bounded uniformly in $F$ and converges to the indicator of $[0,\ell)$ at every $a \in [0,T]$ except $a = \ell$, where it converges to $1/2$. The terms present in $\chi_F^*$ but not in $\chi_F$ have $F < n < 2F$ and coefficients bounded by $e^{-36}$, so that $|\chi_F - \chi_F^*| \le (2/\pi)e^{-36}\ln 2$. For each fixed $a \ne \ell$, the product-to-sum identity reduces the difference to sine sums with phases $\pi(\ell \pm a)/T$. Neither phase is an integer multiple of $2\pi$ for $0 \le a \le T$ and $0 < \ell < T$. Their partial sums are bounded, and the weights $\sigma_*(n/F)/n$ are nonnegative and nonincreasing. Summation by parts therefore gives
\[
|\chi_F(a) - \chi_F^*(a)| \le C(a,\ell,T) \frac{e^{-36}}{F}, \qquad a \ne \ell.
\]
Thus $\chi_F$ is uniformly bounded and converges pointwise to the indicator of $[0,\ell)$ away from $\ell$. Dominated convergence establishes convergence of the filtered price to $V_{\mathrm{cum}}$ whenever the residual measure has no point mass at $\ell$. This argument gives no general convergence rate.

In practice, $F$ is increased independently of the spatial resolution and Pad\'e substeps. For a threshold near either endpoint, the nominal resolution $T/F$ should be small relative to $\min(\ell,T - \ell)$, and the price should be checked under further Fourier refinement. This is a resolution criterion, not an error bound.

This form of inversion is convenient for a family of Parisian durations. After the moments $c_n(g)$ have been computed, changing $\ell$ only changes the sine factors in \eqref{eq:cosprice}. For a seasoned cumulative contract whose current clock equals $a < \ell$, the same construction starting at the valuation time uses the remaining allowance $\ell - a$ and the remaining maturity in place of $T$.

\subsection{Multidomain Chebyshev resolvent and direct Pad\'e propagation} \label{sec:cheb}

One possible approach to solving the transformed equation is to use the diffusion eigenfunctions constructed in \cref{sec:spectral}. The Galerkin projection yields the matrix generator $-\Lambda_k + D_k + \iu \xi C_k$, where $C_k = C_k[c]$ is the occupation matrix defined by \eqref{eq:cmatrix} with $c(s) = \one_{\{s < B\}}$. Although shift-and-invert rational Krylov approximation reduces the cost of evaluating the action of the corresponding matrix exponential, it still requires dense factorization and orthogonalization for each time bucket and Fourier frequency. Moreover, the discontinuity of $c(s)$ at the monitoring barrier limits the convergence of the global eigenfunction expansion. The details of this construction and its numerical performance are presented in \cref{app:krylov}. We retain it as an independent spectral reference.

An alternative is to approximate the solution separately within each volatility layer and impose the matching conditions at the interfaces. This avoids a global projection of the discontinuous occupation indicator and preserves the local structure of the differential operator. We therefore introduce a spatial partition containing the volatility interfaces, the monitoring barrier and the kinks of the terminal payoffs under consideration. The partition is fixed across the time buckets and may be further refined to control the element widths.

Within each element, both the local volatility and the occupation indicator are constant, and the financial drift $b_k(s) = (r_k - q_k)s$ is smooth. This permits the use of high-order polynomial approximations within individual elements, with continuity of the solution and its first derivative imposed at their common boundaries. Unlike the multidomain approach of \cite{PindzaMoutsinga2026}, which discretizes both the price and occupation-time variables, our construction uses a mesh only in the price variable. The occupation variable is represented by a truncated set of Fourier frequencies.

Let $x_0 < \dots < x_E$ be the element boundaries, with $x_0 = B_-$ and $x_E = B_+$. On element $j$ of width $h_j = x_j - x_{j-1}$ use a polynomial of degree $p$ in the coordinate $y = 2(s - x_{j-1}) / h_j - 1$, represented by its values at the Chebyshev--Lobatto nodes $y_l = -\cos(l \pi/p), \quad l = 0,\dots,p$. Let $D^{(p)}$ be the first-order Chebyshev differentiation matrix on these nodes, \cite{Trefethen2000}. The local first and second price derivatives are evaluated by $2D^{(p)}/h_j$ and $4(D^{(p)})^2/h_j^2$, respectively.

For clarity, center the occupation term and define $\widetilde{\mathcal A}_k(\xi) = \mathcal L_k + \iu \xi(c - 1/2)$. For a time substep of length $d_k$ and a complex shift $\zeta$, consider the resolvent problem
\begin{equation} \label{eq:chebres}
[\zeta - d_k \widetilde{\mathcal A}_k(\xi)]u = f, \qquad u(B_-) = u(B_+) = 0.
\end{equation}
At interior nodes of element $j$, collocate the equation
\[
\left[\zeta - \iu \xi d_k(c_j - 1/2)\right]u
- d_k \left[\frac{\varsigma_{j,k}^2}{2}u'' + b_k(s)u'\right] = f.
\]
Here $\varsigma_{j,k}$ is the volatility of the layer containing the element. Adjacent elements share a single nodal value at their common endpoint. Instead of a differential equation at an internal endpoint, impose
\[
u'_j(x_j) - u'_{j+1}(x_j) = 0, \qquad j = 1,\dots,E-1.
\]
Continuity of $u$ is automatic from the shared endpoint value. These are the matching conditions of the original diffusion, not continuity of its second derivative. In particular, no artificial occupation reward at the barrier node is needed. Removing the two outer boundary values leaves $N_h = Ep - 1$ unknowns, with $E(p-1)$ interior differential equations and $E-1$ derivative matching equations.

Let $\mathsf E$ be the diagonal mask equal to one on differential rows and zero on matching rows. Let $\mathsf L_{k,h}(\xi)$ have the centered differential operator on differential rows and minus the derivative difference on matching rows. The discrete resolvent is
\begin{equation} \label{eq:chebpencil}
\mathsf R_k(\zeta;d_k,\xi) = [\zeta\mathsf E - d_k\mathsf L_{k,h}(\xi)]^{-1}\mathsf E.
\end{equation}
In implementation the matching rows are divided by $d_k$, which leaves the solution unchanged. The matrix has lower and upper bandwidth at most $p$ in the nodal ordering. Hence a pivoted banded factorization costs $O(N_h p^2)$ and a solve with the factors costs $O(N_h p)$. No eigenvalue decomposition or inter-bucket change of basis is needed.

\begin{proposition}[Reduction of the constrained resolvent] \label{prop:chebreduction}
Let $p \ge 2$ and all element widths be positive. Order the unknown values as $(u_I,u_C)$, where $I$ denotes the differential nodes and $C$ the interior matching nodes. The matching equations are of the form $B_{CI}u_I + B_{CC}u_C = 0$ with $B_{CC}$ invertible. Define the restriction $\Pi(u_I,u_C) = u_I$, the extension $\mathsf S u_I = (u_I,-B_{CC}^{-1}B_{CI}u_I)$ and $A_{k,h}(\xi) = \Pi \mathsf L_{k,h}(\xi) \mathsf S$. Then for every $d_k > 0$ and every shift for which $\zeta I - d_k A_{k,h}(\xi)$ is invertible,
\begin{equation} \label{eq:chebreduced}
\mathsf R_k(\zeta;d_k,\xi) = \mathsf S[\zeta I - d_k A_{k,h}(\xi)]^{-1}\Pi .
\end{equation}
In particular the pencil has a regular differential part, and the range of its resolvent satisfies all matching conditions.
\end{proposition}

\begin{proof}
Choose the sign of the matching rows as the derivative on the left minus that on the right. For the ordered Chebyshev--Lobatto nodes the right endpoint diagonal entry of $D^{(p)}$ is $d_p = (2p^2+1)/6$, the left endpoint entry is $-d_p$, and the absolute value of each opposite-endpoint entry is $1/2$. The diagonal entry in row $j$ of $B_{CC}$ is therefore $2d_p(1/h_j + 1/h_{j+1})$. The sum of the magnitudes of its off-diagonal entries is at most $1/h_j + 1/h_{j+1}$, with omitted terms at the outer boundaries. Strict diagonal dominance proves invertibility. The empty matching block when $E=1$ requires no elimination. The matching rows of \eqref{eq:chebpencil} enforce $u=\mathsf S u_I$ and the differential rows give $(\zeta I-d_k A_{k,h}(\xi))u_I=\Pi f$. This proves \eqref{eq:chebreduced}. In practice one solves the banded pencil, not the potentially dense reduced operator.
\end{proof}

\begin{figure}[!htb]
\centering
\includegraphics[width=0.93\textwidth]{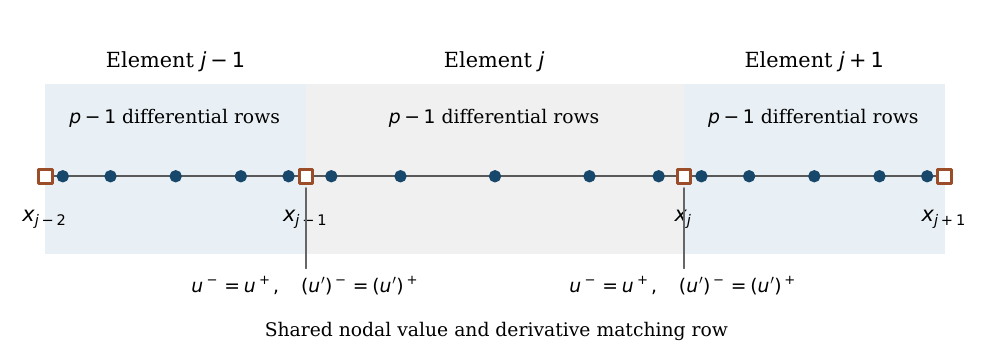}
\caption{Multidomain discretization of a shifted equation. Interior Lobatto nodes carry differential equations. At shared element boundaries the value is common to both polynomials and the first derivatives are matched. The matrix pencil retains only couplings within an element or its adjacent elements.}
\label{fig:chebmesh}
\end{figure}
The distinction between differential and matching rows is illustrated in \cref{fig:chebmesh}.

To advance in elapsed time, let $r_{a,b}(z) = P_a(z)/Q_b(z)$ be the $[a/b]$ Pad\'e approximant of the exponential, with $b=a+1$. For simple poles $\zeta_\nu$ of $Q_b$, it has the partial-fraction representation
\[
r_{a,b}(z) = \sum_{\nu=1}^b \frac{\gamma_\nu}{z-\zeta_\nu}, \qquad
\gamma_\nu = \frac{P_a(\zeta_\nu)}{Q_b'(\zeta_\nu)}.
\]
The subdiagonal approximant damps large negative eigenvalues, unlike an unscaled diagonal approximant. In the discretization with matching equations, its action is defined by the resolvent sum
\begin{equation} \label{eq:chebpade}
\mathsf V_k = -\sum_{\nu=1}^b \gamma_\nu \mathsf R_k(\zeta_\nu;d_k,\xi), \qquad
\mathsf U_k = e^{\iu \xi \Delta t_k/2} \mathsf V_k^{L_k}, \qquad d_k = \Delta t_k/L_k.
\end{equation}
By \cref{prop:chebreduction}, $\mathsf V_k = \mathsf S r_{a,b}(d_k A_{k,h})\Pi$ whenever the poles belong to the resolvent set. Since $\Pi\mathsf S = I$, its $L_k$-th power is $\mathsf S r_{a,b}(d_k A_{k,h})^{L_k}\Pi$. Thus on the matching subspace this is the Pad\'e action of the constrained spatial operator. For terminal data not satisfying derivative matching, such as a payoff with a kink at an element boundary, the first resolvent uses its values on the differential rows and enforces matching on the result. The discarded endpoint source values are not separate evolution variables. This treatment and the substep choice require numerical verification. The $A$-stability of the scalar Pad\'e approximant does not by itself imply stability of the constrained collocation scheme. The reduced matrices need not be dissipative in the Euclidean norm, and a stability estimate uniform in spatial refinement, frequency and the composition of buckets remains an open problem.

For pricing from a fixed initial price, let $v_0$ be the row that evaluates the piecewise polynomial interpolant at $S_*$. At a nodal initial price this is the corresponding coordinate row. In calendar-time order set
\begin{equation} \label{eq:chebforward}
v_k = v_{k-1}\mathsf U_k, \qquad \Phi_g(\xi,t_k) \simeq v_k g_h,
\end{equation}
where $g_h$ contains the sampled payoff values. For a transpose action on a column $v$, each shifted solve uses $\mathsf R_k^\top v = \mathsf E[\zeta\mathsf E-d_k\mathsf L_{k,h}(\xi)]^{-\top}v$. The transpose, not the Hermitian transpose, is required. The mask must be applied after the transposed solve. The same factors are reused for all $L_k$ substeps at a given bucket and frequency. The phase is restored once per bucket.

All strikes share the propagated row, provided their kinks are included in the fixed mesh. To price several maturities, retain this row at each requested bucket endpoint. On the common inversion interval $[0,T_{\max}]$, take $\xi_n = n\pi/T_{\max}$, subtract the point masses at $0$ and the actual maturity $T$ as in \eqref{eq:rescf}, and use \eqref{eq:cosprice} with $T_{\max}$ in its Fourier weights. The convergence in the Fourier cutoff must be checked also for the shorter maturities. This reuse is equally available to forward CTMC. The numerical advantage sought here is the high-order approximation within individual elements and the banded resolvent, not the reuse itself.

\section{Consecutive Parisian options} \label{sec:consecutive}

Unlike cumulative Parisian options, consecutive contracts depend on the duration of the current excursion below the monitoring barrier rather than on the total occupation time. The excursion duration increases while the asset price remains below the barrier and is reset to zero upon return to it. This resetting property suggests a different approach to pricing.

Conditioning on the first passage to the monitoring barrier expresses the option value on either side in terms of killed diffusion propagators and the unknown barrier value. Spatial transmission at the barrier then yields a scalar backward Volterra equation. We establish a comparison principle and, for zero drift, prove well-posedness and identify the solution with the probabilistic barrier value. The kernel estimates and the regularity analysis also motivate the singularity corrections used in the numerical solution.

\subsection{First-passage representation and elimination of the excursion age}

Consider a live down-and-out contract at time $t$. Above $B$, the current excursion age is zero and the undiscounted value is a function $v^+(t,s)$ of time and price. Below $B$, denote the value by $v^-(t,s,a)$ for $0 \le a < \ell$. These functions satisfy, within bucket $k$,
\begin{align} \label{eq:pdeplus}
v_t^+ + \mathcal{L}_k v^+ &= 0, && s \in D^+,  \\
v_t^- + v_a^- + \mathcal{L}_k v^- &= 0, && s \in D^-, \quad 0 \le a < \ell. \nonumber
\end{align}
At the outer barriers both values vanish. At maturity the terminal value is $g(s)$ if the contract is alive. The clock boundary is $v^-(t,s,\ell) = 0$. Return to $B$ resets the clock, so the boundary values satisfy
\begin{equation} \label{eq:barriervalue}
v^+(t,B) = v^-(t,B,a) = h(t), \qquad 0 \le a < \ell.
\end{equation}
Here $h(t)$ is the unknown value at the monitoring barrier. Since the terminal cash flow is not discounted in these functions, $h(T) = g(B)$ for a continuous payoff at $B$.

For $s \in D^\pm$, define $F^\pm(t,u;s)$ as the probability that the diffusion first exits $D^\pm$ through $B$ at or before $u$, given $S_t = s$. Exit through the outer endpoint is not included. Thus $F^\pm(t,u;s)$ is a cumulative first-passage probability, not the distribution of the Parisian stopping time. Its derivative in $u$, where it exists, is the first-passage density $f^\pm(t,u;s)$. Denote the killed diffusion propagators on $D^\pm$ by $P^\pm_{t,u}$.

Conditioning on the first exit from $D^+$ gives
\begin{equation} \label{eq:vplus}
v^+(t,s) = [P^+_{t,T} g](s) + \int_t^T h(u) \, \dd_u F^+(t,u;s).
\end{equation}
For a current price below the monitoring barrier, set $v_a = \min(t + \ell - a,T)$. Conditioning on whether return to $B$ occurs before $v_a$ gives
\begin{equation} \label{eq:vminus}
v^-(t,s,a) = \one_{\{T - t < \ell - a\}} [P^-_{t,T} g](s) + \int_t^{v_a} h(u) \, \dd_u F^-(t,u;s).
\end{equation}
The terminal term is absent if the remaining Parisian duration expires at or before maturity without a return to $B$. A first exit through the outer barrier also contributes zero. The first-passage probability in these expressions uses the full time-dependent diffusion up to the integration time $u$, even if the excursion crosses several time buckets.

Equations \eqref{eq:vplus} and \eqref{eq:vminus} already eliminate the excursion-age variable from the unknowns: only $h$ remains to be determined. Once $h$ is known, valuation at a nonzero age amounts to shortening the integration interval in \eqref{eq:vminus}. No separate evolution is required for each possible age.

\subsection{A regularized Volterra equation for the barrier value} \label{sec:volterra}

For a newly initiated excursion, the spatial transmission condition at the monitoring barrier is
\begin{equation} \label{eq:matching}
v_s^+(t,B^+) = v_s^-(t,B^-,0).
\end{equation}
This is a condition in the original price coordinate, not a flux-matching condition weighted by local variance. The nonsticky diffusion in \eqref{eq:sde} contains no local-time term, even if $B$ coincides with a volatility discontinuity. The coefficient of local time in the change-of-variable formula for a piecewise smooth value must therefore vanish.

One may also obtain \eqref{eq:matching} by conditioning on the first exit from $(B - \rho,B + \rho)$ for small $\rho > 0$, provided the barrier value is locally H\"older continuous in calendar time and excursion age, uniformly for prices near $B$, with exponent $\alpha > 1/2$ at $(t,0)$. For nonzero drift we use the condition at time levels with this regularity. Its extension to exceptional time levels requires a separate argument. For zero drift, the transmission condition before the cutoff is established in the well-posedness analysis below.

For a function $f$ vanishing at $B$ on the corresponding side, define its inward derivative by
\[
\partial_{\mathrm{in}}^+ f(B) = \lim_{x \downarrow 0} \frac{f(B + x)}{x}, \qquad
\partial_{\mathrm{in}}^- f(B) = \lim_{x \downarrow 0} \frac{f(B - x)}{x}.
\]
For nonzero boundary values subtract $f(B)$ in the numerator. With this convention \eqref{eq:matching} becomes the vanishing sum of the two inward derivatives. Define the boundary derivatives of the killed terminal-payoff propagators by
\begin{equation} \label{eq:ddef}
d_g^\pm(t,u) = \partial_{\mathrm{in}}^\pm [P^\pm_{t,u} g](B), \qquad u > t,
\end{equation}
and the kernels
\begin{equation} \label{eq:qdef}
Q^\pm(t,u) = \lim_{x \downarrow 0} \frac{1 - F^\pm(t,u;B \pm x)}{x}, \qquad u > t.
\end{equation}
The two uses of $\pm$ are consistent: the plus sign refers to the upper interval and the minus sign to the lower interval. The kernels $Q^\pm$ are nonnegative and nonincreasing in the second time argument. They are not boundary derivatives of survival probabilities alone, because an exit through the outer endpoint before $u$ also prevents return to $B$.

The following estimate controls the boundary limits even when the elapsed time crosses a bucket interface. Denote by $d_\pm>0$ the distance from $B$ to the next spatial interface or the corresponding outer endpoint and put
\[
\mathcal V^\pm(t,u) = \int_t^u \varsigma^2(w,B^\pm)\,\dd w,
\]
where $\varsigma(w,s) = \varsigma_k(s)$ in bucket $k$.

\begin{proposition}[Uniform first-passage kernel bound] \label{prop:kernelbound}
Under the assumptions of \cref{sec:model}, there are constants $c_*>0$ and $C_*<\infty$ independent of $t,u$ such that, on either side of $B$ and for $0<x<d_\pm$,
\begin{equation} \label{eq:uniformkernelbound}
0\le \frac{1-F^\pm(t,u;B\pm x)}{x}\le C_*\big(1+(u-t)^{-1/2}\big), \qquad
c_*\le Q^\pm(t,u)\le C_*\big(1+(u-t)^{-1/2}\big).
\end{equation}
Moreover, the boundary derivative exists for $u>t$, with the bucket to the right used at an initial time interface, and
\begin{equation} \label{eq:singular}
Q^\pm(t,u)=\sqrt{\frac{2}{\pi\mathcal V^\pm(t,u)}}+O(1),\qquad u\downarrow t,
\end{equation}
where the remainder is bounded uniformly across calendar buckets.
\end{proposition}

\begin{proof}
Use the distance $x$ from the monitoring barrier as the spatial coordinate on the chosen side. In the interval $(0,d_\pm)$ the volatility depends only on calendar time. Up to the first exit of this interval the deterministic variance-time change gives a unit diffusion whose drift is bounded in absolute value by $m = \max_k\|b_k\|_\infty/\underline{\varsigma}^2$. Coupling with the same Brownian motion bounds its unrestricted half-line no-return probability between those for constant drifts $-m$ and $m$, up to an error bounded by the probability of exiting the local interval through $d_\pm$ before hitting zero. More precisely, for either comparison path the same inequalities hold up to the exit time of the actual process, and on paths exiting at $d_\pm$ the indicator may be in error by at most one. This exit probability before the prescribed time is bounded by $s_m(x)/s_m(d_\pm)$, where $s_m(x) = \int_0^x e^{-2my}\,\dd y$. The bound follows by applying It\^o's formula to the increasing function $s_m$ stopped at either endpoint or the prescribed time, since its generator is nonpositive. Thus the localization error is $O(x)$ uniformly in $t,u$.

Let $\mathcal N$ denote the standard normal distribution function. For constant drift $\beta$ in variance time $v$, the half-line no-return probability is
\[
\mathcal N((x + \beta v)/\sqrt v) - e^{-2\beta x}\mathcal N((-x + \beta v)/\sqrt v).
\]
For $\beta = m$ it is bounded above by $x(\sqrt{2/(\pi v)} + 2m)$. Its derivative at zero, for either sign of $\beta$, is $\sqrt{2/(\pi v)}e^{-\beta^2 v/2} + 2\beta\mathcal N(\beta\sqrt v) = \sqrt{2/(\pi v)} + O(1)$ on the bounded variance-time interval. Using $v = \mathcal V^\pm(t,u) \ge \underline{\varsigma}^2(u - t)$ gives the upper bound and the claimed asymptotic. Existence of the boundary derivative follows from local Dirichlet parabolic regularity on the first bucket: the leading coefficient is constant in a one-sided neighborhood of $B$, the drift is locally Lipschitz, and the boundary data at $B$ are zero for $1 - F^\pm$. One can restrict to a positive time interval strictly before $u$ and before the end of that bucket, with bounded terminal data supplied by the subsequent propagation, see \cite{Lieberman1996}. The same argument applies at the left endpoint by taking the right bucket and a positive elapsed time.

For a lower bound, on the full side of length $L$ consider the increasing function $s_{-m}(x)/s_{-m}(L)$ with values zero and one at its endpoints. Its generator is nonnegative in every bucket and layer. The function and its derivative are continuous, so stopped It\^o's formula has no interface local-time term. Its stopped expectation is at least its initial value and at most the probability of not exiting through the monitoring barrier by $u$. Dividing by $x$ and taking the boundary limit gives $Q^\pm(t,u) \ge 1/s_{-m}(L)>0$.
\end{proof}

For fixed $t$ inside a bucket or at its left endpoint, \eqref{eq:singular} reduces to $Q^\pm(t,t + \theta) \sim \sqrt{2/\pi}/(\varsigma_k(B^\pm)\sqrt\theta)$. In contrast to this fixed-bucket expression, the integrated-variance form accounts for changes of volatility over the short interval. The uniform bound also controls killed propagator derivatives: for bounded $f$, $|[P^\pm_{t,u}f](B\pm x)|\le \|f\|_\infty(1 - F^\pm(t,u;B\pm x))$.

Differentiating the density $f^\pm$ with respect to the starting price at $B$ would lead to a nonintegrable singularity of order $(u - t)^{-3/2}$. To avoid it, integrate by parts in \eqref{eq:vplus} and \eqref{eq:vminus} before taking the boundary derivative. For $s$ strictly inside either subinterval, $F^\pm(t,t;s) = 0$. For an absolutely continuous $h$ and $t < v \le T$,
\begin{equation} \label{eq:integrationbyparts}
\int_t^v h(u) \, \dd_u F^\pm(t,u;s)
= h(t) - h(v) (1 - F^\pm(t,v;s)) + \int_t^v h'(u) (1 - F^\pm(t,u;s)) \, \dd u.
\end{equation}
In the limit $s \to B$ this expression tends to $h(t)$. Its inward derivative is
\begin{equation} \label{eq:boundaryderivative}
- h(v) Q^\pm(t,v) + \int_t^v h'(u) Q^\pm(t,u) \, \dd u.
\end{equation}
The interchange follows from \cref{prop:kernelbound} and dominated convergence whenever $h$ is absolutely continuous and $\int_t^v |h'(u)|(1 + (u - t)^{-1/2})\,\dd u<\infty$. This includes a derivative bounded near $t$ and integrable singularities at later time levels.

If $T - t < \ell$ and the process starts at $B$ with zero age, knockout is impossible before maturity. Thus $h(t) = [P^D_{t,T} g](B)$ for these times. The same equality holds at $t = T - \ell$ for the regular diffusion starting at $B$: an excursion of length exactly $\ell$ would have to start immediately at that time and remain below $B$ throughout, an event of probability zero. We can therefore initialize the last $\min(\ell,T)$ units of calendar time directly, without solving an integral equation there.

\begin{theorem}[Reduction to a scalar barrier equation] \label{prop:barriereq}
Suppose $0 < \ell < T$. At the time levels under consideration assume that the probabilistic barrier value $h$ is absolutely continuous on $[0,T]$, that $\int_t^T |h'(u)|(1 + (u - t)^{-1/2})\,\dd u<\infty$, and that the age-zero values satisfy \eqref{eq:matching}. For $t < T - \ell$, the barrier value satisfies the backward Volterra equation
\begin{align} \label{eq:volterra}
Q^+(t,T) h(T) + Q^-(t,t + \ell) h(t + \ell) &= d_g^+(t,T) + \int_t^T Q^+(t,u) h'(u) \, \dd u + \int_t^{t + \ell} Q^-(t,u) h'(u) \, \dd u.
\end{align}
Its terminal history is
\begin{equation} \label{eq:history}
h(t) = [P^D_{t,T} g](B), \qquad T - \ell \le t \le T.
\end{equation}
If $\ell \ge T$, the barrier value is given by \eqref{eq:history} on the entire interval, with the left endpoint replaced by zero.
\end{theorem}

\begin{proof}
For $t < T - \ell$ set $a = 0$ in \eqref{eq:vminus}. The lower terminal term vanishes, and the integration interval ends at $t + \ell$. Taking inward derivatives of \eqref{eq:vplus} and \eqref{eq:vminus} using \eqref{eq:boundaryderivative} and adding them gives
\begin{align*}
0 &= d_g^+(t,T) - Q^+(t,T) h(T) - Q^-(t,t + \ell) h(t + \ell)
+ \int_t^T Q^+(t,u) h'(u) \, \dd u + \int_t^{t + \ell} Q^-(t,u) h'(u) \, \dd u.
\end{align*}
Rearranging yields \eqref{eq:volterra}. The terminal history follows from the impossibility of completing a new excursion of the prescribed duration in the remaining time.
\end{proof}

\begin{myremark}
The equation in \cref{prop:barriereq} holds strictly before $t = T - \ell$ under the stated regularity conditions. At the cutoff the terminal history applies, and the barrier value can have a singular time derivative. The well-posedness and identification results below establish transmission before the cutoff for zero drift. Its justification at exceptional time levels for nonzero drift and convergence of the numerical boundary derivatives remain open.
\end{myremark}

For the comparison principle we use the following class of barrier values. Set $v^+(t) = T$, $v^-(t) = t + \ell$ and $q(t) = Q^+(t,T) + Q^-(t,t + \ell)$ for $t<T - \ell$. Let $\mathcal H_\ell$ consist of continuous functions on $[0,T]$ for which, at every $t<T - \ell$ and on both sides,
\[
\int_{(t,v^\pm(t)]}|h(t) - h(u)|\,(-\dd_u Q^\pm(t,u))<\infty.
\]
The nonincreasing kernels define positive Stieltjes measures. They are continuous in $u>t$, including at the bucket interfaces, because hitting the barrier at a deterministic positive elapsed time has probability zero. The uniform bound \eqref{eq:uniformkernelbound} implies that functions locally H\"older continuous with exponent greater than $1/2$ at each $t<T - \ell$ belong to $\mathcal H_\ell$, even if they have square-root singularities at $T - \ell$ or $T$.

\begin{proposition}[Comparison for the continuous barrier equation] \label{prop:barriercompare}
For $h \in \mathcal H_\ell$ define the Stieltjes operator
\begin{equation} \label{eq:stieltjesbarrier}
\mathcal B h(t)=q(t)h(t)+\sum_{\pm}\int_{(t,v^\pm(t)]}[h(t)-h(u)]\,(-\dd_u Q^\pm(t,u)).
\end{equation}
Consider solutions of $\mathcal B h = d_g^+(t,T)$ at every $t<T - \ell$, with prescribed continuous history on $[T - \ell,T]$. If $\mathcal B h_1 \le \mathcal B h_2$ and $h_1 \le h_2$ on the history, then $h_1 \le h_2$ everywhere. In particular there is at most one solution in this class. If the right-hand sides differ by at most $\varepsilon q(t)$ and the histories by at most $\varepsilon$, then $\|h_1 - h_2\|_\infty \le \varepsilon$.
\end{proposition}

\begin{proof}
For a candidate with $Q^\pm(t,u)[h(u) - h(t)]\to 0$ as $u \downarrow t$, integration by parts after subtracting $h(t)$ in \eqref{eq:volterra} gives \eqref{eq:stieltjesbarrier}. Together with the weighted absolute integrability of $h'$ used in \cref{prop:barriereq}, this justifies the equivalence. The endpoint condition holds, for example, under local H\"older continuity at $t$ with exponent greater than $1/2$. The Stieltjes equation is imposed also at exceptional time levels in the statement. If $h_1 - h_2$ had a positive maximum, it would be attained before the history. At that point all differences in the integrals in \eqref{eq:stieltjesbarrier} would be nonnegative, because $-\dd Q^\pm$ are nonnegative measures. The term $q(t)(h_1 - h_2)(t)$ would be strictly positive, contradicting the assumed inequality. For the perturbation bound apply comparison to $h_2 + \varepsilon$ and $h_2 - \varepsilon$, noting that $\mathcal B$ applied to a constant $c$ equals $c q(t)$.
\end{proof}

By \cref{prop:kernelbound}, $q(t) \ge 2c_*>0$. The comparison principle gives uniqueness in the specified class and underlies the discrete maximum principle for linear product integration. Existence and identification with the probabilistic value are established below for zero drift. For nonzero drift, the required regularity and transmission at exceptional time levels remain to be proved.

\subsection{Spectral construction of the first-passage kernels} \label{sec:kernel}

Both $d_g^\pm$ and $Q^\pm$ can be computed without differentiating a transition density twice at the absorbing barrier. For $d_g^\pm$, differentiate the initial-price factor in \eqref{eq:eval}. Let $\boldsymbol{n}_k^\pm$ be the column with entries $e_n^{(k,D^+)\prime}(B^+)$ for the upper interval and $- e_n^{(k,D^-)\prime}(B^-)$ for the lower interval. Then
\begin{equation} \label{eq:dgmatrix}
d_g^\pm(t,u) \simeq (\boldsymbol{n}_k^\pm)^\top \mathcal{E}_{t,u}^{D^\pm} \boldsymbol{g}_j^{D^\pm}.
\end{equation}
This formula involves a single spatial derivative. For short propagation times it can require many more eigenfunctions than value evaluation.

To obtain $Q^\pm$, choose the affine function $\eta^\pm$ on $D^\pm$ that is one at $B$ and zero at the corresponding outer endpoint:
\[
\eta^+(s) = \frac{B_+ - s}{B_+ - B}, \qquad \eta^-(s) = \frac{s - B_-}{B - B_-}.
\]
\begin{proposition}[First-passage probabilities from killed propagators] \label{prop:kernel}
With $\mathcal{L}(v)$ denoting the generator of the bucket containing $v$, the first-passage probability satisfies
\begin{equation} \label{eq:FfromP}
F^\pm(t,u;s) = \eta^\pm(s) - [P^\pm_{t,u} \eta^\pm](s) + \int_t^u [P^\pm_{t,v} (\mathcal{L}(v) \eta^\pm)](s) \, \dd v.
\end{equation}
Write $L_+ = B_+ - B$ and $L_- = B - B_-$. Under the assumptions of \cref{sec:model},
\begin{equation} \label{eq:QfromP}
Q^\pm(t,u) = \frac{1}{L_\pm} + \partial_{\mathrm{in}}^\pm [P^\pm_{t,u} \eta^\pm](B) - \int_t^u \partial_{\mathrm{in}}^\pm [P^\pm_{t,v} (\mathcal{L}(v) \eta^\pm)](B) \, \dd v.
\end{equation}
\end{proposition}

\begin{proof}
The affine lifts are not in the domain of the killed generator, but Dynkin's formula applies to the diffusion stopped at the first exit of $D^\pm$ or at $u$. Their second derivatives vanish. The stopped terminal value is one for exit at $B$, zero for exit at the outer endpoint and $\eta^\pm(S_u)$ otherwise. Rearranging the stopped expectation gives \eqref{eq:FfromP}. By \cref{prop:kernelbound}, the boundary difference quotients of $P^\pm_{t,v}(\mathcal L(v)\eta^\pm)$ are bounded by $C_*(1 + (v - t)^{-1/2})\sup_j\|b_j(\eta^\pm)'\|_\infty$. Hence dominated convergence justifies differentiation under the integral. Taking the negative inward derivative gives \eqref{eq:QfromP}, since $\partial_{\mathrm{in}}^\pm\eta^\pm(B) = -1/L_\pm$.
\end{proof}

Since $\eta^\pm$ is affine, $\mathcal{L}_k \eta^\pm = b_k (\eta^\pm)'$. The last integral is identically zero when the drift is zero, even if the volatility changes with time or price. The remaining term is a single spectral propagation followed by a boundary derivative. With drift, the integral is a sum of matrix integrals over the intersected buckets.

For clarity, let $A_j = -\Lambda_j + D_j$ on the chosen subinterval. For a segment $[a,b]$ contained in bucket $j$, with $t \le a < b \le u$, the integral of $P^\pm_{t,v} f_j$ over that segment is approximated by propagating from $a$ to $t$ the coefficient vector
\begin{equation} \label{eq:phi1}
\left(\int_0^{b - a} e^{\theta A_j} \, \dd \theta\right) \boldsymbol{f}_j = (b - a) \, \varphi_1((b - a) A_j) \boldsymbol{f}_j, \qquad
\varphi_1(z) = \frac{e^z - 1}{z}, \quad \varphi_1(0) = 1.
\end{equation}
Here $f_j = \mathcal L_j\eta^\pm$ is the continuous source function, while $\boldsymbol f_j$ is its projection, with entries $\int_{D^\pm} e_n^{(j,D^\pm)} f_j\,\dd m_j$. The transfer at $a$ is included if $a$ is a bucket interface. The matrix function can be evaluated by an augmented matrix exponential, without inverting $A_j$. The final inward derivative uses the vector in \eqref{eq:dgmatrix}. Thus the drift correction does not require numerical integration over an additional state variable.

Within a bucket, the driftless killed kernel relative to the speed measure has the representation
\[
p_k^\pm(\theta;s,y) = \sum_{n = 1}^\infty e^{-\mu_n^{(k,D^\pm)} \theta} e_n^{(k,D^\pm)}(s) e_n^{(k,D^\pm)}(y).
\]
The first-passage density at $B$ is the inward derivative of this kernel in its terminal spatial argument. In terms of a Lebesgue transition density the corresponding probability flux includes the factor $\varsigma_k^2(B^\pm)/2$. Equation \eqref{eq:QfromP} avoids direct evaluation of the singular double boundary derivative that results upon also differentiating with respect to $s$. It applies to time-inhomogeneous coefficients through \eqref{eq:multi}.

\subsection{Boundary-compatible propagation with drift} \label{sec:driftgauge}

The direct projection of drift in \eqref{eq:driftmatrix} is adequate for value propagation, but convergence of a boundary derivative can be considerably slower. Indeed, at an absorbing endpoint $s_a$ of a spatial interval $\Omega$, a sufficiently regular solution of the homogeneous diffusion equation satisfies
\[
\tfrac{1}{2} \varsigma_k^2(s_a) w''(s_a) + b_k(s_a) w'(s_a) = 0.
\]
Here and below endpoint coefficients are taken from inside the interval. The second derivative does not generally vanish. The trigonometric eigenfunctions of $G_k$, by contrast, have zero second derivative at that endpoint. To reduce this incompatibility, write $w = e^{-\psi_k} y$ and choose a smooth function $\psi_k$ with
\begin{equation} \label{eq:gaugeend}
\psi_k'(s_a) = b_k(s_a) / \varsigma_k^2(s_a)
\end{equation}
at both endpoints of $\Omega$. In the implementation $\psi_k'$ is the affine interpolant of these two values, with $\psi_k$ normalized to zero at the left endpoint. This choice keeps $\psi_k$ and its derivative continuous at all interior volatility interfaces. It is made separately on each of the three intervals used for the killed propagators.

Conjugation gives
\begin{equation} \label{eq:gaugeoperator}
 e^{\psi_k} \mathcal{L}_k e^{-\psi_k} y = G_k y + \beta_k y' + q_k^{\rm g} y,
\end{equation}
where
\[
\beta_k = b_k - \varsigma_k^2 \psi_k', \qquad
q_k^{\rm g} = \tfrac{1}{2} \varsigma_k^2 \left[(\psi_k')^2 - \psi_k''\right] - b_k \psi_k'.
\]
The coefficient $\beta_k$ vanishes at both endpoints by construction. Since $y$ also vanishes there, the equation gives $y'' = 0$ at an absorbing endpoint for positive elapsed time when the required traces exist. The transformation enforces this endpoint compatibility, without imposing higher-order interface conditions. We project the two additional terms in \eqref{eq:gaugeoperator} onto the original driftless eigenbasis, exactly as for the drift and multiplication matrices in \eqref{eq:driftmatrix} and \eqref{eq:cmatrix}. The re-expansion matrix for the transformed variables is now
\begin{equation} \label{eq:gaugetransfer}
(R_k^{\rm g})_{mn} = \int_\Omega e_m^{(k,\Omega)} e^{\psi_k - \psi_{k + 1}} e_n^{(k + 1,\Omega)} \, m_k(\dd s).
\end{equation}
Terminal coefficients are those of $e^{\psi_j} f$, and evaluation at the initial price includes the factor $e^{-\psi_k(s)}$. For a killed solution at an endpoint $s_a$, its inward derivative is $e^{-\psi_k(s_a)} \partial_{\rm in} y(s_a)$, since $y(s_a) = 0$. These identities retain the trigonometric basis and the time-bucket composition while changing the matrices and evaluation factors.

It is also convenient to replace the affine lift in \eqref{eq:FfromP} by a bucketwise harmonic lift. Let $\Omega = (a,b)$ be one of the two killed subintervals and set
\[
\mathfrak{s}_k(s) = \int_a^s \exp\left[-\int_a^x \frac{2 b_k(z)}{\varsigma_k^2(z)} \, \dd z\right] \, \dd x.
\]
Then $\eta_k^- = \mathfrak{s}_k(s)/\mathfrak{s}_k(b)$ on $D^-$, and $\eta_k^+ = 1 - \mathfrak{s}_k(s)/\mathfrak{s}_k(b)$ on $D^+$. Each is one at $B$, zero at the outer endpoint and solves $\mathcal{L}_k \eta_k^\pm = 0$ with continuous values and first derivatives at the volatility interfaces. In the following formulas the side superscript is suppressed. For $t$ in bucket $k$ and $u$ in bucket $j$, applying the stopped diffusion identity separately in each bucket gives
\begin{equation} \label{eq:harmoniclift}
F(t,u;s) = \eta_k(s) - [P_{t,u}^\Omega \eta_j](s) + \sum_{l = k}^{j - 1} [P_{t,t_l}^\Omega (\eta_{l + 1} - \eta_l)](s).
\end{equation}
This follows by telescoping the contributions from adjacent buckets. Unlike the affine lift with nonzero drift, the harmonic lift has no integral of a distributed source within a bucket. Its jumps at the time interfaces supply the last term. The boundary kernel follows by differentiation,
\[
Q(t,u) = -\partial_{\rm in}\eta_k(B) + \partial_{\rm in}[P_{t,u}^\Omega \eta_j](B) - \sum_{l = k}^{j - 1} \partial_{\rm in}[P_{t,t_l}^\Omega(\eta_{l + 1} - \eta_l)](B).
\]
For zero drift the harmonic lift becomes the affine lift and the jump terms vanish. For a piecewise constant absolute volatility and linear drift, the scale integrals are one-dimensional integrals of exponential quadratics. The matrices for the conjugated generator and the lift jumps are assembled only once per bucket. This construction modifies neither the first-passage representation nor the scalar Volterra equation.

\subsection{Backward solution of the barrier equation} \label{sec:volterrasolver}

Let $0 = u_0 < u_1 < \dots < u_J = T$ be a calendar-time mesh, including the bucket endpoints and $T - \ell$ if $0 < \ell < T$. The mesh need not coincide with the volatility partition. It is useful also to include the points $t_k - \ell$ lying in the interval of solution, because at these times the upper limit of the lower first-passage integral crosses a bucket interface. Use the exact terminal history \eqref{eq:history} at mesh points $u_i \ge T - \ell$. Between mesh points approximate $h$ by a continuous piecewise linear function with values $h_i = h(u_i)$.

For a row at $t = u_i < T - \ell$, set $v_i^+ = T$ and $v_i^- = u_i + \ell$. Define nonnegative weights
\begin{equation} \label{eq:weights}
W_{ij}^\pm = \frac{1}{u_{j + 1} - u_j} \int_{u_j}^{\min(u_{j + 1},v_i^\pm)} Q^\pm(u_i,u) \, \dd u,
\qquad u_i \le u_j < v_i^\pm,
\end{equation}
and set $W_{ij}^\pm = 0$ for intervals outside the integration range. The integrals of $h'$ in \eqref{eq:volterra} are approximated by $\sum_{j \ge i} W_{ij}^\pm (h_{j + 1} - h_j)$. The delayed value $h(u_i + \ell)$ is evaluated by linear interpolation on the same mesh or directly from the known terminal history. If the maximum mesh width in the unknown part is at most $\ell$, the delayed value involves only previously computed nodes. When the cutoff is inside the last cell of an integral, \eqref{eq:weights} uses only the portion of that cell up to the cutoff.

Put $W_{ij} = W_{ij}^+ + W_{ij}^-$ and
\[
B_i = Q^+(u_i,T) h(T) + Q^-(u_i,u_i + \ell) h(u_i + \ell) - d_g^+(u_i,T).
\]
Substitution into \eqref{eq:volterra} gives the explicit backward recursion
\begin{equation} \label{eq:backsolve}
h_i = h_{i + 1} + \frac{1}{W_{ii}}\left[ \sum_{j = i + 1}^{J - 1} W_{ij} (h_{j + 1} - h_j) - B_i\right].
\end{equation}
All quantities on the right are known by the time row $i$ is solved. For the exact kernels $W_{ii} > 0$, so the discrete system is triangular and has a unique solution for the given history. The monotonicity of the cumulative first-passage kernel also yields a discrete maximum principle.

\begin{proposition}[Stability of the time discretization with exact kernels] \label{prop:discrete}
Suppose $0 \le g \le \overline{g}$ on $D$, where $\overline{g}$ is a constant, the terminal history is evaluated exactly, and $u_{i + 1} - u_i \le \ell$ at all unknown nodes. Use exact weights \eqref{eq:weights} and linear interpolation for the delayed value in \eqref{eq:backsolve}. Then $0 \le h_i \le \overline{g}$ at every node. More generally, a perturbation of the right-hand side of the discrete barrier equation of magnitude at most $\varepsilon (Q^+(u_i,T) + Q^-(u_i,u_i + \ell))$ at each row, together with a perturbation of the terminal history of magnitude at most $\varepsilon$, changes the solution by at most $\varepsilon$ in the maximum norm.
\end{proposition}

\begin{proof}
See \cref{app:stability}.
\end{proof}

The stability estimate also yields a convergence result when sufficient regularity of the barrier value is available. We formulate it for a decomposition $h = p + z$, in which a known component $p$ carries the singular behavior and is integrated exactly.

\begin{proposition}[Conditional convergence of linear product integration] \label{prop:linearconv}
Let $h \in \mathcal H_\ell$ solve the Stieltjes equation of \cref{prop:barriercompare}. Suppose $h = p + z$, where $p \in \mathcal H_\ell$ is known and $z \in C^{0,\alpha}([0,T])$ for $1/2<\alpha \le 1$. Use exact kernels, exact nodal history, and linear interpolation of $z$ on the calendar mesh, including the history, with all contributions of $p$ evaluated exactly. Denote the largest mesh width by $\Delta \le \ell$. The solution of the resulting linear product-integration scheme satisfies
\begin{equation} \label{eq:linearconv}
\max_i |h_i-h(u_i)|\le C [z]_{C^{0,\alpha}}\,\Delta^{\alpha-1/2},
\end{equation}
where $C$ is independent of the mesh. In particular $p = 0$ gives convergence of the original linear scheme for a barrier value that is globally H\"older continuous with exponent greater than $1/2$.
\end{proposition}

\begin{proof}
Write $I_\Delta z$ for the piecewise linear interpolant of the exact nodal values. At a row $t = u_i$, the interpolation error vanishes at $t$, and H\"older continuity gives
\[
|(I_\Delta z - z)(u)|\le 2[z]_{C^{0,\alpha}}\min((u - t)^\alpha, \Delta^\alpha), \qquad u \ge t.
\]
The estimate near $t$ follows by expressing the interpolant as a convex combination of nodal values and using concavity of $x^\alpha$. Away from $t$ use the interpolation error on each cell. The residual of the discrete equation at the exact nodal values is $\mathcal B(I_\Delta z - z)(t)$, since the nodal error at $t$ and all contributions from $p$ vanish. For either sign, the integral over $0<u - t \le \Delta$ is bounded, up to the H\"older seminorm and a constant, by
\[
\alpha\int_0^\Delta r^{\alpha - 1} Q^\pm(t,t + r)\,\dd r = O(\Delta^{\alpha - 1/2}),
\]
by Stieltjes integration by parts and \eqref{eq:uniformkernelbound}, with the integration stopped at the row endpoint if necessary. The contribution for $u - t>\Delta$ is bounded by $\Delta^\alpha Q^\pm(t,t + \Delta)$ and has the same order. The constants are uniform in $t$. Because $q(t) \ge 2c_*$, the residual is bounded by $C[z]_{C^{0,\alpha}}\Delta^{\alpha - 1/2}q(t)$. The unknown nodal values of $z$ have the same coefficient matrix as the original linear scheme, since $p$ only modifies its known right-hand side. The perturbation estimate of \cref{prop:discrete} now gives \eqref{eq:linearconv}.
\end{proof}

\begin{myremark} \label{rem:smoothconv}
The rate improves when the residual is smoother. Suppose, in addition to the assumptions of \cref{prop:linearconv}, that $z$ is twice continuously differentiable on every cell of the calendar mesh, and let $\|z''\|_\infty$ be the largest value of $|z''|$ over the cells. On a cell $[u_j,u_{j+1}]$ with $u_j \ge t$, the linear interpolation error satisfies $|(I_\Delta z - z)(u)| \le \tfrac12\|z''\|_\infty(u - u_j)(u_{j+1} - u)$. It is therefore bounded both by $\tfrac12\|z''\|_\infty\Delta(u - t)$ and by $\tfrac18\|z''\|_\infty\Delta^2$. Over $0 < u - t \le \Delta$, Stieltjes integration by parts and \eqref{eq:uniformkernelbound} bound the residual contribution by $\tfrac12\|z''\|_\infty\Delta\int_0^\Delta Q^\pm(t,t + r)\,\dd r = O(\Delta^{3/2})$. The contribution for $u - t > \Delta$ is at most $\tfrac18\|z''\|_\infty\Delta^2 Q^\pm(t,t + \Delta)$, which has the same order. The argument of \cref{prop:linearconv} then gives
\[
\max_i |h_i - h(u_i)| \le C\|z''\|_\infty\Delta^{3/2}.
\]
\end{myremark}

The estimates apply to the linear scheme with exact kernels and the stated residual regularity. The corresponding regularity result for zero drift is given below. Stability of the quadratic stencil and convergence under joint space-time refinement require separate analysis, since finite spectral kernel approximations need not preserve positivity and monotonicity.

For the first cell of each row, the substitution $u = u_i + x^2$ removes the inverse-square-root singularity in \eqref{eq:weights}:
\[
\int_{u_i}^{u_i + d} Q^\pm(u_i,u) \, \dd u = \int_0^{\sqrt{d}} 2x \, Q^\pm(u_i,u_i + x^2) \, \dd x.
\]
The integrand tends to $2 \sqrt{2 / \pi} / \varsigma_k(B^\pm)$ at $x = 0$. A finite eigenfunction sum cannot reproduce this limit if $x$ is taken to zero at fixed $M$. Thus singularity removal in the quadrature alone does not resolve the spatial truncation error. One option is to integrate the leading half-line kernel analytically on a short interval and compute the residual on the remainder. For nonzero drift a local constant-coefficient correction can be used, provided the price neighborhood contains no further volatility interface.

\subsection{Higher-order product integration} \label{sec:highorder}

The linear discretization is useful for its maximum principle, but it converges slowly near the onset of possible knockout. We separate this source of error from the spatial approximation. Let $v = T - t$ denote remaining time, $\bar h(v) = h(T - v)$ and $H(v) = [P^D_{T - v,T}g](B)$. In particular, $\bar h(v) = H(v)$ for $v \le \ell$. We first identify the leading singular part of the deficit $d(v) = H(v) - \bar h(v)$ at $v = \ell$.

For $t = T - v < T - \ell$, the untruncated first-passage representation of the vanilla value on both sides, subtracted from \eqref{eq:volterra}, gives
\begin{align} \label{eq:deficiteq}
\int_0^v Q^+(t,T - w) d'(w) \, \dd w &+ \int_{v - \ell}^v Q^-(t,T - w) d'(w) \, \dd w = d_g^-(t,T) + [Q^-(t,t + \ell) - Q^-(t,T)] g(B) \\
&+ \int_0^{v - \ell} [Q^-(t,t + \ell) - Q^-(t,T - w)] H'(w) \, \dd w  - Q^-(t,t + \ell) d(v - \ell). \nonumber
\end{align}
Suppose that $d$ and $H$ are absolutely continuous and that the indicated boundary derivatives are continuous at the cutoff. Then the right-hand side tends to $d_g^-(T - \ell,T)$ as $v \downarrow \ell$. Let $k_0$ denote the bucket immediately to the left of $T - \ell$ in calendar time, and put
\[
c_0 = \sqrt{2 / \pi}\left[\frac{1}{\varsigma_{k_0}(B^+)} + \frac{1}{\varsigma_{k_0}(B^-)}\right].
\]
For $v$ sufficiently close to $\ell$, the nonzero contributions on the left of \eqref{eq:deficiteq} come from $\ell < w < v$, since $d(w) = 0$ for $w \le \ell$. Both kernel intervals then lie in bucket $k_0$. By \cref{prop:kernelbound}, their sum is $c_0 / \sqrt{v - w} + O(1)$ uniformly on this interval. The contribution of the bounded remainder tends to zero, since it is bounded by a constant times $\int_\ell^v |d'(w)| \, \dd w$. Hence
\[
\int_\ell^v \frac{d'(w)}{\sqrt{v - w}} \, \dd w = \frac{d_g^-(T - \ell,T)}{c_0} + o(1).
\]
Integrating this equation against $(a - v)^{-1/2}$ for $\ell < v < a$ and using $\int_w^a [(v - w)(a - v)]^{-1/2} \, \dd v = \pi$ yields
\[
d(a) = \frac{2 d_g^-(T - \ell,T)}{\pi c_0} \sqrt{a - \ell} + o(\sqrt{a - \ell}).
\]
The change in the order of integration is justified by the absolute integrability of $d'$. This identifies the leading singular component of the barrier value
\begin{equation} \label{eq:cusp}
p(v) = -C \sqrt{(v - \ell)^+}, \qquad C = \frac{2 d_g^-(T - \ell,T)}{\pi c_0}, \qquad \bar h(v) = p(v) + z(v).
\end{equation}
The calculation assumes the stated regularity. For zero drift, the well-posedness analysis below establishes both the asymptotic expansion and H\"older regularity of the residual. For Brownian survival it can also be derived directly from the excursion-duration law. If the terminal payoff vanishes below the barrier, then $d_g^-(T - \ell,T) = 0$ and the leading singular component is absent. The coefficient is computed once from the killed propagator, not fitted to numerical Parisian prices. The subtraction does not change the exact barrier equation: substitute $\bar h = p + z$ and move all terms involving $p$ to the known right-hand side, including the delayed value.

For simplicity consider a uniform mesh $v_j = j \Delta$ aligned with the bucket boundaries and $\ell = m \Delta$. Write $\delta_j = z(v_j) - z(v_{j - 1})$. On the cell $[v_{r - 1},v_r]$, set $y = (v_r - v) / \Delta$. Quadratic interpolation through $v_{r - 2}$, $v_{r - 1}$ and $v_r$ gives
\begin{equation} \label{eq:quadinterp}
z'(v) \simeq \frac{\delta_r + (1/2 - y)(\delta_r - \delta_{r - 1})}{\Delta}.
\end{equation}
For a row at $v_j$, integrate this expression against $Q^\pm(T - v_j,T - v)$. In addition to the weights of \eqref{eq:weights}, the method uses moments with the factor $1/2 - y$. Denote the sums of the upper and lower weights in the cell with lag $\kappa = j - r$ by $W_\kappa$ and $Z_\kappa$, respectively. These weights are row dependent when the volatility varies in time. The current-cell contribution is $(W_0 + Z_0) \delta_j - Z_0 \delta_{j - 1}$, so away from changes of stencil the recursion remains scalar and backward in calendar time.

A quadratic interpolant should not span a known time at which the coefficients or the integration endpoint change its bucket. At the first cell following such a time in remaining-time coordinates, use the forward stencil $v_{r - 1},v_r,v_{r + 1}$ in place of the backward stencil. The second difference in \eqref{eq:quadinterp} becomes $\delta_{r + 1} - \delta_r$. If the two new nodal values are unknown, solve the two corresponding Volterra rows together. With $W_\kappa^{[j]}$, $Z_\kappa^{[j]}$ denoting the moments in row $j$, the matrix for $(\delta_j,\delta_{j + 1})^\top$ is
\[
\begin{pmatrix}
W_0^{[j]} - Z_0^{[j]} \quad & \quad Z_0^{[j]} \\
W_1^{[j+1]} - Z_0^{[j+1]} - Z_1^{[j+1]} \quad & \quad W_0^{[j+1]} + Z_0^{[j+1]} + Z_1^{[j+1]}
\end{pmatrix}
\]
The rest of each row contains only known values, provided that the delayed endpoint is at least two mesh steps away. The knots used here include the bucket boundaries, $T - \ell$ and the shifted bucket boundaries specified in \cref{sec:volterrasolver}. The numerical tests use separated knots with at least two cells between them. The discrete maximum principle proved for linear interpolation does not extend by the same argument to the quadratic stencil.

In the driftless model the moments can be evaluated without quadrature at every time pair. On a terminal-time segment lying in one bucket, the truncated kernel in \eqref{eq:QfromP} is of the form $1/L_\pm + \sum_n a_n e^{-\mu_n (u - u_*)}$, with the coefficients $a_n$ obtained by propagation from the initial time to the beginning $u_*$ of that segment. For a complete cell of width $\Delta$, put $x = \mu_n \Delta$. The zeroth and first moments of an exponential on the unit cell are
\[
\mathcal{M}_0(x) = \frac{1 - e^{-x}}{x}, \qquad \mathcal{M}_1(x) = \frac{1 - (1 + x)e^{-x}}{x^2}.
\]
The required moments follow from $\mathcal{M}_0$ and $\mathcal{M}_0/2 - \mathcal{M}_1$, multiplied by the exponential at the beginning of the cell. Partial cells use the same formulas with an affine rescaling. The convolution with $p'$ is also analytic: for $0 \le a < b \le A$,
\[
\int_a^b \frac{e^{-\mu \theta}}{\sqrt{A - \theta}} \, \dd\theta
= \frac{2}{\sqrt{\mu}}\left[e^{-\mu a} D\left(\sqrt{\mu(A - a)}\right) - e^{-\mu b} D\left(\sqrt{\mu(A - b)}\right)\right],
\]
where $D(x) = e^{-x^2}\int_0^x e^{y^2} \, \dd y$ is the Dawson function, \cite{NIST:DLMF}. Here $A = v_j - \ell$, and an exponential shifted by $u_*$ has an additional constant factor. This representation avoids subtracting large imaginary or real exponentials. In a time-homogeneous model the ordinary moment weights depend only on the lag and are assembled once.

We use a local half-line correction for short elapsed times. Within the layer adjacent to $B$, the driftless diffusion is a Brownian motion in the integrated variance of \cref{prop:kernelbound}. We replace the truncated kernel by $\sqrt{2/\pi}/\sqrt{\mathcal V^\pm(t,u)}$ when $\mathcal V^\pm(t,u) < \epsilon d_\pm^2$, where $d_\pm$ is the distance to the next spatial interface or outer boundary. Since the integrated variance is piecewise affine, both the linear and quadratic moments and the singular correction on these segments have elementary antiderivatives. This approximation neglects excursions reaching the next spatial interface and is tested by changing $\epsilon$ and the basis size separately. It also accounts for short excursions crossing a time-bucket boundary.

These elementary moment formulas concern zero drift. With nonzero drift we retain the same inverse-square-root leading term and add a local drift correction. For a half-line with constant inward drift $\beta$ per unit variance time, the boundary derivative of the no-return probability is
\[
\sqrt{\frac{2}{\pi \mathcal V}} e^{-\beta^2 \mathcal V/2} + 2 \beta \mathcal N(\beta \sqrt{\mathcal V}).
\]
For the tested linear drift $b(s) = (r - q)s$ with constant rates, we use an approximate local correction with $\mathcal V = \mathcal V^\pm(t,u)$, $\theta = u - t$ and $\beta$ replaced by a weighted mean $\bar\beta$ of the inward drift per unit variance time. In a segment with variance-time endpoints $a_v,b_v$ measured from $t$, the weight is $\Gamma(b_v/\mathcal V) - \Gamma(a_v/\mathcal V)$, where $\Gamma(x) = (2/\pi)(\arcsin\sqrt{x} + \sqrt{x(1 - x)})$. The drift per unit variance time on that segment is $\pm (r - q) B / \varsigma_k^2(B^\pm)$. We also add the leading centered linear-drift contribution $(r - q) \theta \sqrt{2/(\pi \mathcal V)}/2$. The resulting difference from the zero-drift half-line kernel is integrated by Gauss--Legendre quadrature on the short-time segments. This correction is a short-time approximation, not an exact time-inhomogeneous first-passage formula. Its regime is $\mathcal V \ll d_\pm^2$, $m\sqrt{\mathcal V} \ll 1$ and, for the tested linear drift, $|r - q|\theta \ll 1$. The weights account for time-bucket crossings, but not for excursions to a further spatial interface.

For an initial price away from $B$ the implementation replaces the short-time no-return probability by one when the local integrated variance is below $0.025(S_*-B)^2$. The omitted hitting probability can be bounded by localization. Let $d = |S_* - B|$ and $I = (S_* - d, S_* + d)$. Let $\overline{\varsigma}_I$ and $b_I$ be the largest absolute volatility and the largest absolute drift on $I$ over the elapsed time $\theta$. A path that reaches $B$ must first leave $I$. Before it leaves $I$, the drift moves the price by at most $b_I\theta$ and the quadratic variation of the martingale part is at most $\overline{\varsigma}_I^2\theta$. A time change of the martingale part and the reflection principle therefore bound the omitted probability, for $d > b_I\theta$, by
\[
4\mathcal N\left(-\frac{d - b_I\theta}{\overline{\varsigma}_I\sqrt\theta}\right).
\]
The bound involves only the layers within distance $d$ of $S_*$. For the twelve-bucket surface with $B = 100$ and $b_k(s) = 0.05s$, at the maximum elapsed times permitted by the cutoff, it is $3.19 \times 10^{-8}$ and $4.08 \times 10^{-8}$ for $S_* = 97$ and $104$, respectively. For the driftless test with $B = 101.5$, the corresponding bounds are $8.27 \times 10^{-6}$ and $1.97 \times 10^{-9}$. These are bounds on the omitted probability, not on the pricing error.

\paragraph{Payoff kink at the monitoring barrier.} A second singularity can occur in the known terminal history. For a Put with $K_S = B$ and zero drift, let $\sigma_\pm = \varsigma_K(B^\pm)$ denote the two limiting volatilities in the last bucket. Locally the diffusion is an oscillating Brownian motion. Its probability of being below $B$ at a positive time, when started at $B$, is $\sigma_+ / (\sigma_- + \sigma_+)$. Conditional on being below $B$, the displacement has the negative half-normal law with scale $\sigma_- \sqrt{v}$. Consequently the terminal history satisfies
\begin{equation} \label{eq:maturitycusp}
H(v) = c_T \sqrt{v} + o(\sqrt{v}), \qquad c_T = \sqrt{\frac{2}{\pi}} \frac{\sigma_- \sigma_+}{\sigma_- + \sigma_+}, \qquad v \downarrow 0.
\end{equation}
The same leading term holds for a Call with strike $B$. For a strike different from $B$ the payoff is locally affine and this term is absent. We subtract $c_T \sqrt{v}$ from the known history on $[0,\ell]$ before forming its interpolation moments and add its exact integral over the portion of the history included in each Volterra row. The integral follows from the preceding Dawson formula with $A = v_j$, or from the half-line formula on short-time segments. Equivalently, one can subtract the interpolated contribution of $c_T \sqrt{v}$ from the existing quadrature sum and replace it by its analytic integral. Neither the nodal terminal history nor the unknown delayed values are changed. This correction is distinct from the onset correction at $v = \ell$ in \eqref{eq:cusp}. In the setting of \cref{prop:linearconv}, known singular components may be included in $p$ and integrated exactly. The leading asymptotic terms alone do not guarantee the regularity required of the residual.

The price at the initial state is obtained from \eqref{eq:vplus} or \eqref{eq:vminus}, multiplied by $P(0,T)$. These integrals can again be evaluated by \eqref{eq:integrationbyparts} using the cumulative probabilities from \eqref{eq:FfromP} rather than their densities. For an initial price exactly at $B$, the undiscounted value is $h(0)$. For a seasoned option below $B$, the calculation of $h$ is unchanged and the remaining age allowance is used only in the final reconstruction. Knock-in values follow from \eqref{eq:vanilla}.

\subsection{Well-posedness of the barrier equation without drift} \label{sec:wellposed}

The derivation of the barrier equation in \cref{sec:volterra} assumes regularity of the probabilistic barrier value. For zero drift we establish existence and regularity of a solution in the class $\mathcal H_\ell$, and prove that it coincides with the probabilistic value. Uniqueness follows from \cref{prop:barriercompare}. The analysis uses an exact local representation of the first-passage kernels, which strengthens \eqref{eq:singular}: the remainder after subtraction of the integrated-variance half-line kernel is exponentially small as $u \downarrow t$, uniformly across time buckets. The proofs are collected in \cref{app:wellposed}.

Throughout this subsection $b_k \equiv 0$ in every bucket. The volatility is otherwise as in \cref{sec:model}. In particular, it may change with time, and the monitoring barrier may lie at a volatility interface or inside a layer. For bucket $k$ put
\[
c^{(k)} = \sqrt{\frac{2}{\pi}} \left[ \frac{1}{\varsigma_k(B^+)} + \frac{1}{\varsigma_k(B^-)} \right],
\]
so that the constant $c_0$ of \cref{sec:highorder} equals $c^{(k_0)}$. Denote by $h^{\mathrm v}(t) = [P^D_{t,T} g](B)$ the terminal history in calendar time. In the notation of \cref{sec:highorder}, $h^{\mathrm v}(t) = H(T - t)$.

\begin{theorem}[Well-posedness of the barrier equation] \label{thm:wellposed}
Let $b_k \equiv 0$ in every bucket and $0 < \ell < T$. There is exactly one $h \in \mathcal H_\ell$ with $h = h^{\mathrm v}$ on $[T - \ell, T]$ such that $\mathcal B h(t) = d_g^+(t, T)$ for every $t < T - \ell$, with $\mathcal B$ as in \eqref{eq:stieltjesbarrier}. This function has the following properties.
\begin{enumerate}
\item[(i)] For every $\alpha \in (0,1)$, $h$ is H\"older continuous with exponent $\alpha$ on every compact subinterval of $[0, T - \ell)$.
\item[(ii)] For every $\varepsilon > 0$, as $t \uparrow T - \ell$,
\[
h(t) = h^{\mathrm v}(T - \ell) - C \sqrt{T - \ell - t} + O\left( (T - \ell - t)^{1 - \varepsilon} \right), \qquad
C = \frac{2 d_g^-(T - \ell, T)}{\pi c^{(k_0)}}.
\]
\item[(iii)] The residual
\[
z(t) = h(t) + C \sqrt{T - \ell - t}, \qquad 0 \le t \le T - \ell,
\]
is H\"older continuous with every exponent $\alpha \in (0,1)$ on $[0,T - \ell]$.
\end{enumerate}
\end{theorem}

In remaining time, (ii) shows that the solution has the form \eqref{eq:cusp} with the coefficient $C$ given there and with a residual satisfying $z(v) - z(\ell) = O((v - \ell)^{1 - \varepsilon})$. The proof is constructive. On short calendar intervals inside one bucket, the principal part of the kernels is an Abel kernel with a constant coefficient. Applying the Abel integral operator turns the barrier equation into a Volterra equation of the second kind with a small kernel, which is solved by contraction backward in time. The regularity of the data, and an exact representation of the kernels through Brownian motion in a strip next to $B$, then give the H\"older estimates. The onset coefficient in (ii) follows from the transmission condition of the vanilla value. The proof is given in  \cref{app:proofwellposed}.

The theorem concerns the barrier equation. The next result shows that its solution is the probabilistic barrier value of \cref{sec:consecutive}, without any assumption on the regularity of the latter.

\begin{theorem}[Identification of the barrier value] \label{thm:identification}
Let $b_k \equiv 0$ in every bucket and $0 < \ell < T$. Then the probabilistic barrier value coincides with the solution $h$ of \cref{thm:wellposed}. Moreover, for every $t < T - \ell$ the inward derivatives of $v^+(t, \cdot)$ and $v^-(t, \cdot, 0)$ at $B$ exist and their sum vanishes, so that the transmission condition \eqref{eq:matching} holds.
\end{theorem}

Consequently, for zero drift the barrier value satisfies the barrier equation in the Stieltjes form \eqref{eq:stieltjesbarrier} without additional hypotheses. It has the regularity stated in \cref{thm:wellposed}, and the onset singularity \eqref{eq:cusp} holds with the stated remainder. The proof compares the probabilistic value with the function built from the solution of \cref{thm:wellposed} through \eqref{eq:vplus} and \eqref{eq:vminus}. Both functions satisfy the same first-passage representations away from $B$, so their difference is determined by its values at $B$. A maximum-principle argument based on exits from small neighborhoods of $B$ shows that this difference vanishes. The proof is given in \cref{app:proofident}.

\begin{myremark} \label{rem:wellposedconv}
Let $p(t) = -C \sqrt{(T - \ell - t)^+}$ with $C$ as in \cref{thm:wellposed}. By \cref{thm:wellposed}(iii), the residual $z = h - p$ is H\"older continuous with every exponent $\alpha \in (0,1)$ on $[0, T - \ell]$. If, in addition, $h^{\mathrm v}$ is H\"older continuous with an exponent $\alpha_{\mathrm v} > 1/2$ on $[T - \ell, T]$, then the hypotheses of \cref{prop:linearconv} hold for every $\alpha \in (1/2, \min(\alpha_{\mathrm v}, 1))$. By \cref{thm:identification}, the corrected linear scheme with exact kernels then converges to the barrier value with rate $\Delta^{\alpha - 1/2}$. $\triangle$
\end{myremark}

\section{Numerical experiments} \label{sec:numerics}

We first test the occupation-time inversion and Volterra discretization against analytical benchmarks. We then compare accuracy and computational cost under layered local volatility for individual contracts and surfaces of strikes, durations and maturities. The final experiments examine nonzero drift and different locations of the monitoring barrier and initial price.

The FD and CTMC benchmarks are implemented for the same diffusion, contractual barriers, continuous monitoring conventions and payoff surfaces as the spectral methods. Rather than reproduce individual published algorithms, we use discretizations adapted to these common specifications and compare the cost of complete pricing calculations, including setup and extrapolation. Published Parisian methods address different combinations of model dynamics, monitoring conditions and exercise provisions, as discussed in the Introduction. A direct comparison with their reported runtimes would not isolate the effect of the discretization. The FD implementations retain the occupation time or excursion age and thus provide an independent check of the respective analytical reductions. Cumulative CTMC uses a tilted chain generator and the same cosine inversion, whereas consecutive CTMC uses a first-passage representation for the chain, including its holding time at the barrier. The latter therefore tests the spatial approximation rather than independently verifying the Volterra reduction. Computational reuse is included where implemented, and its scope is specified in the individual experiments.

Except for the analytical benchmarks, the reported discrepancies measure agreement with numerical references rather than certified pricing errors. Differences below the resolution supported by independent calculations are not used to rank accuracy. Runtime comparisons concern the stated implementations, resolutions and timing conditions.

The principal numerical operations of the two constructions are summarized in \cref{tab:methods}. The cumulative construction propagates the occupation transform on the full domain $D$. The consecutive construction uses the killed propagators on $D^+$ and $D^-$, and the full-domain propagator only for the terminal history. For cumulative contracts at $F+1$ frequencies in $K$ buckets, the multidomain Pad\'e construction costs $O(b N_h \sum_{k,n}(p^2 + L_{k,n}p))$ for the banded factorizations and solves. Here $b$ is the number of poles, $N_h$ is the number of collocation nodes including the internal matching nodes, and $L_{k,n}$ is the number of substeps for bucket $k$ and frequency $n$. For consecutive contracts all spatial propagation takes place at zero frequency. For $J + 1$ calendar nodes, the evaluation of the two-time kernels and the Volterra solve involve $O(J^2)$ pairs of time levels. The kernels do not depend on contractual maturity and are reused across payoffs, durations and maturities. The terminal history and the delayed Volterra solve are formed separately for each maturity and duration.

\begin{table}[!htb]
\centering
\caption{Spectral constructions for cumulative and consecutive Parisian options. The full-domain propagator at zero frequency is also used for knock-in parity and for the terminal history in the consecutive case.}
\label{tab:methods}
\small
\begin{tabular}{p{0.25\textwidth} p{0.32\textwidth} p{0.32\textwidth}}
\toprule
 & Cumulative & Consecutive \\
\midrule
Clock & Additive occupation time & Age of current excursion \\
Spatial operators & Full domain, local Chebyshev elements & Two killed subintervals \\
Time propagation & Banded resolvents at Fourier frequencies & Exponentials at zero frequency \\
Clock elimination & Fourier-cosine inversion & Scalar Volterra equation \\
Primary refinement & Element degree, Pad\'e substeps and Fourier cutoff & Basis size, time mesh and short-time correction \\
Changing the duration & New sine weights & New delayed integration limit and barrier history \\
Changing the payoff & New terminal nodal values & New terminal coefficients and right-hand side \\
\bottomrule
\end{tabular}
\end{table}

\subsection{Analytical benchmarks}

Consider the driftless arithmetic Brownian model $S_t = B + \sigma W_t$ on the real line, with $S_0 = B$, no outer barriers and $g = 1$. The arcsine law gives, for $0 < \ell < T$,
\begin{equation} \label{eq:arcsine}
\frac{V_{\mathrm{cum}}}{P(0,T)} = \frac{2}{\pi} \arcsin\sqrt{\frac{\ell}{T}}.
\end{equation}
For the consecutive contract, the exact half-line kernels are $Q^\pm(t,u) = \sqrt{2 / \pi} / (\sigma \sqrt{u - t})$, with $d_1^+(t,T) = Q^+(t,T)$. These benchmarks isolate inversion and time discretization from spatial approximation.

The Laplace transform of the consecutive stopping time for Brownian motion starting at the barrier is, for $p > 0$,
\begin{equation} \label{eq:bmlaplace}
\EE[e^{-p \tau_{\mathrm{con}}}] = \frac{1}{1 + e^{p \ell} \sqrt{\pi p \ell} (1 + \operatorname{erf}(\sqrt{p \ell}))}.
\end{equation}
This follows from the excursion-theoretic analysis of \cite{ChesneyJeanblancYor1997}, see also \cite{DassiosLim2013}. Under the symmetric local-time normalization, negative excursions of duration at least $\ell$ occur at rate $\lambda = 1/\sqrt{2\pi\ell}$ in local time. Numerical inversion of $(1 - \EE[e^{-p \tau_{\mathrm{con}}}]) / p$ gives the survival probability. Positive spatial scaling makes this probability independent of $\sigma$. For $\ell \le T \le 2 \ell$, at most one qualifying negative excursion can start by $T - \ell$ almost surely. Its probability is therefore the expected number of such excursions, $\lambda \sqrt{2(T - \ell) / \pi}$, by the excursion compensation formula. Hence
\begin{equation} \label{eq:bmshort}
\PP(\tau_{\mathrm{con}} > T) = 1 - \frac{1}{\pi} \sqrt{\frac{T - \ell}{\ell}}, \qquad \ell \le T \le 2 \ell.
\end{equation}

We solve \eqref{eq:backsolve} with the exact kernels, unit terminal history and $T = 1$. On a uniform mesh $\Delta u = T / J$ aligned with $\ell$, the full-cell weights in \eqref{eq:weights} are
\[
W_{ij}^\pm = \frac{2 \sqrt{2 / \pi}}{\sigma \Delta u} \left(\sqrt{u_{j + 1} - u_i} - \sqrt{u_j - u_i}\right).
\]
Using Laplace inversion for $\ell = 1/4$ and \eqref{eq:bmshort} for $\ell = 1/2$, \cref{tab:bmcheck} shows approximately first-order convergence.

\begin{table}[!htb]
\centering
\caption{Consecutive Parisian survival probability for a driftless arithmetic Brownian motion starting at the barrier, with $T = 1$. The first-passage kernels and the product-integration weights are exact.}
\label{tab:bmcheck}
\begin{tabular}{rrrrr}
\toprule
 & \multicolumn{2}{c}{$\ell = 1/4$} & \multicolumn{2}{c}{$\ell = 1/2$} \\
\cmidrule(lr){2-3}\cmidrule(lr){4-5}
$J$ & Probability & Abs. error & Probability & Abs. error \\
\midrule
100 & 0.492290589 & $1.25 \times 10^{-3}$ & 0.683281569 & $1.59 \times 10^{-3}$ \\
200 & 0.491652577 & $6.17 \times 10^{-4}$ & 0.682485877 & $7.96 \times 10^{-4}$ \\
400 & 0.491340473 & $3.05 \times 10^{-4}$ & 0.682088000 & $3.98 \times 10^{-4}$ \\
800 & 0.491186852 & $1.51 \times 10^{-4}$ & 0.681889057 & $1.99 \times 10^{-4}$ \\
1600 & 0.491110899 & $7.50 \times 10^{-5}$ & 0.681789586 & $9.95 \times 10^{-5}$ \\
3200 & 0.491073224 & $3.73 \times 10^{-5}$ & 0.681739850 & $4.97 \times 10^{-5}$ \\
\midrule
Reference & 0.491035881 & -- & 0.681690114 & -- \\
\bottomrule
\end{tabular}
\end{table}

In \cref{tab:bmhigh}, the construction of \cref{sec:highorder} with singularity subtraction (linear interpolation of $z$ instead of $\bar h$) increases the observed order to $3/2$, and quadratic interpolation gives order close to $5/2$. The order $3/2$ coincides with the rate of \cref{rem:smoothconv} for a residual with bounded second derivative. That remark applies directly only if the subtraction leaves no weaker singular term, which we have not verified. For $\ell = 1/2$, subtraction alone is exact by \eqref{eq:bmshort}.

\begin{table}[!htb]
\centering
\caption{Absolute errors in the consecutive Brownian survival probability with $T = 1$ and $\ell = 1/4$. All methods use the exact half-line kernels.}
\label{tab:bmhigh}
\begin{tabular}{rrrr}
\toprule
$J$ & Original linear & Corrected linear & Corrected quadratic \\
\midrule
100 & $1.25 \times 10^{-3}$ & $3.40 \times 10^{-5}$ & $2.94 \times 10^{-7}$ \\
200 & $6.17 \times 10^{-4}$ & $1.21 \times 10^{-5}$ & $5.28 \times 10^{-8}$ \\
400 & $3.05 \times 10^{-4}$ & $4.31 \times 10^{-6}$ & $9.42 \times 10^{-9}$ \\
800 & $1.51 \times 10^{-4}$ & $1.53 \times 10^{-6}$ & $1.68 \times 10^{-9}$ \\
1600 & $7.50 \times 10^{-5}$ & $5.42 \times 10^{-7}$ & $2.98 \times 10^{-10}$ \\
3200 & $3.73 \times 10^{-5}$ & $1.92 \times 10^{-7}$ & $5.28 \times 10^{-11}$ \\
\bottomrule
\end{tabular}
\end{table}

The independent FD solver uses aligned calendar and excursion-age meshes of width $1/J$, a shift of the age grid by one cell per time step in the lower domain (so that the age moves exactly along its characteristic), theta-method diffusion and centered spatial differences. At $B$ all age slices share one value, with second-order one-sided derivative matching between the upper and age-zero lower solutions. The analytical terminal history and half-line far-field values at $B \pm 8$ (unit absolute volatility) are imposed. The truncation error is negligible at the reported accuracy. For $\ell = 1/4$, Crank--Nicolson with $J = 100,200,400,800$ and respectively $50,100,200,400$ intervals per half-domain gives errors $2.02 \times 10^{-2}$, $5.77 \times 10^{-3}$, $1.74 \times 10^{-3}$ and $5.81 \times 10^{-4}$. This exact-kernel comparison excludes spectral setup and kernel assembly.

Further analytical checks are available from the one-layer sine-series representation \eqref{eq:QfromP} and, for constant drift, the corresponding heat kernel. A benchmark under geometric Brownian motion, whose absolute volatility is proportional to the price, would require log-price coordinates or a fine layered approximation of that volatility.

\subsection{Consecutive Parisian Put under layered local volatility}
\label{sec:fullconsecutive}

In this and subsequent experiments, we use the volatility surface of \cite{ItkinMuraveyAsian2026}, with outer barriers $80$ and $120$ and spatial breakpoints $80$, $85$, $89.5$, $93.5$, $97$, $100$, $103$, $106.5$, $110.5$, $115$ and $120$. The ten base volatilities are
\[
(\varsigma_1^{(0)}, \dots, \varsigma_{10}^{(0)}) =  (18, 15, 12.5, 11, 10, 9.5, 10, 11, 12.5, 14).
\]
The volatilities in the twelve equal time buckets on $[0,1]$ are given by
\begin{equation} \label{eq:testsurface}
\theta_k = \frac{k - 1/2}{12}, \qquad \varsigma_{i,k} = \varsigma_i^{(0)} (1.2 - 0.4 \theta_k) + \frac{2 (\theta_k - 0.5)(i - 5.5)}{4.5}.
\end{equation}
Unless stated otherwise, $T = 1$, $S_* = B = 100$ and $r = q = 0$. The outer barriers are contractual knock-out barriers. With absolute volatilities near $10$ and $T = 1$, the probability of reaching one of them from $S_* = 100$ is several percent, so they could not serve as artificial truncation barriers.

We first consider a consecutive Put with $K_S = 105$ and $\ell = 1/4$. The nonzero payoff below $B$ produces the onset singularity in \eqref{eq:cusp}, with coefficient $C = 6.81306518$. We retain $M$ eigenfunctions in each spatial domain and bucket, and set $\epsilon = 0.035$.

\Cref{tab:tiledhigh} compares linear, singularity-corrected quadratic and one-sided quadratic interpolation at the time knots. The singularity-corrected quadratic scheme with backward stencils converges at an observed order close to $3/2$. Its stencils span the time knots at which the coefficients or the integration endpoint change bucket. The one-sided stencils avoid these knots. At $M = 128$, the first three refinements of the last scheme exhibit approximately second-order temporal convergence. At $J = 384$, increasing $M$ from $128$ to $192$ and then to $256$ changes the price by $2.4 \times 10^{-11}$ and $3.5 \times 10^{-12}$, respectively. At $J = 768$, the difference for $M = 192,256$ is $7.6 \times 10^{-12}$. For $M = 192$, $J = 384$, varying $\epsilon$ between $0.025$ and $0.05$ leaves ten decimal places unchanged.

\begin{table}[!htb]
\centering
\caption{Consecutive Parisian Put under twelve volatility buckets. The linear values were computed by product quadrature, the quadratic values by analytic moments. The last two columns give the setup and pricing times for the one-sided quadratic solver. The times were measured sequentially in the same single-threaded session as the multi-maturity comparison, after compilation of the numerical kernels.}
\label{tab:tiledhigh}
\small
\begin{tabular}{rr rrr rr}
\toprule
$M$ & $J$ & Linear & Quadratic & One-sided quadratic & Setup (s) & Solve (s) \\
\midrule
128 & 96 & 1.106094686 & 1.092264171 & 1.091861583 & 1.89 & 0.12 \\
128 & 192 & 1.098842378 & 1.092021606 & 1.091880932 & 1.68 & 0.25 \\
128 & 384 & 1.095312928 & 1.091934639 & 1.091885417 & 1.62 & 0.60 \\
128 & 768 & 1.093581690 & 1.091903644 & 1.091886349 & 1.59 & 1.46 \\
192 & 1536 & -- & -- & 1.091886507 & 2.86 & 7.17 \\
\bottomrule
\end{tabular}
\end{table}

The independent FD solver uses the age shift and barrier matching of the Brownian benchmark, with the terminal history computed by one-dimensional FD on $D$. The uniform price grid has $n$ intervals per side of $B$, aligned with all interfaces, where nodal variances are harmonic means. We compare implicit Euler, Crank--Nicolson and two-stage L-stable SDIRK with diagonal coefficient $1 - 1/\sqrt{2}$ and linear interpolation of the barrier value within a step. Undamped Crank--Nicolson can converge spuriously under joint refinement because of discontinuities at the age cutoff. Implicit Euler and SDIRK refine more regularly, so we use implicit Euler for extrapolation.

\begin{table}[!htb]
\centering
\caption{Independent FD calculations for the Put of \cref{tab:tiledhigh}. The last two rows extrapolate the implicit Euler values first in space (order two) and then in time (order one). $n$ is the number of price intervals on each side of the barrier. Times for the extrapolations are sums of the component implicit Euler calculations, measured after compilation of the numerical routines.}
\label{tab:tiledfd}
\small
\begin{tabular}{r r S[table-format=1.9] S[table-format=1.3]
                S[table-format=1.9] S[table-format=1.2]}
\toprule
{$J$} & {$n$} & {Implicit Euler} & {Time (s)} & {SDIRK} & {Time (s)} \\
\midrule
96   & 80   & 1.071759311 & 0.002 & 1.103000480 & 0.004 \\
192  & 160  & 1.082629885 & 0.015 & 1.098038449 & 0.024 \\
384  & 160  & 1.086925537 & 0.047 & {--}        & {--}  \\
384  & 320  & 1.087456100 & 0.096 & 1.095100206 & 0.192 \\
768  & 320  & 1.089588305 & 0.375 & {--}        & {--}  \\
768  & 640  & 1.089720308 & 0.745 & 1.093524090 & 1.46  \\
1536 & 320  & 1.090650891 & 1.47  & {--}        & {--}  \\
1536 & 640  & 1.090782698 & 3.05  & 1.092678425 & 5.74  \\
1536 & 1280 & 1.090815615 & 6.21  & {--}        & {--}  \\
3072 & 640  & {--}        & {--}  & 1.092258886 & 23.11 \\
\midrule
\multicolumn{2}{l}{Extrapolated $384,768$}   & 1.091895663 & 1.26 & {--} & {--} \\
\multicolumn{2}{l}{Extrapolated $768,1536$}  & 1.091888958 & 5.64 & {--} & {--} \\
\bottomrule
\end{tabular}
\end{table}

We extrapolate first in space, $U_J^{\rm ext} = (4 U_{J,2n} - U_{J,n})/3$, then in time, $2 U_{2J}^{\rm ext} - U_J^{\rm ext}$. At $J = 1536$ the spatial increments for $n = 320,640,1280$ have ratio $4.00$. The finer extrapolation in \cref{tab:tiledfd} differs from the spectral reference $1.0918865067$ by about $2.5 \times 10^{-6}$, and using $n = 640,1280$ in the fine spatial extrapolation gives $1.0918888674$. The coarser FD extrapolation takes $1.26$ s at a discrepancy of $9.2 \times 10^{-6}$. With $M = 64$, the spectral solver gives $1.0918809665$ at $J = 192$ and $1.0918857721$ at $J = 384$, taking $0.80$ s for setup and $0.21$ and $0.46$ s for the respective solves. Thus the spectral method is competitive for one contract, including setup.

\subsection{Joint pricing of strikes and Parisian durations} \label{sec:surfacebench}

We price twelve consecutive Puts on the driftless surface, with strikes $K_S = 95,100,105,110$ and durations $\ell = 1/6,1/4,1/2$. Calendar meshes align with the buckets and durations. The four payoff vectors share the terminal-history and killed-payoff propagation matrices, and each calendar grid shares the kernel moments across durations. Only the duration-dependent weights and Volterra solves remain. For $K_S = B$, we use \eqref{eq:maturitycusp}. Timings exclude reconstruction at initial prices other than $B$.

\Cref{tab:surfaceprices} presents the prices of all twelve contracts computed with $M = 192$ and $J = 1536$. These values serve as the numerical reference for the subsequent comparisons of accuracy and computational efficiency.
\begin{table}[!htb]
\centering
\caption{Consecutive Parisian Put prices on the twelve-bucket surface. Spectral reference with $M = 192$, $J = 1536$, and the two singularity corrections. These are numerical reference values, not exact prices.}
\label{tab:surfaceprices}
\begin{tabular}{lrrrr}
\toprule
$\ell$ & $K_S = 95$ & $K_S = 100$ & $K_S = 105$ & $K_S = 110$ \\
\midrule
$1/6$ & 0.00676311 & 0.11787450 & 0.69333832 & 1.88120176 \\
$1/4$ & 0.02959569 & 0.25327384 & 1.09188651 & 2.64518008 \\
$1/2$ & 0.21782273 & 0.85398731 & 2.38422471 & 4.77330318 \\
\bottomrule
\end{tabular}
\end{table}

The implicit Euler FD solver reuses its spatial factors across the twelve contracts. Joint extrapolation
\begin{equation} \label{eq:fdjoint}
U^{\rm ext} = \frac{U_{J,n} - 6 U_{2J,2n} + 8 U_{4J,4n}}{3}
\end{equation}
cancels leading $J^{-1}$ and $n^{-2}$ terms if the corresponding expansion holds. The coarse grids are $(n,J) = (80,192),(160,384),(320,768)$, and the fine grids double $n$ at each $J$. Timings exclude the one-time just-in-time compilation of the numerical routines.

\subsection{Continuous-time Markov chain benchmark} \label{sec:ctmcbench}

The CTMC benchmark is a nearest-neighbor chain on a uniform grid with $n$ intervals per side of $B$, spacing $d = 20/n$, absorbing outer nodes and all volatility interfaces and strikes aligned with grid nodes. In bucket $k$ the rate to either neighbor of $x_i$ is
\begin{equation} \label{eq:ctmcrate}
a_{i,k} = \frac{1}{d^2 (\varsigma_k(x_i^-)^{-2} + \varsigma_k(x_i^+)^{-2})}.
\end{equation}
This equals $\varsigma_k^2 / (2 d^2)$ inside a layer and uses the harmonic variance at interfaces. The excursion age evolves continuously below $B$ and resets at or above $B$, where the chain may have positive holding time.

Unlike the diffusion, the chain requires no derivative matching at $B$. Its backward equation there, in remaining time $v$, is
\begin{equation} \label{eq:ctmcbarrier}
\bar h_d'(v) = a_{B,k} [V_d^+(T - v,B + d) + V_d^-(T - v,B - d,0) - 2 \bar h_d(v)].
\end{equation}
Let $F_d^\pm(t,u)$ be the probability of reaching $B$ by $u$ before outer absorption, starting at $B \pm d$ at time $t$. Set $Q_d^\pm(t,u) = [1 - F_d^\pm(t,u)]/d$ and let $G_d^+(t,T)$ be the killed upper-chain payoff propagation from $B + d$, divided by $d$. As in \cref{sec:consecutive}, integration by parts yields, for $v > \ell$ and $t = T - v$,
\begin{align}\label{eq:ctmcvolterra}
\frac{\bar h_d'(v)}{a_{B,k} d} &+ \int_0^v Q_d^+(t,T-w)\,\bar h_d'(w)\,\mathrm{d}w + \int_{v-\ell}^v Q_d^-(t,T-w)\,\bar h_d'(w)\,\mathrm{d}w \\
&= G_d^+(t,T) - Q_d^+(t,T)\,g(B) - Q_d^-(t,t+\ell)\,\bar h_d(v-\ell). \nonumber
\end{align}

The terminal history is the full-chain killed vanilla value at $B$ for $0 \le v \le \ell$. The local derivative in \eqref{eq:ctmcvolterra} accounts for holding at $B$, and $Q_d^\pm(t,t) = 1/d$. We use quadratic product integration, including the derivative of the interpolant and one-sided stencils at time knots, without diffusion singularity corrections. Calendar refinement must resolve the increasingly short holding times as $d$ decreases.

Within each bucket we diagonalize the symmetric tridiagonal matrix similar to the restricted generator and change discrete basis between buckets. Hitting probabilities follow from the affine eventual-hitting function and its killed propagation, as in \eqref{eq:FfromP}. Exponential moment factors are precomputed for all buckets and calendar lags. The full-chain and subinterval propagators and kernel moments are reused across strikes and durations. This is the chain counterpart of the first-passage reduction, rather than a direct implementation of \cite{ZhangLi2023,LiuYangZhang2026}.

\begin{table}[!htb]
\centering
\caption{Raw CTMC prices for $K_S = 105$, $\ell = 1/4$, and maximum absolute discrepancy $E_\infty$ over the twelve contracts in \cref{tab:surfaceprices}. The finest calendar mesh is not used for $n = 320$.}
\label{tab:ctmcraw}
\begin{tabular}{rrrr}
\toprule
$n$ & $J$ & Price & $E_\infty$ \\
\midrule
40 & 3072 & 1.09409722 & $5.43 \times 10^{-3}$ \\
40 & 6144 & 1.09411056 & $5.44 \times 10^{-3}$ \\
80 & 3072 & 1.09242417 & $1.33 \times 10^{-3}$ \\
80 & 6144 & 1.09242973 & $1.34 \times 10^{-3}$ \\
160 & 3072 & 1.09208540 & $4.01 \times 10^{-4}$ \\
160 & 6144 & 1.09203198 & $3.44 \times 10^{-4}$ \\
320 & 3072 & 1.09204650 & $3.22 \times 10^{-4}$ \\
\bottomrule
\end{tabular}
\end{table}

We compare spatial extrapolation $(4 U_{J,2n} - U_{J,n})/3$ at $n = 40$, $J = 3072$ and tensor-product extrapolation
\begin{equation} \label{eq:ctmcextrap}
U^{\rm ext} = \frac{16 U_{2J,2n} - 4 U_{J,2n} - 4 U_{2J,n} + U_{J,n}}{9},
\end{equation}
with $n = 80$, $J = 3072$. The latter assumes second-order leading terms for extrapolation, not a uniform error expansion. \Cref{tab:ctmcraw} shows that spatial refinement alone is insufficient.

\begin{table}[!htb]
\centering
\caption{Performance for the twelve consecutive Parisian Puts. $E_\infty$ is the maximum absolute difference from \cref{tab:surfaceprices}. Times include setup and all twelve prices. Extrapolations include all contributing grids, with CTMC eigendecompositions at the same spatial resolution counted only once.}
\label{tab:surfacecost}
\small
\begin{tabular}{lrr}
\toprule
Method & $E_\infty$ & Time (s) \\
\midrule
Spectral, $M = 64$, $J = 96$ & $4.33 \times 10^{-5}$ & 0.86 \\
Spectral, $M = 64$, $J = 192$ & $9.51 \times 10^{-6}$ & 1.08 \\
Spectral, $M = 64$, $J = 384$ & $1.59 \times 10^{-6}$ & 1.50 \\
FD, coarse extrapolation & $1.81 \times 10^{-5}$ & 6.11 \\
FD, fine extrapolation & $4.20 \times 10^{-6}$ & 12.49 \\
CTMC, spatial extrapolation & $3.13 \times 10^{-5}$ & 1.84 \\
CTMC, space-time extrapolation & $1.71 \times 10^{-5}$ & 14.35 \\
\bottomrule
\end{tabular}
\end{table}

At $M = 64$, $J = 192$, spectral setup takes $0.69$ s, history and kernel assembly $0.39$ s, and all twelve Volterra solves less than $0.01$ s. At discrepancies below $2 \times 10^{-5}$, \cref{tab:surfacecost} shows a substantial speed advantage over extrapolated FD and CTMC, although coarse CTMC is competitive at lower accuracy. Fine FD agrees with the refined spectral surface within $4.2 \times 10^{-6}$. All timings are indicative single-threaded measurements of our implementations.

At $M = 64$, $J = 192$, the terminal-history correction for $K_S = B$ reduces the maximum discrepancy across the surface from about $2.0 \times 10^{-5}$ to $9.5 \times 10^{-6}$. Each surface is measured against a refined surface computed with the same treatment of the terminal history. With correction, refinement from $J = 768$ to $1536$ at $M = 192$ changes prices by less than $3.5 \times 10^{-7}$.

\subsection{Cumulative Parisian option surface} \label{sec:cumsurface}

We now consider the same twelve contracts with cumulative monitoring, using the spectral, CTMC and FD methods. Since $S_* = B$, the occupation-time distribution has no endpoint masses.

\paragraph{Spectral approximation.}
The reference prices are computed using the diffusion eigenbasis, dense exponentiation with $M = 128$, $F = 256$ and the filter \eqref{eq:cosfilter}. As expected, the cumulative Parisian prices in \cref{tab:cumsurface} are below their consecutive counterparts in \cref{tab:surfaceprices}.

\begin{table}[!htb]
\centering
\caption{Cumulative down-and-out Put prices on the twelve-bucket surface.
The reference uses $M = 128$, $F = 256$ and dense exponential actions.}
\label{tab:cumsurface}
\begin{tabular}{rrrrr}
\toprule
$\ell$ & $K_S = 95$ & $K_S = 100$ & $K_S = 105$ & $K_S = 110$ \\
\midrule
$1/6$ & 0.00064830 & 0.02357298 & 0.26203603 & 0.91364593 \\
$1/4$ & 0.00372032 & 0.05719441 & 0.42222213 & 1.30746030 \\
$1/2$ & 0.05331486 & 0.28721726 & 1.11349575 & 2.68741866 \\
\bottomrule
\end{tabular}
\end{table}

At $F = 128$, the maximum discrepancies from the reference for $M = 48,64,96,128$ are $2.21 \times 10^{-5}$, $1.20 \times 10^{-5}$, $1.86 \times 10^{-6}$ and $1.06 \times 10^{-6}$, respectively. At $M = 128$, increasing $F$ from $128$ to $256$ accounts for the remaining discrepancy. Both spatial and Fourier refinement are therefore necessary.

We also tested an inversion based on the integrated payoff $(\ell - A_T)^+ g(S_T)$, differentiated with respect to $\ell$ by a weighted local polynomial fit of degree five. With $M = 64$ and the filtered inversion at $F = 512$ as reference, it reduces the maximum discrepancy of the exponential filter from $1.41 \times 10^{-3}$ to $4.84 \times 10^{-5}$ at $F = 32$ and from $5.14 \times 10^{-5}$ to $5.23 \times 10^{-6}$ at $F = 64$. At $F = 128,256$ the exponential filter is more accurate and is retained in subsequent experiments.

\paragraph{CTMC settings.}
Let $L_{k,d}$ denote the generator in bucket $k$ of the nearest-neighbor chain of \cref{sec:ctmcbench} on the full domain, with rates \eqref{eq:ctmcrate} and absorption at the outer nodes. The reward vector $c_{k,d}$ is one below $B$ and zero above it. At $B$, the bias arising from the positive holding time is reduced by assigning the fraction of the speed measure of the centered cell below the barrier,
\begin{equation} \label{eq:ctmcreward}
c_{k,d}(B) = \frac{\varsigma_k(B^-)^{-2}} {\varsigma_k(B^-)^{-2} +  \varsigma_k(B^+)^{-2}}.
\end{equation}
The occupation-time transform is computed using the tilted generator $L_{k,d} + \iu \xi \operatorname{diag}(c_{k,d})$ and the same COS filter as in the spectral method. The semigroup action is approximated using the three-stage Radau IIA stability function
\[
R(z) = \frac{1 + 2z/5 + z^2/20} {1 - 3z/5 + 3z^2/20 - z^3/60},
\]
with $\max(8,\lceil |\xi| \Delta t_k/0.35 \rceil)$ substeps and tridiagonal partial-fraction solves. At $F = 128$, the maximum discrepancies for $n = 40,80,160$ are $2.74 \times 10^{-3}$, $6.81 \times 10^{-4}$ and $1.69 \times 10^{-4}$, respectively, supporting the use of second-order spatial extrapolation $(4 U_{2n} - U_n)/3$. The reported computational cost includes both component runs.

\paragraph{FD settings.}
We use centered spatial differences, implicit Euler diffusion and a grid in the remaining occupation allowance. Each step of width $1/J$ shifts the allowance by one cell below $B$, leaves it unchanged above $B$, and uses interpolation with the fractional reward \eqref{eq:ctmcreward} at $B$. Exhausted allowances have zero value, while evaluation at $\ell$ averages adjacent cells. The cost comparison uses first-order temporal and second-order spatial extrapolation with $n = 160,320$ and $J = 384,768$. Increasing the temporal resolution to $J = 768,1536$ reduces the discrepancy from the spectral reference to $1.08 \times 10^{-6}$. Unlike the spectral and CTMC methods, the FD solver provides a reference independent of Fourier inversion.

\subsection{Joint pricing of strikes, durations and maturities with nonzero drift} \label{sec:cumdriftnum}

We set $r = 0.05$, $q = 0$ and $b_k(s) = 0.05s$ on the same surface, with buckets fixed in calendar time. For each convention we price $36$ contracts with $K_S \in \{95,100,105,110\}$, $\ell \in \{1/12,1/6,1/4\}$ and $T \in \{1/2,3/4,1\}$. Prices include $e^{-r T}$. The cumulative Chebyshev solver uses the common COS interval $[0,1]$. For each monitoring convention the reference for the joint pricing comparison is the fine extrapolated FD surface. The consecutive solver uses the boundary-compatible representation with $\epsilon = 0.035$.

For CTMC the drifted rates are
\[
 a_{i,k}^{\pm} = a_{i,k} \pm \frac{b_k(x_i)}{2d}.
\]
They are nonnegative on the tested grids, with diagonal $-(a_{i,k}^+ + a_{i,k}^-)$ including killed transitions. The reward at $B$ is unchanged. Cumulative CTMC propagates with the transpose of the tilted generator using centered $[6/7]$ Pad\'e and $L = \max(4,\lceil \pi n_f/48\rceil)$ substeps at $\xi_{n_f} = \pi n_f$. Here $n_f$ is the frequency index $n$ of \eqref{eq:cosprice}, written with a subscript to distinguish it from the number of price intervals. Cumulative FD propagates the joint price and occupation distribution by the adjoint of the preceding implicit diffusion and allowance update, discarding mass beyond the largest duration and including half the mass at a grid-aligned cutoff. Both forward solvers share propagation across all contracts and reproduce their backward counterparts to within $1.3 \times 10^{-14}$ at identical resolutions.

For consecutive spectral and CTMC solvers, kernel moments are assembled once on $[0,1]$ and restricted to each maturity. The drifted chain uses discrete harmonic lifts with value one at $B$ and zero at the outer barrier, including their changes between buckets. The barrier equation weights the two return contributions by $a_{i,k}^+$ and $a_{i,k}^-$ and retains the holding-time derivative. Terminal histories and barrier solves are recomputed for each maturity. The FD solver for consecutive contracts prices each contract separately. A forward formulation in price and age could share propagation across strikes and maturities for each duration, as the cumulative FD solver does, but was not implemented.

The Chebyshev mesh has $E = 13$ elements (the ten layers and three additional strike locations), of maximum width $5$. At $F = 192$, $[6/7]$ Pad\'e and monthly buckets, we refine $p$ using $L_k = \max(4,\lceil \pi n_f/48\rceil)$. The reference in \cref{tab:chebdegree} is CTMC extrapolated from $n = 160,320$ at the same $F$, largely isolating spatial and propagation discrepancies from inversion. This fixed-cutoff refinement test has a different objective from the full pricing comparison against FD, which includes inversion discrepancies.

\begin{table}[!htb]
\centering
\caption{Multidomain spatial refinement at $F=192$ for the 36 cumulative contracts with nonzero drift. $N_h$ includes the internal matching nodes. Times include setup and all prices. The discrepancies are relative to spatially extrapolated CTMC at the same cutoff.}
\label{tab:chebdegree}
\begin{tabular}{rrrr}
\toprule
$p$ & $N_h$ & Maximum discrepancy & Time (s) \\
\midrule
4 & 51 & $4.35 \times 10^{-4}$ & 0.85 \\
5 & 64 & $2.09 \times 10^{-5}$ & 0.94 \\
6 & 77 & $2.30 \times 10^{-6}$ & 1.07 \\
7 & 90 & $5.97 \times 10^{-8}$ & 1.20 \\
8 & 103 & $6.95 \times 10^{-8}$ & 1.44 \\
12 & 155 & $5.59 \times 10^{-8}$ & 2.23 \\
\bottomrule
\end{tabular}
\end{table}

Discrepancies decrease rapidly through degree seven and then plateau at the resolution of the combined propagation and reference errors. For $p = 7,8$ the computed spectra of the reduced matrices $A_{k,h}(n\pi)$, $0 \le n \le 384$, lie in the open left half-plane in all twelve buckets, but their Hermitian parts have positive eigenvalues. These diagnostics establish neither a spatial convergence rate nor uniform stability under refinement. In a zero-drift test at $F = 64$, $p = 8$, the Chebyshev surface agrees with a layerwise Green's function resolvent to $1.06 \times 10^{-8}$. For the timing comparison we use $L_k = \max(2,\lceil \pi n_f/96\rceil)$, with empirical substep counts and independent Fourier refinement.

\begin{table}[!htb]
\centering
\caption{Comparison for the $36$-contract surfaces with nonzero drift. $E_\infty$ is the maximum absolute difference from the fine extrapolated FD surface for the corresponding convention. Differences below $10^{-6}$ for cumulative and $2 \times 10^{-5}$ for consecutive contracts are not resolved and are shown as upper bounds. Times include setup and all prices, and, for extrapolation, every component run. $n$ denotes intervals per side.}
\label{tab:cumdriftcost}
\small
\setlength{\tabcolsep}{4pt}
\renewcommand{\arraystretch}{1.1}
\resizebox{\textwidth}{!}{%
\begin{tabular}[t]{@{}lrr@{}}
\toprule
\multicolumn{3}{@{}l}{\emph{Cumulative}} \\
Method & \(E_\infty\) & Time (s) \\
\midrule
Chebyshev, \(p=7\), \(F=256\) & \(< 10^{-6}\) & 1.34 \\
Chebyshev, \(p=7\), \(F=384\) & \(< 10^{-6}\) & 2.43 \\
Chebyshev, \(p=8\), \(F=384\) & \(< 10^{-6}\) & 3.02 \\
Chebyshev, \(p=12\), \(F=384\) & \(< 10^{-6}\) & 5.34 \\
Chebyshev, \(p=12\), \(F=768\) & \(< 10^{-6}\) & 15.03 \\
Forward CTMC, \(n=80,160\), \(F=256\) & \(1.08 \times 10^{-6}\) & 1.59 \\
Forward CTMC, \(n=160,320\), \(F=256\) & \(< 10^{-6}\) & 3.09 \\
Forward CTMC, \(n=160,320\), \(F=384\) & \(< 10^{-6}\) & 6.44 \\
Forward FD, coarse extrapolation & \(1.07 \times 10^{-5}\) & 0.29 \\
\addlinespace
Forward FD, fine (reference) & -- & 2.40 \\
\bottomrule
\end{tabular}%

\hspace{1em}%
\begin{tabular}[t]{@{}lrr@{}}
\toprule
\multicolumn{3}{@{}l}{\emph{Consecutive}} \\
Method & \(E_\infty\) & Time (s) \\
\midrule
Spectral, \(M=64\), \(J=96\) & \(8.61 \times 10^{-5}\) & 1.39 \\
Spectral, \(M=64\), \(J=192\) & \(< 2 \times 10^{-5}\) & 1.91 \\
Spectral, \(M=96\), \(J=384\) & \(2.55 \times 10^{-5}\) & 3.80 \\
Spectral, \(M=128\), \(J=768\) & \(2.14 \times 10^{-5}\) & 8.09 \\
Spectral, \(M=160\), \(J=1536\) & \(< 2 \times 10^{-5}\) & 17.60 \\
CTMC, \(n=40,80\), \(J=384,768\) & \(5.98 \times 10^{-4}\) & 0.66 \\
CTMC, \(n=80,160\), \(J=768,1536\) & \(8.94 \times 10^{-5}\) & 2.03 \\
CTMC, \(n=160,320\), \(J=1536,3072\) & \(< 2 \times 10^{-5}\) & 13.32 \\
FD, coarse extrapolation & \(1.75 \times 10^{-4}\) & 2.15 \\
\addlinespace
FD, fine (reference) & -- & 16.52 \\
\bottomrule
\end{tabular}
}
\end{table}

\begin{figure}[!htb]
\vspace{2\baselineskip}
\centering
\includegraphics[width=\textwidth]{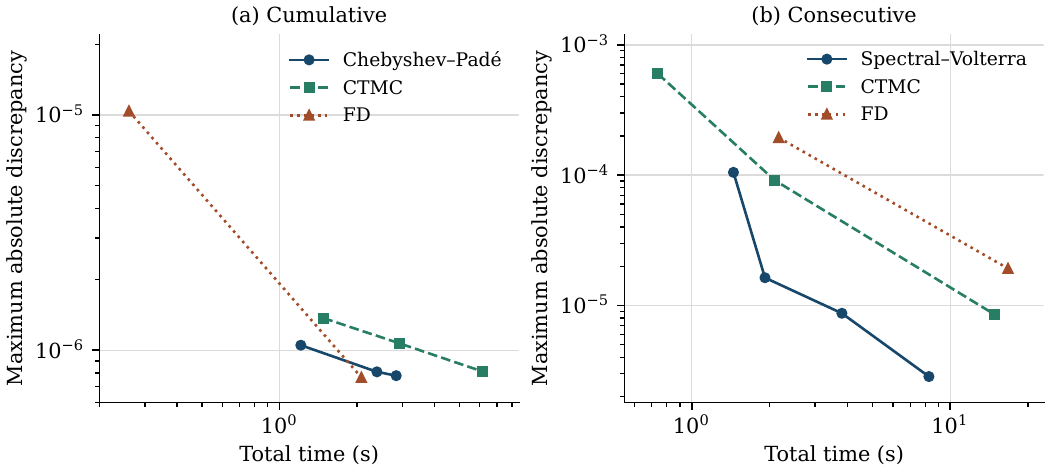}
\caption{Cost and maximum absolute discrepancy from the fine extrapolated FD surface for the two 36-contract surfaces with nonzero drift. Both axes are logarithmic. Downward triangles mark discrepancies below the indicated agreement threshold and are plotted at that threshold. The open square below the threshold shows the time of the FD reference, not a measured discrepancy.}
\label{fig:costaccuracy}
\end{figure}

In \cref{tab:cumdriftcost}, cumulative CTMC uses spatial extrapolation. Cumulative FD uses \eqref{eq:fdjoint} with grid triplets $(n,J)$ given by $(40,192),(80,384),(160,768)$ and $(80,384),(160,768),(320,1536)$, where $J$ counts steps to the longest maturity. For consecutive FD they are $(80,96),(160,192),(320,384)$ and $(160,192),(320,384),(640,768)$. Consecutive CTMC extrapolates first in space and then at first order in time. For $K_S = 105$, $\ell = 1/4$ and increasing maturities, the reference cumulative prices are $1.00971323$, $0.52203101$, $0.31895835$ and the consecutive prices are $1.92735344$, $1.16018005$, $0.76068551$. Cumulative prices are below their consecutive counterparts for all $36$ contracts.

To assess the uncertainty of the cumulative reference, we compute an additional Chebyshev surface with $p = 12$ and $F = 768$. Doubling $F$ from $384$ to $768$ changes this surface by $2.25 \times 10^{-7}$. The finer Chebyshev surface differs from extrapolated FD by $6.60 \times 10^{-7}$, and fine CTMC at $F = 384$ differs from FD by $5.31 \times 10^{-7}$. By comparison, refining the Galerkin calculation from $M = 160$ to $192$ at $F = 384$ changes the surface by $9.57 \times 10^{-7}$. These results support an agreement threshold of $10^{-6}$ rather than a ranking of the methods below this scale.

For consecutive contracts, the spectral calculation with $(M,J) = (160,1536)$ and the fine CTMC extrapolation differ from fine FD by $1.92 \times 10^{-5}$ and $1.37 \times 10^{-5}$, respectively. Their mutual discrepancy is $8.48 \times 10^{-6}$. From $(M,J) = (64,192)$ onward, spectral discrepancies from FD do not exceed $2.6 \times 10^{-5}$. We use $2 \times 10^{-5}$ as the reporting threshold and do not rank the methods by discrepancies below about $2.5 \times 10^{-5}$.

All times in \cref{tab:tiledhigh,tab:cumdriftcost} and in the corresponding Galerkin comparison are wall-clock measurements from one sequential session on an AMD EPYC 9V74, using one BLAS thread and excluding first-time compilation of numerical kernels. No other experiments were run concurrently in that session. Process CPU times agree with wall-clock times to within about $2\%$. The other timings, namely those in \cref{tab:tiledfd,tab:surfacecost}, the spectral timings quoted after \cref{tab:tiledfd} and those of \cref{app:krylov} other than \cref{tab:galerkindrift}, come from separate runs and are indicative.

\Cref{fig:costaccuracy} summarizes the comparison. At the cumulative agreement threshold, Chebyshev with $p = 7$, $F = 256$ takes $1.34$ s, compared with $1.59$ s for CTMC with $n = 80,160$, $3.09$ s for fine CTMC at the same cutoff and $2.40$ s for the fine FD reference. Galerkin--Krylov at $M = 128$, $F = 256$ takes $6.13$ s and differs from FD by $1.84 \times 10^{-6}$. Chebyshev is competitive with CTMC and FD, with coarse FD particularly efficient at lower accuracy.

For consecutive contracts, $(M,J) = (64,192)$ reaches the level of agreement observed under further spectral refinement in $1.91$ s. The fine CTMC and FD extrapolations take $13.32$ s and $16.52$ s, respectively. Coarse CTMC remains competitive at lower accuracy. These timings quantify the benefit of the spectral--Volterra construction in the tested configurations, including the separate-contract FD implementation described above.

\subsection{Monitoring barrier inside a volatility layer and nonzero drift} \label{sec:generalnum}

We fix $\ell = 1/4$ and the four strikes of the surface test, taking $S_* = 97,B,104$ and zero initial age. The first test has $B = 101.5$ inside $(100,103)$ and zero drift, while the second has $B = 100$ and $b_k(s) = 0.05s$. Values are undiscounted (multiply the second set by $e^{-0.05}$ for $r = 0.05$, $q = 0$). We insert $B$ into the spatial partition and construct the bases on $D$, $D^-$ and $D^+$. Off-barrier values follow from the first-passage representation with the same integration by parts and corrected interpolation.

The reference is the independent implicit FD solver with age shifts, centered drift differences and harmonic interface variances, extrapolated at $n = 160,320$ intervals per 20 price units and $J = 768,1536$. We compare direct drift projection and the conjugated representation with harmonic lifting of \cref{sec:driftgauge}. Zero-frequency eigendecompositions in the latter have eigenvector condition numbers below $2.34$. The kernel correction uses $\epsilon = 0.035$.

\begin{table}[!htb]
\centering
\caption{Selected consecutive Put values, $K_S=105$, $\ell=1/4$, and maximum discrepancy over all twelve (initial price, strike) combinations. FD extrapolation is the reference separately for each model. All values are undiscounted.}
\label{tab:general}
\small
\begin{tabular}{lrrrr}
\toprule
Method ($M,J$) & $S_*=97$ & $S_*=B$ & $S_*=104$ & $E_\infty$ \\
\midrule
\multicolumn{5}{l}{\emph{Barrier inside a layer, zero drift}} \\
Spectral, $64, 192$ & 0.40603211 & 0.75435381 & 0.86159336 & $1.65 \times 10^{-5}$ \\
Spectral, $96, 384$ & 0.40603454 & 0.75435841 & 0.86159755 & $6.14 \times 10^{-6}$ \\
Spectral, $128, 768$ & 0.40603493 & 0.75435913 & 0.86159823 & $4.58 \times 10^{-6}$ \\
FD extrapolated & 0.40603514 & 0.75436088 & 0.86159957 & -- \\
\midrule
\multicolumn{5}{l}{\emph{Barrier at 100, nonzero drift}} \\
Direct drift, $64, 192$ & 0.62508578 & 0.79898515 & 0.80333693 & $3.62 \times 10^{-3}$ \\
Direct drift, $128, 768$ & 0.62530779 & 0.79934070 & 0.80344038 & $1.81 \times 10^{-3}$ \\
Conjugated, $48, 192$ & 0.62552490 & 0.79969073 & 0.80353732 & $7.53 \times 10^{-6}$ \\
Conjugated, $64, 384$ & 0.62552177 & 0.79968677 & 0.80353474 & $8.07 \times 10^{-6}$ \\
Conjugated, $96, 768$ & 0.62552436 & 0.79969017 & 0.80353680 & $1.22 \times 10^{-6}$ \\
Conjugated, $128, 768$ & 0.62552255 & 0.79968756 & 0.80353551 & $6.91 \times 10^{-6}$ \\
FD extrapolated & 0.62552476 & 0.79969035 & 0.80353702 & -- \\
\bottomrule
\end{tabular}
\end{table}

\Cref{tab:general} confirms that neither barrier alignment nor $S_* = B$ is required. For nonzero drift at $M = 128$, $J = 768$, conjugation reduces the discrepancy from $1.81 \times 10^{-3}$ to $6.91 \times 10^{-6}$. Refinement is nonmonotone, so the smaller discrepancy at $M = 96$ is not a reliable error estimate.

To investigate this behavior we keep $J = 768$ fixed and extend the calculation to $M = 160,192$. The maximum changes over the twelve prices between successive resolutions $M = 96,128,160,192$ are $8.13 \times 10^{-6}$, $1.06 \times 10^{-6}$ and $1.38 \times 10^{-6}$. For the same contracts with $B = 100$ and zero drift they are $1.03 \times 10^{-6}$, $2.67 \times 10^{-8}$ and $3.51 \times 10^{-10}$. In the $M = 192$ calculation, replacing only the first-passage kernels or only the terminal histories by those for $M = 96$ changes the four barrier prices by at most $4.28 \times 10^{-6}$ and $3.53 \times 10^{-6}$, respectively. Both components therefore contribute.

Reducing the short-time cutoff from $0.035$ to $0.015$ changes the prices by at most $1.51 \times 10^{-8}$, and doubling the Gauss--Legendre degree used for the conjugated operator, harmonic lifts and transfer matrices changes them by less than $2 \times 10^{-12}$. The results point to spatial truncation in the drifted kernel and terminal-history calculations. Further refinement of the drifted derivative approximation is left for future work.

\section{Conclusion} \label{sec:conclusion}

We have developed two analytical reductions of European Parisian pricing under local volatility that is piecewise constant in price and time. For cumulative contracts, the Fourier transform of the payoff-weighted occupation measure satisfies a family of one-dimensional Feynman--Kac equations. The representation retains the dependence on the terminal payoff and identifies the endpoint masses through killed diffusion propagators. Filtered cosine inversion recovers prices at continuity points of the occupation distribution. For consecutive contracts, conditioning on first passage and imposing spatial transmission yield a scalar Volterra equation for the barrier value with an integrable inverse-square-root kernel.

For the latter equation, we establish uniform first-passage kernel estimates across calendar buckets and a comparison principle. For zero drift, an exact strip representation gives an exponentially small short-time remainder after subtraction of the local half-line kernel. A reduction to a Volterra equation of the second kind establishes existence and regularity, and the probabilistic maximum principle identifies the unique solution with the actual barrier value. The leading square-root term at the onset of possible knockout has an explicit coefficient, and the residual is H\"older continuous with every exponent below one before and at the onset. These results give a probabilistic foundation for the reduction and motivate the numerical treatment of the singularities. With exact kernels, linear product integration satisfies a discrete maximum principle and admits convergence estimates under the stated regularity conditions.

The numerical implementations exploit the layered spatial structure. Multidomain Chebyshev approximation and subdiagonal Pad\'e propagation replace dense global factorizations by banded solves for cumulative contracts. This construction is competitive with the FD and CTMC benchmarks on the tested joint-pricing surface and substantially faster than global Galerkin propagation. For consecutive contracts, the spectral first-passage kernels, singularity corrections and quadratic product integration achieve the observed level of agreement at substantially lower cost than the fine FD and CTMC calculations. Intermediate quantities can be reused across strikes, durations and maturities, and both pricing constructions accommodate nonzero drift and different barrier locations. In the consecutive case the conjugation and harmonic lifting improve the accuracy of the drifted boundary derivatives. These performance findings concern the tested implementations and do not imply a uniform convergence rate or a general speed advantage.

Extending the continuous well-posedness and probabilistic identification results to nonzero drift, establishing uniform stability of constrained Chebyshev--Pad\'e propagation, and proving convergence of the higher-order Volterra discretization under joint spatial and temporal refinement remain open. Further work may address very short Parisian durations, more general layered models and extensions to early exercise.


\section*{Acknowledgments}

\noindent During the preparation of this work, the author used GPT-6 Astra and Claude Opus 5.5 to assist in checking mathematical arguments, reviewing Python source code and editing the manuscript. The author reviewed and edited the output and takes full responsibility for the content of the manuscript.

\printbibliography[title={References}]

@article{ChesneyJeanblancYor1997,
  author = {Chesney, M. and {Jeanblanc-Picqu{\'e}}, M. and Yor, M.},
  title = {Brownian excursions and {Parisian} barrier options},
  journal = {Advances in Applied Probability},
  year = {1997},
  volume = {29},
  pages = {165--184},
}

@article{BernardLeCourtoisQuittardPinon2005,
  author = {Bernard, C. and {Le Courtois}, O. and Quittard-Pinon, F.},
  title = {A new procedure for pricing {Parisian} options},
  journal = {Journal of Derivatives},
  year = {2005},
  volume = {12},
  number = {4},
  pages = {45--53},
}

@article{DassiosLim2013,
  author = {Dassios, A. and Lim, J. W.},
  title = {{Parisian} option pricing: a recursive solution for the density of the {Parisian} stopping time},
  journal = {SIAM Journal on Financial Mathematics},
  year = {2013},
  volume = {4},
  pages = {599--615},
}

@article{AnderluhVanDerWeide2009,
  author = {Anderluh, J. H. M. and van der Weide, J. A. M.},
  title = {Double-sided {Parisian} option pricing},
  journal = {Finance and Stochastics},
  year = {2009},
  volume = {13},
  pages = {205--238},
}

@article{DassiosZhang2016,
  author = {Dassios, A. and Zhang, Y. Y.},
  title = {The joint distribution of {Parisian} and hitting times of {Brownian} motion with application to {Parisian} option pricing},
  journal = {Finance and Stochastics},
  year = {2016},
  volume = {20},
  pages = {773--804},
}

@article{Hugonnier1999,
  author = {Hugonnier, J.},
  title = {The {Feynman--Kac} formula and pricing occupation time derivatives},
  journal = {International Journal of Theoretical and Applied Finance},
  year = {1999},
  volume = {2},
  number = {2},
  pages = {153--178},
}

@article{Linetsky1999,
  author = {Linetsky, V.},
  title = {Step options},
  journal = {Mathematical Finance},
  year = {1999},
  volume = {9},
  number = {1},
  pages = {55--96},
}

@article{Moraux2002,
  author = {Moraux, F.},
  title = {On cumulative {Parisian} options},
  journal = {Finance},
  year = {2002},
  volume = {23},
  note = {Special issue},
  url = {https://hal.science/halshs-00071099}
}

@article{HaberSchonbucherWilmott1999,
  author = {Haber, R. J. and Sch{\"o}nbucher, P. J. and Wilmott, P.},
  title = {Pricing {Parisian} options},
  journal = {Journal of Derivatives},
  year = {1999},
  volume = {6},
  number = {3},
  pages = {71--79}
}

@article{VetzalForsyth1999,
  author = {Vetzal, K. R. and Forsyth, P. A.},
  title = {Discrete {Parisian} and delayed barrier options: a general numerical approach},
  journal = {Advances in Futures and Options Research},
  year = {1999},
  volume = {10},
  pages = {1--16}
}

@article{AvellanedaWu1999,
  author = {Avellaneda, M. and Wu, L.},
  title = {Pricing {Parisian}-style options with a lattice method},
  journal = {International Journal of Theoretical and Applied Finance},
  year = {1999},
  volume = {2},
  number = {1},
  pages = {1--16},
}

@article{ZhuChen2013,
  author = {Zhu, S.-P. and Chen, W.-T.},
  title = {Pricing {Parisian} and {Parasian} options analytically},
  journal = {Journal of Economic Dynamics and Control},
  year = {2013},
  volume = {37},
  pages = {875--896},
}

@article{ZhangLi2023,
  author = {Zhang, G. and Li, L.},
  title = {A general approach for {Parisian} stopping times under {Markov} processes},
  journal = {Finance and Stochastics},
  year = {2023},
  volume = {27},
  pages = {769--829},
}

@article{LiuYangZhang2026,
  author = {Liu, Y. and Yang, N. and Zhang, G.},
  title = {Pricing {American Parisian} options under general time-inhomogeneous {Markov} models},
  journal = {Quantitative Finance},
  year = {2026},
  volume = {26},
  pages = {393--418},
}

@article{PindzaMoutsinga2026,
  author = {Pindza, E. and {Bambe Moutsinga}, C. R.},
  title = {Interface-aligned {Chebyshev} integral-tau methods for occupation-time and {Parisian} option pricing},
  journal = {Frontiers in Applied Mathematics and Statistics},
  year = {2026},
  volume = {12},
  pages = {1944707},
}

@article{LiptonSepp2011,
  author = {Lipton, A. and Sepp, A.},
  title = {Filling the gaps},
  year = {2011},
  journal = {Risk},
  month = oct,
  pages = {66--71},
}

@misc{ItkinMuravey2026,
  author = {Itkin, A. and Muravey, D.},
  title = {Spectral pricing of corridor products under layered local volatility},
  year = {2026},
  eprint = {2611.23587},
  archivePrefix = {arXiv},
  primaryClass = {q-fin.PR},
}

@misc{Itkin2026NRA,
  author = {Itkin, A.},
  title = {Nonlinear range accruals under time-dependent local volatility},
  url    = {https://papers.ssrn.com/sol3/papers.cfm?abstract_id=7722324},
  note   = {SSRN: 7722324},
  year = {2026}
}

@unpublished{ItkinMuraveyAsian2026,
  author = {Itkin, A. and Muravey, D.},
  title = {Spectral pricing of {Asian} options under tiled local volatility},
  year = {2026},
  note = {Working paper}
}

@article{FangOosterlee2008,
  author = {Fang, F. and Oosterlee, C. W.},
  title = {A novel pricing method for {European} options based on {Fourier}-cosine series expansions},
  journal = {SIAM Journal on Scientific Computing},
  year = {2008},
  volume = {31},
  number = {2},
  pages = {826--848},
}

@article{KhaliqVossYousuf2007,
  author = {Khaliq, A. Q. M. and Voss, D. A. and Yousuf, M.},
  title = {Pricing exotic options with {L}-stable {Pad\'e} schemes},
  journal = {Journal of Banking and Finance},
  year = {2007},
  volume = {31},
  pages = {3438--3461},
}

@article{MoretNovati2004,
  author = {Moret, I. and Novati, P.},
  title = {{RD}-rational approximations of the matrix exponential},
  journal = {BIT Numerical Mathematics},
  year = {2004},
  volume = {44},
  pages = {595--615},
}

@article{EshofHochbruck2006,
  author = {van den Eshof, J. and Hochbruck, M.},
  title = {Preconditioning {Lanczos} approximations to the matrix exponential},
  journal = {SIAM Journal on Scientific Computing},
  year = {2006},
  volume = {27},
  pages = {1438--1457},
}

@article{WuWu2026,
  author = {Wu, J. X. and Wu, T.},
  title = {Pricing {Parisian} and {ParAsian} options by a vectorized binomial or trinomial tree},
  journal = {Journal of Futures Markets},
  year = {2026},
  volume = {46},
  number = {8},
  pages = {1380--1389},
}

@Article{ItkinLiptonMuraveyMulti,
  author       = {A. Itkin and A. Lipton and D. Muravey},
  journal      = {Frontiers of Mathematical Finance},
  title        = {Multilayer heat equations: application to finance},
  volume       = {1},
  number       = {1},
  year         = {2022},
  pages        = {99--135},
}

@book{Lieberman1996,
  author    = {Lieberman, Gary M.},
  title     = {Second Order Parabolic Differential Equations},
  publisher = {World Scientific},
  address   = {Singapore},
  year      = {1996}
}

@book{BorodinSalminen2002,
  author    = {Borodin, Andrei N. and Salminen, Paavo},
  title     = {Handbook of {B}rownian Motion: Facts and Formulae},
  edition   = {2},
  publisher = {Birkh{\"a}user},
  address   = {Basel},
  year      = {2002}
}

@book{SamkoKilbasMarichev1993,
  author    = {Samko, Stefan G. and Kilbas, Anatoly A. and Marichev, Oleg I.},
  title     = {Fractional Integrals and Derivatives: Theory and Applications},
  publisher = {Gordon and Breach},
  address   = {Yverdon},
  year      = {1993}
}

@book{Trefethen2000,
  author    = {Trefethen, Lloyd N.},
  title     = {Spectral Methods in {MATLAB}},
  publisher = {SIAM},
  address   = {Philadelphia},
  year      = {2000},
  doi       = {10.1137/1.9780898719598}
}

\section*{Disclosure statement}

The author declares no conflict of interest.

\section*{Funding}

No funding was received.

\section*{Disclaimer}

The opinions expressed here are the author's own and do not represent the views of his employer.

\appendix

\appendixpage
\numberwithin{equation}{section}
\setcounter{equation}{0}

\section{Galerkin propagation and exponential-action tests} \label{app:krylov}

\subsection{Occupation matrix and bucket recursion}

Use the spectral construction on $\Omega = D$. The occupation matrix is
\begin{equation} \label{eq:occupationmatrix}
(C_k)_{mn} = \int_{B_-}^B e_m^{(k,D)}(s) e_n^{(k,D)}(s) \, m_k(\dd s).
\end{equation}
Let $\boldsymbol{g}_K^D$ be the terminal coefficient vector. For a given $\xi$, the recursion is
\begin{equation} \label{eq:cumrecursion}
z_K = E_K(\Delta t_K,\xi) \boldsymbol{g}_K^D, \qquad
z_k = E_k(\Delta t_k,\xi) R_k z_{k + 1}, \qquad k = K - 1, \dots, 1.
\end{equation}
Then $\Phi_g(\xi) \simeq \boldsymbol{e}_1^D(S_*)^\top z_1$. The operator and the transfer matrices do not depend on the payoff. For several strikes, one can apply the same matrix products to a matrix whose columns are the terminal coefficients of the different payoffs. For a fixed initial price, propagating the evaluation row through the matrix products once per frequency is another option. This also permits joint pricing at several maturities. Use a common inversion interval $[0,T_{\max}]$ and frequencies $\xi_n = n\pi/T_{\max}$. At each requested bucket endpoint the propagated row is contracted with the payoff coefficients of that bucket, before applying the transfer to the next basis. The measure for maturity $T \le T_{\max}$ is supported on $[0,T]$, and its cosine expansion on the common interval is valid with the same endpoint-mass treatment. Convergence of the inversion must be checked at the shorter maturities and durations. The same forward construction applies to the CTMC generator, without a change of spatial basis.

The jump of the integrand at $B$ limits the spatial convergence of the plain eigenfunction expansion, as in the range accrual problem of \cite{Itkin2026NRA}. The enrichment used there to represent derivative jumps can be adapted to a single monitoring interface. The baseline construction in \eqref{eq:cumrecursion} uses the unenriched basis. With enrichment, all operators and the inter-bucket projections must instead be formed in the enlarged trial space, including its mass matrix if the basis is not orthonormal. We do not assume that the higher-order convergence observed for Asian averages carries over to this discontinuous integrand.

\subsection{Stability of the projected equation} \label{sec:galstable}

\begin{proposition}[Uniform Galerkin stability] \label{prop:galstable}
For a real bounded integrand $c$ and any real $\xi$, set $\alpha_k = \lambda_{\max}(-\Lambda_k + (D_k + D_k^\top)/2)$. For every truncation dimension $M$,
\begin{equation} \label{eq:stability}
\|E_k(\theta,\xi)\|_2 \le e^{\theta \alpha_k}, \qquad \theta \ge 0,
\qquad \alpha_k \le \|b_k / \varsigma_k\|_\infty^2.
\end{equation}
In the driftless case $\alpha_k = -\mu_1^{(k,\Omega)}$. Moreover,
\[
\|R_k\|_2 \le \operatorname*{ess\,sup}_{s \in \Omega} \frac{\varsigma_{k + 1}(s)}{\varsigma_k(s)}.
\]
\end{proposition}

\begin{proof}
The matrix $C_k[c]$ is real symmetric, so the Hermitian part of $H_k(\xi)$ in \eqref{eq:matrixgenerator} is $-\Lambda_k + (D_k + D_k^\top)/2$. Differentiating the squared Euclidean norm of the solution of \eqref{eq:matrixgenerator} and applying Gronwall's inequality proves the first estimate. For a trial function $v$, integration by parts, using the Dirichlet and interface conditions, gives
\[
\operatorname{Re}\langle v,\mathcal{L}_k v\rangle_{L^2(\Omega,m_k)}
= -\int_\Omega |v'|^2 \, \dd s + \operatorname{Re}\int_\Omega \frac{2 b_k}{\varsigma_k^2} \bar v v' \, \dd s.
\]
Young's inequality bounds the right-hand side by
\[
-\frac{1}{2} \int_\Omega |v'|^2 \, \dd s + \left\|\frac{b_k}{\varsigma_k}\right\|_\infty^2 \|v\|_{L^2(\Omega,m_k)}^2.
\]
Orthonormality yields the bound on $\alpha_k$, independently of $M$ and $\xi$. For $b_k=0$ the Hermitian part is $-\Lambda_k$. Finally, $R_k$ represents orthogonal projection in the receiving measure $m_k$. The projection is contractive in that norm, and $\dd m_k / \dd m_{k+1} = \varsigma_{k+1}^2 / \varsigma_k^2$ gives the asserted transfer bound.
\end{proof}

The estimates control propagation in $L^2$ and do not by themselves control errors in spatial derivatives at an absorbing boundary.

\subsection{Rational Krylov exponential actions} \label{sec:krylovdetails}

For a fixed initial price, the row propagation described after \eqref{eq:cumrecursion} requires only one exponential action in each bucket for every frequency, irrespective of the number of strikes. Forming the full dense matrix exponential is unnecessary. The diffusion eigenvalues grow quadratically with their index, so the projected generator becomes stiff as $M$ increases. We use a shift-and-invert rational Krylov approximation, as in the matrix exponential constructions of \cite{MoretNovati2004,EshofHochbruck2006}.

Let $A = \Delta t_k H_k(\xi)$ be the dimensionless matrix for a column action. For the occupation matrix in \eqref{eq:occupationmatrix}, $0 \le C_k \le I$ in the sense of quadratic forms. We first center its imaginary contribution,
\[
\widetilde A = \Delta t_k \left[-\Lambda_k + D_k + \iu \xi \left(C_k - \tfrac{1}{2} I\right)\right], \qquad e^A v = e^{\iu \xi \Delta t_k / 2} e^{\widetilde A} v.
\]
In particular, $\|C_k - I/2\|_2 \le 1/2$. This reduces the bound on the norm of the imaginary part contributed by the occupation term. For a real shift $\sigma > 0$ outside the spectrum of $\widetilde A$, construct the subspace
\[
\mathcal{K}_m = \operatorname{span}\{v, B_\sigma v, \dots, B_\sigma^{m - 1} v\}, \qquad B_\sigma = (\sigma I - \widetilde A)^{-1}.
\]
For zero drift any positive shift is admissible by the dissipativity estimate \eqref{eq:stability}. For nonzero drift the same estimate supplies a sufficient condition $\sigma > \Delta t_k \alpha_k$. In the computations we factor $\sigma I - \widetilde A$ once and use triangular solves with this factorization rather than form the inverse. Arnoldi iteration with reorthogonalization gives a matrix $Q_m$ with orthonormal columns and first column $v / \|v\|_2$ for nonzero $v$. The approximation is
\begin{equation} \label{eq:krylovaction}
 e^A v \simeq e^{\iu \xi \Delta t_k / 2} \|v\|_2 Q_m \exp(Q_m^* \widetilde A Q_m) \boldsymbol{e}_1,
\end{equation}
where $\boldsymbol{e}_1$ is the first coordinate vector in $\mathbb{C}^m$. The zero vector requires no propagation. For a row action we apply the same formula to $A^\top$ and the transposed row, not to the Hermitian transpose of $A$. After propagation through bucket $k$ the row is multiplied by $R_k$ and passed to the next bucket. The terminal coefficient vectors are contracted with the final row. Thus the Krylov calculation is shared by all the strikes and Parisian durations.

For a dense matrix, one shifted LU factorization costs $O(M^3)$. Building the basis and projecting the original matrix cost $O(m M^2 + m^2 M)$ and the small exponential costs $O(m^3)$. The advantage over dense exponentiation when $m \ll M$ is a reduction in the number of large dense operations, not a reduction of the asymptotic cubic cost of factorization. At zero frequency and zero drift the action is evaluated directly using the diagonal diffusion generator. This shortcut does not apply to nonzero drift.

A practical test of the approximation is to compare two nested subspaces. Writing $z_m$ for the approximation in \eqref{eq:krylovaction}, we increase $m$ if
\[
\varepsilon_m = \frac{\|z_{m + 4} - z_m\|_2}{\|z_{m + 4}\|_2}
\]
exceeds a prescribed tolerance, with a small positive floor in the denominator. If the allowed subspace size is reached without acceptance, the action is computed by dense exponentiation. The difference is an error indicator rather than a rigorous error bound. The numerical tests in this appendix use both fixed frequency-dependent dimensions and this adaptive variant. The pole, subspace dimensions and accuracy must be reconsidered when the model parameters change.

An alternative is direct Pad\'e approximation of the exponential action. Let $r_{a,b}$ be the $[a/b]$ Pad\'e approximant of \cref{sec:cheb}, with $b = a + 1$ and simple poles $\zeta_j$. In contrast to diagonal Pad\'e, this subdiagonal approximant tends to zero as $z \to -\infty$. Its partial-fraction representation is
\[
 r_{a,b}(A)v = \sum_{j=1}^b \gamma_j (A - \zeta_j I)^{-1}v,
 \qquad \gamma_j = \frac{P_a(\zeta_j)}{Q_b'(\zeta_j)}.
\]
For a bucket split into $L$ equal substeps we apply $r_{a,b}(\widetilde A/L)$ repeatedly, retaining its shifted LU factors and restoring the centering phase. This avoids forming the full exponential but needs $b$ factorizations instead of the single one in rational Krylov. For a dense generator this cost is substantial. For the tridiagonal CTMC generator each shifted system is solved in linear time in the number of states. We compare direct Pad\'e actions with rational Krylov and with the dense scaling-and-squaring Pad\'e algorithm in the numerical experiments.

\subsection{Numerical comparisons of exponential actions} \label{sec:krylovnum}

For the driftless cumulative surface we use the rational Arnoldi construction of \cref{sec:krylovdetails}. In the first profile we choose $m = \min(M,18 + \lceil n/12 \rceil)$ for the COS frequency index $n$, with shift $\sigma = 12$ for $n \le 128$ and $\sigma = 24$ otherwise. The second profile increases the dimension to $\min(M,26 + \lceil n/12 \rceil)$. These are empirical choices based on sampled actions, rather than a general error-controlled rule. If $m = M$, we use dense exponentiation. The nonzero-frequency actions are evaluated with the centered generator. In the driftless zero-frequency calculation the Krylov implementation uses diagonal propagation, while the dense reference forms the exponential.

\begin{table}[!htb]
\centering
\caption{Cumulative surface propagation times for dense and rational Krylov exponential actions with the first profile. The last column gives the maximum price difference from dense exponentiation at the same $M$ and $F$. The common spatial setup is excluded.}
\label{tab:krylovfast}
\small
\begin{tabular}{rrrrrrr}
\toprule
$M$ & $F$ & $m_{\max}$ & Dense (s) & Krylov (s) & Ratio & Difference \\
\midrule
64 & 128 & 29 & 1.80 & 0.86 & 2.08 & $1.03 \times 10^{-8}$ \\
96 & 128 & 29 & 5.19 & 1.28 & 4.06 & $3.38 \times 10^{-9}$ \\
128 & 128 & 29 & 12.37 & 2.12 & 5.85 & $5.70 \times 10^{-9}$ \\
128 & 256 & 40 & 24.45 & 5.25 & 4.66 & $5.70 \times 10^{-9}$ \\
\bottomrule
\end{tabular}
\end{table}

\begin{table}[!htb]
\centering
\caption{Results for the larger Krylov subspace. The dense times and the last column are as in \cref{tab:krylovfast}.}
\label{tab:krylovaccurate}
\begin{tabular}{rrrrrr}
\toprule
$M$ & $F$ & $m_{\max}$ & Krylov (s) & Ratio & Difference \\
\midrule
64 & 128 & 37 & 1.18 & 1.53 & $6.99 \times 10^{-14}$ \\
96 & 128 & 37 & 1.78 & 2.92 & $5.82 \times 10^{-13}$ \\
128 & 128 & 37 & 2.83 & 4.37 & $1.72 \times 10^{-12}$ \\
128 & 256 & 48 & 6.70 & 3.65 & $1.72 \times 10^{-12}$ \\
\bottomrule
\end{tabular}
\end{table}

The first profile reduces propagation time by factors between two and six, with maximum changes in the option surface of order $10^{-8}$ or less. The second gives agreement of order $10^{-12}$ while still reducing the propagation time by factors of up to $4.4$. These changes are much smaller than the spatial and inversion discrepancies in the present example. Ordinary polynomial Arnoldi with 40 vectors gives relative action errors of approximately $0.06$ and $0.71$ for $M=64$ and $128$, respectively, at the first bucket and $n=128$. A scaled Taylor exponential-action implementation also takes longer than dense exponentiation for the tested matrices. The stiffness of the generator thus matters when choosing an exponential-action algorithm.

The adaptive variant compares subspaces of dimensions $m$ and $m+4$, and increases the dimension to $m+8$ before using dense exponentiation. At $M=96$, $F=128$ and a relative indicator tolerance of $10^{-8}$, the propagation takes $2.18$ s and uses dense exponentiation for 64 of the 1536 nonzero-frequency actions. Its maximum price difference is $1.16 \times 10^{-13}$. This test does not establish a rigorous a posteriori bound or validate the empirical profiles for all volatility and drift parameters.

\begin{table}[!htb]
\centering
\caption{Cumulative prices for all $36$ contracts with $M = 96$, $F = 256$. Propagation time excludes spatial setup. The last column measures the maximum price difference from the dense exponential at the same resolution.}
\label{tab:padeaction}
\begin{tabular}{l S[table-format=2.2] S[table-format=1.2e-1]}
\toprule
{Exponential action} & {Time (s)} & {Difference} \\
\midrule
Dense scaling-and-squaring Pad\'e & 10.37 & {--} \\
Direct Pad\'e $[4/5]$            & 7.63  & 5.64e-10 \\
Direct Pad\'e $[6/7]$            & 6.65  & 3.49e-9 \\
Rational Krylov                  & 3.27  & 6.14e-8 \\
\bottomrule
\end{tabular}
\end{table}

In \cref{tab:padeaction}, the direct spectral Pad\'e approximants use $L = \max(4,\lceil \pi n_f/24\rceil)$ and $L = \max(4,\lceil \pi n_f/48\rceil)$ substeps, respectively. The fast Krylov dimension and shifts are unchanged from the driftless experiments. Direct Pad\'e is more accurate at this resolution than required by the spatial and Fourier truncation, and faster than dense exponentiation, but slower than rational Krylov. In single-maturity tests with drift, increasing the Krylov dimension to the conservative choice reduced the discrepancy from dense exponentiation to $6.45 \times 10^{-13}$ at $M = 128$, $F = 256$.

\begin{table}[!htb]
\centering
\caption{Cumulative surface cost. $E_\infty$ is the maximum absolute difference from the dense reference in \cref{tab:cumsurface}. Spectral and CTMC times include setup. FD time includes all four grids. The row with $M = 128$, $F = 256$ has the resolution of the reference, so its entry measures only the error of the Krylov action.}
\label{tab:cumcost}
\small
\begin{tabular}{lrr}
\toprule
Method & $E_\infty$ & Time (s) \\
\midrule
Dense spectral, $M = 64$, $F = 128$ & $1.20 \times 10^{-5}$ & 2.19 \\
Krylov spectral, $M = 64$, $F = 128$ & $1.20 \times 10^{-5}$ & 1.26 \\
Dense spectral, $M = 96$, $F = 128$ & $1.86 \times 10^{-6}$ & 5.86 \\
Krylov spectral, $M = 96$, $F = 128$ & $1.86 \times 10^{-6}$ & 1.94 \\
Krylov spectral, $M = 128$, $F = 128$ & $1.07 \times 10^{-6}$ & 3.05 \\
Krylov spectral, $M = 128$, $F = 256$ & $5.70 \times 10^{-9}$ & 6.18 \\
CTMC, $n = 40, 80$ & $4.68 \times 10^{-6}$ & 1.47 \\
CTMC, $n = 80, 160$ & $1.66 \times 10^{-6}$ & 2.88 \\
FD, space-time extrapolation & $2.63 \times 10^{-6}$ & 10.54 \\
\bottomrule
\end{tabular}
\end{table}

The Krylov and CTMC timings are sequential single-threaded measurements on an AMD EPYC 9V74 processor, excluding first-time compilation of numerical kernels. The FD timing is from a separate run of the same experiment and should be treated as indicative. All times include the respective setup costs in \cref{tab:cumcost}. At a maximum surface discrepancy around $2 \times 10^{-6}$, the Krylov calculation takes $1.94$ s, compared with $2.88$ s for spatially extrapolated CTMC, an improvement of about a factor of $1.5$ for the tested configurations. CTMC remains competitive at lower accuracy. In this global Galerkin test, the cumulative improvement is smaller than the gain for consecutive options. Neither comparison establishes superiority over other implementations or over the published CTMC algorithms. The forward implementations in the main text provide a more efficient joint-pricing benchmark.

For completeness, \cref{tab:galerkindrift} reports global Galerkin calculations for the 36-contract surface with nonzero drift of \cref{sec:cumdriftnum}, using the same independent fine FD reference.

\begin{table}[!htb]
\centering
\caption{Global Galerkin--Krylov calculations for the 36 cumulative contracts with nonzero drift. Discrepancies are relative to the fine extrapolated FD surface. Differences below $10^{-6}$ are reported at the agreement threshold. Times include setup and were measured in the same sequential session as \cref{tab:cumdriftcost}.}
\label{tab:galerkindrift}
\begin{tabular}{lrr}
\toprule
Global Galerkin--Krylov & Maximum discrepancy & Time (s) \\
\midrule
$M=64$, $F=128$ & \(5.86 \times 10^{-5}\) & 2.17 \\
$M=96$, $F=192$ & \(3.63 \times 10^{-6}\) & 3.01 \\
$M=128$, $F=192$ & \(1.50 \times 10^{-6}\) & 4.72 \\
$M=128$, $F=256$ & \(1.84 \times 10^{-6}\) & 6.13 \\
$M=192$, $F=384$ & \(< 10^{-6}\) & 19.24 \\
\bottomrule
\end{tabular}
\end{table}

The local Chebyshev construction gives a substantially cheaper propagation at comparable numerical discrepancies. The dense Galerkin experiments are retained to distinguish the improvement due to the spatial representation from the improvement due solely to the exponential-action algorithm.

\section{Proof of \cref{prop:discrete}} \label{app:stability}

\begin{proof}
Let $\phi_j$ be the nonnegative piecewise linear nodal functions on the calendar mesh. For $t = u_i$, the interpolated difference $h(u) - h_i$ for $u \ge t$ is $\sum_{j > i} \phi_j(u) (h_j - h_i)$. In either integral in \eqref{eq:volterra}, integrate by parts once more after subtracting the constant $h_i$. The boundary contribution at $u = t$ vanishes because the interpolant is linear in the first cell and $Q$ has the behavior \eqref{eq:singular}. For either sign define
\[
\gamma_{ij}^\pm = - \int_{(u_i,v_i^\pm]} \phi_j(u) \, \dd_u Q^\pm(u_i,u), \qquad j > i.
\]
These coefficients are nonnegative since $Q^\pm(u_i,\cdot)$ is nonincreasing. Also, since $v_i^\pm \ge u_{i + 1}$, the sum of the nodal functions with $j > i$ grows linearly from zero to one on the first cell and equals one thereafter. Integration by parts gives
\[
\sum_{j > i} \gamma_{ij}^\pm = W_{ii}^\pm - Q^\pm(u_i,v_i^\pm).
\]
In particular, this identity holds when the delayed endpoint is inside a cell. Equation \eqref{eq:backsolve} is therefore equivalent to
\begin{equation} \label{eq:monotonerow}
W_{ii} h_i = d_g^+(u_i,T) + \sum_{j > i} (\gamma_{ij}^+ + \gamma_{ij}^-) h_j.
\end{equation}
The sum of the coefficients of the future values is $W_{ii} - Q^+(u_i,T) - Q^-(u_i,u_i + \ell)$. For nonnegative bounded $g$, positivity of the killed propagator and the definition of $Q^+$ imply
\[
0 \le d_g^+(u_i,T) \le \overline{g} \, d_1^+(u_i,T) \le \overline{g} \, Q^+(u_i,T).
\]
Indeed, the probability of remaining in $D^+$ is no larger than one minus the probability of exiting through $B$, and both vanish at $B$ for positive elapsed time. Backward induction in \eqref{eq:monotonerow} proves the first assertion. Applying the same induction to the difference of two solutions and using the stated bound on the perturbed row gives the second assertion.
\end{proof}

\section{Proofs for the driftless barrier equation} \label{app:wellposed}

Throughout this appendix $b_k \equiv 0$ in every bucket. Positive constants $C$ and $c$ depend only on the model data, $T$, $\ell$ and $g$, and they may change from line to line. We give the arguments for the upper side. The lower side follows by the reflection $s \mapsto 2B - s$. We abbreviate $d = d_+$, $\varsigma(w) = \varsigma(w, B^+)$, $\mathcal V = \mathcal V^+$, $F = F^+$ and $Q = Q^+$. For fixed $t$ the map $u \mapsto \mathcal V(t, u)$ is continuous and strictly increasing, and $\underline\varsigma^2 (u - t) \le \mathcal V(t, u) \le \overline\varsigma^2 (u - t)$. We write $\overline V = \overline\varsigma^2 T$.

\subsection{Brownian motion in a strip} \label{app:strip}

Let $W$ be a standard Brownian motion started at $y \in (0, d)$, and let $\tau_0$ and $\tau_d$ be its hitting times of $0$ and $d$. Put $\mathfrak n_v(z) = (2 \pi v)^{-1/2} e^{-z^2 / (2 v)}$ and $\Psi_d(v; y) = \PP_y(\tau_0 \wedge \tau_d > v)$. Denote by $\mathfrak g_d(v; y)$ and $\mathfrak h_d(v; y)$ the densities in $v$ of $\tau_d$ on $\{\tau_d < \tau_0\}$ and of $\tau_0$ on $\{\tau_0 < \tau_d\}$, and by $p_d(v; y, z)$ the transition density of $W$ killed at $0$ and $d$. By the method of images \cite{BorodinSalminen2002},
\begin{align*}
p_d(v; y, z) &= \sum_{n \in \mathbb Z} \left[ \mathfrak n_v(z - y + 2 n d) - \mathfrak n_v(z + y + 2 n d) \right], \\
\mathfrak h_d(v; y) &= \sum_{n \in \mathbb Z} \frac{y + 2 n d}{v} \, \mathfrak n_v(y + 2 n d), \qquad
\mathfrak g_d(v; y) = \mathfrak h_d(v; d - y).
\end{align*}
Define the boundary derivatives
\begin{align*}
\Theta_d(v) &= \lim_{y \downarrow 0} \frac{\Psi_d(v; y)}{y} = 2 \sum_{n \in \mathbb Z} (-1)^n \mathfrak n_v(n d), \qquad
\Upsilon_d(v) = \lim_{y \downarrow 0} \frac{\mathfrak g_d(v; y)}{y}, \\
\varpi_d(v; z) &= \lim_{y \downarrow 0} \frac{p_d(v; y, z)}{y} = 2 \sum_{n \in \mathbb Z} \frac{z + 2 n d}{v} \, \mathfrak n_v(z + 2 n d),
\end{align*}
and put $\vartheta_d(v) = \Theta_d(v) - \sqrt{2 / (\pi v)} = 4 \sum_{n \ge 1} (-1)^n \mathfrak n_v(n d)$. We use the following elementary facts.
\begin{enumerate}
\item[(F1)] $|\vartheta_d(v)| \le 4 \mathfrak n_v(d)$ for $v > 0$, and $\vartheta_d$ extends to an infinitely differentiable function on $[0, \infty)$ that vanishes at $v = 0$ together with all its derivatives.
\item[(F2)] $\Upsilon_d$ is nonnegative, bounded and infinitely differentiable on $[0, \infty)$, and it vanishes at $v = 0$ together with all its derivatives. Moreover $\int_0^\infty \Upsilon_d(r) \, \dd r = 1/d$ and $\int_0^v \Upsilon_d(r) \, \dd r \le C e^{-d^2 / (4 v)}$ for $v \le \overline V$. The ratio $\mathfrak g_d(v; y) / y$ is bounded for $y \in (0, d/2]$ and $v > 0$, and it converges to $\Upsilon_d(v)$ uniformly in $v$ as $y \downarrow 0$.
\item[(F3)] $0 \le \mathfrak h_d(v; y) / y \le C v^{-3/2}$ for $y \in (0, d/2]$ and $v \le \overline V$, and $\mathfrak h_d(v; y) / y \to -\Theta_d'(v) - \Upsilon_d(v)$ as $y \downarrow 0$ for every $v > 0$.
\end{enumerate}
The bound in (F1) follows from the alternating series. For the smoothness assertions in (F1)--(F3), retain the Gaussian decay in the image index. For $0 < v \le \overline V$ and $0 \le y \le d/2$, the arguments $d - y + 2nd$ have absolute value at least $(1 + |n|)d/4$. The arguments $y \pm 2nd$ with $n \ge 1$ have absolute value at least $nd$. Any fixed mixed derivative in $v$ and $y$ of the corresponding image terms is therefore bounded by an expression of the form
\[
C v^{-m}(1 + |n|)^q \exp\left(-\frac{c(1 + |n|)^2 d^2}{v}\right)
\]
with $c > 0$ and finite $m,q$ depending on the derivative. The same type of bound holds for the nonzero images in $\vartheta_d$. These bounds are summable uniformly on bounded variance-time intervals: splitting the exponential into two factors gives a summable Gaussian in $n$ and a factor tending to zero faster than any power as $v \downarrow 0$. This justifies termwise differentiation, including at $y = 0$, and the flatness of the nonlocal terms at $v = 0$.

Since $\mathfrak g_d(v;0) = 0$, the mean value theorem and these estimates bound $\mathfrak g_d(v;y)/y$ uniformly on $0 < v \le \overline V$ and give uniform convergence to $\Upsilon_d(v)$. At $y = 0$ the arguments of its differentiated image series are $(2n+1)d$. The Gaussian bound, absorbing polynomial factors into the exponential, gives $|\Upsilon_d(v)| \le C e^{-d^2/(4v)}$ for $v \le \overline V$, and hence the stated bound on its integral. The nonzero image pairs in $\mathfrak h_d$ are odd in $y$. After division by $y$ they are bounded by the differentiated Gaussian series, whereas the central term divided by $y$ equals $\mathfrak n_v(y)/v \le (2\pi)^{-1/2}v^{-3/2}$. This proves the bound in (F3).

For variance times bounded away from zero, the Dirichlet expansion
\[
p_d(v;y,z) = \frac{2}{d} \sum_{n = 1}^\infty e^{-n^2\pi^2 v/(2d^2)} \sin\left(\frac{n\pi y}{d}\right) \sin\left(\frac{n\pi z}{d}\right)
\]
can be differentiated termwise, including at the boundaries. Using $|\sin(n\pi y/d)| \le n\pi y/d$ gives an integrable exponential bound at large $v$ for the boundary flux $\mathfrak g_d(v;y)/y$ and uniform convergence to its limit as $y \downarrow 0$. Nonnegativity of $\Upsilon_d$ follows from nonnegativity of $\mathfrak g_d$. The identity $\int_0^\infty \mathfrak g_d(v;y) \, \dd v = y/d$, after division by $y$ and dominated convergence, gives the integral of $\Upsilon_d$. Finally, differentiating the survival identity in $v$ gives $-\partial_v\Psi_d(v;y) = \mathfrak g_d(v;y) + \mathfrak h_d(v;y)$. Dividing by $y$ and taking the boundary limit at fixed $v > 0$ proves the limit in (F3).

\subsection{Strip representation of the kernels}

For fixed $t$ let $w_t(s)$ be the calendar time at which $\mathcal V(t, w_t(s)) = s$. For $w < u$ put $\mathfrak m(w, u) = 1 - F(w, u; B + d)$, and put $\mathfrak m(u, u) = 1$. If $B + d = B_+$, then $\mathfrak m \equiv 1$ and $[P^+_{w,u} \phi](B + d) = 0$ by convention.

\begin{proposition}[Strip representation] \label{prop:strip}
Let $0 \le t < u \le T$ and $x \in (0, d)$. Then
\begin{equation} \label{eq:stripF}
1 - F(t, u; B + x) = \Psi_d(\mathcal V(t, u); x) + \int_t^u \mathfrak g_d(\mathcal V(t, w); x) \, \varsigma^2(w) \, \mathfrak m(w, u) \, \dd w,
\end{equation}
and for every bounded Borel function $\phi$ on $D^+$
\begin{equation} \label{eq:stripP}
[P^+_{t,u} \phi](B + x) = \int_0^d p_d(\mathcal V(t, u); x, z) \, \phi(B + z) \, \dd z + \int_t^u \mathfrak g_d(\mathcal V(t, w); x) \, \varsigma^2(w) \, [P^+_{w,u} \phi](B + d) \, \dd w.
\end{equation}
Consequently
\begin{align}
Q(t, u) &= \Theta_d(\mathcal V(t, u)) + \int_t^u \Upsilon_d(\mathcal V(t, w)) \, \varsigma^2(w) \, \mathfrak m(w, u) \, \dd w, \label{eq:stripQ} \\
d_\phi^+(t, u) &= \int_0^d \varpi_d(\mathcal V(t, u); z) \, \phi(B + z) \, \dd z + \int_t^u \Upsilon_d(\mathcal V(t, w)) \, \varsigma^2(w) \, [P^+_{w,u} \phi](B + d) \, \dd w, \label{eq:stripd}
\end{align}
where $d_\phi^+(t, u) = \partial^+_{\mathrm{in}} [P^+_{t,u} \phi](B)$.
\end{proposition}

\begin{proof}
Let $T_0$ and $T_d$ be the first times after $t$ at which the price reaches $B$ and $B + d$. On $(B, B + d)$ the volatility depends only on calendar time. Hence, up to $T_0 \wedge T_d$, the process $S - B$ equals $x + W_{\mathcal V(t, \cdot)}$ for a standard Brownian motion $W$, since a Wiener integral with a deterministic integrand is a Brownian motion in its own variance clock. Therefore $\PP(T_0 \wedge T_d > u) = \Psi_d(\mathcal V(t, u); x)$, and on $\{T_d < T_0\}$ the variable $\mathcal V(t, T_d)$ has the density $\mathfrak g_d(\cdot\,; x)$. A path that reaches $B$ first by time $u$ has hit $B$. A path that reaches $B + d$ first, at a time $w \le u$, fails to reach $B$ by $u$ with conditional probability $\mathfrak m(w, u)$, by the strong Markov property of the space-time process. The substitution $s = \mathcal V(t, w)$ gives \eqref{eq:stripF}. The same decomposition gives \eqref{eq:stripP}, because on $\{T_0 \wedge T_d > u\}$ the killed propagator integrates $\phi$ against $p_d$. Division by $x$ and the limit $x \downarrow 0$ give \eqref{eq:stripQ} and \eqref{eq:stripd}, by (F2) and dominated convergence. In the first terms $\mathcal V(t, u) > 0$ is fixed and the image series may be differentiated termwise.
\end{proof}

\subsection{Eigenfunction bounds and smoothing}

Let $\Omega$ be one of $D$, $D^+$ and $D^-$. For every bucket $k$ the operator $G_k$ is self-adjoint in $L^2(\Omega, m_k)$ with the domain
\[
\mathcal D_\Omega = \left\{ f \in H^1_0(\Omega) : f' \in H^1(\Omega) \right\},
\]
which does not depend on $k$. Indeed, $G_k$ is associated with the closed form $\int_\Omega f' \bar g' \, \dd s$ on $H^1_0(\Omega)$, and $G_k f = \frac{1}{2} \varsigma_k^2 f''$. Functions in $\mathcal D_\Omega$ are continuously differentiable on the closure of $\Omega$, so they satisfy the matching conditions of \cref{sec:spectral}.

\begin{proposition}[Eigenfunctions and smoothing] \label{prop:eigsmooth}
\leavevmode\newline
\begin{enumerate}
\item[(i)] Uniformly in the bucket $k$ and in $n$, $\mu_n^{(k,\Omega)} \ge c n^2$ and $\| e_n^{(k,\Omega)} \|_\infty \le C$.

\item[(ii)] For $0 \le w < u \le T$ and every bounded Borel $\phi$,
$\| P^\Omega_{w,u} \phi \|_\infty \le C (u - w)^{-1/2} \int_\Omega |\phi(z)| \, \dd z$.

\item[(iii)] For every $\theta_0 > 0$ there is $C(\theta_0)$ such that, whenever $u - w \ge \theta_0$, the function $P^\Omega_{w,u} \phi$ belongs to $\mathcal D_\Omega$, its derivative is Lipschitz continuous, and the Lipschitz constant is at most $C(\theta_0) \| \phi \|_\infty$.
\end{enumerate}
\end{proposition}

\begin{proof}
\leavevmode\newline
(i) The Rayleigh quotient of $-G_k$ is
\[
\int_\Omega |f'|^2 \dd s / \int_\Omega f^2 \, 2 \varsigma_k^{-2} \dd s \ge \frac{1}{2} \underline\varsigma^2 \int_\Omega |f'|^2 \dd s / \int_\Omega f^2 \dd s.
\]
The min-max principle and the Dirichlet eigenvalues $(n \pi / |\Omega|)^2$ of $-\dd^2 / \dd s^2$ give $\mu_n \ge \frac{1}{2} \underline\varsigma^2 (n \pi / |\Omega|)^2$. On layer $i$ of width $w_i$, the eigenfunction is $e_n(s) = A_i \sin(\omega_i (s - Y_{i-1}) + \varphi_i)$ with $\omega_i = \sqrt{2 \mu_n} / \varsigma_{i,k}$, and
\[
\int_{Y_{i-1}}^{Y_i} e_n^2 \dd s \ge A_i^2 (w_i / 2 - 1/(2 \omega_i)).
\]
If $\mu_n \ge \mu^* = 2 \overline\varsigma^2 / w_{\min}^2$, where $w_{\min}$ is the smallest layer width in $\Omega$ after subdivision at $B$, when required, then $\omega_i w_i \ge 2$ for every layer. The normalization in $L^2(\Omega, m_k)$ then gives $1 \ge (2 / \overline\varsigma^2) A_i^2 w_i / 4$, hence $\| e_n \|_\infty^2 \le \max_i A_i^2 \le 2 \overline\varsigma^2 / w_{\min}$. By the lower bound on $\mu_n$, only finitely many indices have $\mu_n < \mu^*$, uniformly in $k$. Their eigenfunctions are continuous, and there are finitely many buckets.

(ii) Within bucket $k$ the killed kernel relative to $m_k$ is $\sum_n e^{-\mu_n \theta} e_n(x) e_n(y)$, and the series converges uniformly for $\theta > 0$. By (i), \[
|P^{(k)}_\theta \phi(x)| \le C \sum_n e^{-c n^2 \theta} \int_\Omega |\phi| \, \dd m_k \le C \theta^{-1/2} \int_\Omega |\phi| \, \dd z.
\]
Each within-bucket propagator is a contraction in $L^\infty$, and it is a contraction in $L^1(\Omega, m_k)$ because its kernel is symmetric and sub-Markov. The measures $m_k$ are comparable to Lebesgue measure. Now $P^\Omega_{w,u}$ is a product of at most $K$ within-bucket propagators, and one of them has a time step $\theta_i \ge (u - w)/K$. Apply the $L^\infty$ contraction to the factors before it in calendar time, the bound just proved to this factor, and the $L^1$ contraction to the factors after it.

(iii) Choose a factor with time step $\theta_i \ge \theta_0 / K$ in bucket $i$, and let $\psi$ be the product of the later factors applied to $\phi$, so that $\| \psi \|_\infty \le \| \phi \|_\infty$. Then $f_1 = P^{(i)}_{\theta_i} \psi$ has the expansion $\sum_n e^{-\mu_n \theta_i} \langle \psi, e_n \rangle e_n$, and $G_i f_1 = -\sum_n \mu_n e^{-\mu_n \theta_i} \langle \psi, e_n \rangle e_n$ converges uniformly. Since $|\langle \psi, e_n \rangle| \le C \| \psi \|_\infty$ by (i), $f_1 \in \mathcal D_\Omega$ and $\| G_i f_1 \|_\infty \le C(\theta_0) \| \phi \|_\infty$. For every bucket $j$ and $f \in \mathcal D_\Omega$, the function $P^{(j)}_\theta f$ belongs to $\mathcal D_\Omega$, and $G_j P^{(j)}_\theta f = P^{(j)}_\theta G_j f$, so $\| G_j P^{(j)}_\theta f \|_\infty \le \| G_j f \|_\infty$. Moreover $G_j f = (\varsigma_j^2 / \varsigma_{j'}^2) G_{j'} f$ layerwise, which changes the bound by at most the factor $(\overline\varsigma / \underline\varsigma)^2$. Applying the earlier factors one by one shows that $f_2 = P^\Omega_{w,u} \phi$ belongs to $\mathcal D_\Omega$ with $\| f_2'' \|_\infty \le C(\theta_0) \| \phi \|_\infty$. Since $f_2'$ is continuous on the closure of $\Omega$, it is Lipschitz with this constant.
\end{proof}

\subsection{Structure and regularity of the kernels}

Put $Q_0(t, u) = \sqrt{2 / (\pi \mathcal V(t, u))}$ and $\mathcal R = Q - Q_0$. By \eqref{eq:stripQ},
\begin{equation} \label{eq:Rrep}
\mathcal R(t, u) = \vartheta_d(\mathcal V(t, u)) + \mathcal J(t, u), \qquad
\mathcal J(t, u) = \int_t^u \Upsilon_d(\mathcal V(t, w)) \, \varsigma^2(w) \, \mathfrak m(w, u) \, \dd w.
\end{equation}

\begin{proposition}[Structure of the kernels] \label{prop:kernelstruct}
\leavevmode
\begin{enumerate}
\item[(a)] $|\mathcal R(t, u)| \le C \exp\left( -d^2 / (4 \overline\varsigma^2 (u - t)) \right)$ for $t < u$.
\item[(b)] For every $t$, the function $\mathcal R(t, \cdot)$ has bounded variation on $(t, T]$. Its total variation on $(t, t + r]$ is at most $C \exp\left( -d^2 / (4 \overline\varsigma^2 r) \right)$. In particular, the sum over both sides of the total variations on $(t, T]$ is bounded by a constant $C_{\mathcal R}$ independent of $t$.
\item[(c)] Let $t < t'$ lie in the closure of one bucket. Then $\sup_{u > t'} |\mathcal R(t, u) - \mathcal R(t', u)|$ and the total variation of $\mathcal R(t, \cdot) - \mathcal R(t', \cdot)$ on $(t', T]$ are at most $C (t' - t)$. If moreover $u \ge t' + \ell/2$, then $|Q(t, u) - Q(t', u)| + |d_g^+(t, u) - d_g^+(t', u)| \le C (t' - t)$.
\item[(d)] If $t + \ell/2 \le u < u' \le T$, then $|Q(t, u') - Q(t, u)| \le C (u' - u)^{1/2}$.
\end{enumerate}
\end{proposition}

\begin{proof}
\leavevmode\newline
(a) By (F1)  in \cref{app:strip}, $|\vartheta_d(\mathcal V)| \le 4 \mathfrak n_{\mathcal V}(d) \le C e^{-d^2 / (4 \mathcal V)}$. By (F2), $0 \le \mathcal J(t, u) \le \int_0^{\mathcal V(t,u)} \Upsilon_d \le C e^{-d^2 / (4 \mathcal V)}$. Finally $\mathcal V(t, u) \le \overline\varsigma^2 (u - t)$.

(b) Since $\mathcal V(t, \cdot)$ is increasing, the variation of $\vartheta_d(\mathcal V(t, \cdot))$ on $(t, t + r]$ is at most $\int_0^{\mathcal V(t, t+r)} |\vartheta_d'| \le C e^{-d^2 / (4 \overline\varsigma^2 r)}$. For $t < u_1 < u_2$,
\[
\mathcal J(t, u_2) - \mathcal J(t, u_1) = \int_{u_1}^{u_2} \Upsilon_d(\mathcal V(t, w)) \varsigma^2(w) \mathfrak m(w, u_2) \, \dd w + \int_t^{u_1} \Upsilon_d(\mathcal V(t, w)) \varsigma^2(w) \left[ \mathfrak m(w, u_2) - \mathfrak m(w, u_1) \right] \dd w.
\]
The first term is nonnegative and the second is nonpositive, because $\mathfrak m(w, \cdot)$ is nonincreasing with values in $[0, 1]$. Summing the absolute values over a partition of $(t, t + r]$ gives at most $2 \int_t^{t+r} \Upsilon_d(\mathcal V(t, w)) \varsigma^2(w) \, \dd w = 2 \int_0^{\mathcal V(t, t+r)} \Upsilon_d$, and (F2) applies.

(c) Let $k$ be the bucket and put $a = \varsigma_k^2(B^+) (t' - t)$, so that $\mathcal V(t, w) = \mathcal V(t', w) + a$ for $w \ge t'$. Let $\Xi(w) = \Upsilon_d(\mathcal V(t, w)) \one_{\{w > t\}} - \Upsilon_d(\mathcal V(t', w)) \one_{\{w > t'\}}$. Then
\[
\int |\Xi(w)| \, \varsigma^2(w) \, \dd w \le \int_0^a \Upsilon_d(r) \, \dd r + \int_0^\infty |\Upsilon_d(r + a) - \Upsilon_d(r)| \, \dd r \le a \left( \| \Upsilon_d \|_\infty + \| \Upsilon_d' \|_{L^1} \right) \le C (t' - t).
\]
Since $\mathcal J(t, u) - \mathcal J(t', u) = \int^u \Xi(w) \varsigma^2(w) \mathfrak m(w, u) \, \dd w$, the supremum of this difference is at most $\int |\Xi| \varsigma^2$. The partition argument of (b) bounds its total variation in $u$ by $2 \int |\Xi| \varsigma^2$. For the first term in \eqref{eq:Rrep}, $|\vartheta_d(\mathcal V(t', u) + a) - \vartheta_d(\mathcal V(t', u))| \le a \| \vartheta_d' \|_\infty$, and the total variation of the difference is at most $\int_0^{\overline V} |\vartheta_d'(r + a) - \vartheta_d'(r)| \, \dd r \le a \| \vartheta_d'' \|_{L^1(0, \overline V)}$. If $u \ge t' + \ell/2$, then $\mathcal V \ge \underline\varsigma^2 \ell / 2$, where $\Theta_d$ is smooth, which gives the bound for $Q$. The bound for $d_g^+$ follows in the same way from \eqref{eq:stripd} with $\phi = g$. There the second term involves the bounded function $w \mapsto [P^+_{w,u} g](B + d)$, and $\partial_v \varpi_d(v; z)$ is bounded and integrable in $z$ for $v \ge \underline\varsigma^2 \ell / 2$.

(d) By \eqref{eq:stripQ},
\begin{align*}
Q(t, u') - Q(t, u) &= \Theta_d(\mathcal V(t, u')) - \Theta_d(\mathcal V(t, u)) + \int_u^{u'} \Upsilon_d(\mathcal V(t, w)) \varsigma^2(w) \mathfrak m(w, u') \, \dd w \\
&- \int_t^u \Upsilon_d(\mathcal V(t, w)) \varsigma^2(w) \left[ \mathfrak m(w, u) - \mathfrak m(w, u') \right] \dd w.
\end{align*}
The first two terms are bounded by $C (u' - u)$, because $\mathcal V(t, u) \ge \underline\varsigma^2 \ell / 2$. In the third term, with $\delta = u' - u$,
\[
\mathfrak m(w, u) - \mathfrak m(w, u') = \PP_{w, B + d}\left( \text{$S$ first reaches $B$ in } (u, u'] \right) = [P^+_{w,u} \phi_\delta](B + d), \qquad \phi_\delta(y) = F(u, u'; y).
\]
On $[u, u']$ the price is a martingale with quadratic variation at most $\overline\varsigma^2 \delta$. A time change and the reflection principle give $\phi_\delta(y) \le 2 \mathcal N(-(y - B) / (\overline\varsigma \sqrt\delta))$, so $\int_{D^+} \phi_\delta \le 2 \overline\varsigma \sqrt{\delta / (2 \pi)}$. By \cref{prop:eigsmooth}(ii), $[P^+_{w,u} \phi_\delta](B + d) \le C \sqrt\delta \, (u - w)^{-1/2}$. Since $\Upsilon_d$ is bounded, the third term is at most $C \sqrt\delta \int_t^u (u - w)^{-1/2} \dd w \le C \sqrt\delta$. If $B + d = B_+$, then $\mathfrak m \equiv 1$ and the third term vanishes.
\end{proof}

\subsection{The Abel operator}

For an interval $\mathcal T = [\underline t, \overline t]$ define the right-sided Abel operator
\[
(\mathcal I \psi)(s) = \int_s^{\overline t} (t - s)^{-1/2} \psi(t) \, \dd t, \qquad s \in \mathcal T.
\]

\begin{proposition} \label{prop:abel}
\leavevmode
\begin{enumerate}
\item[(a)] $\int_s^u (t - s)^{-1/2} (u - t)^{-1/2} \dd t = \pi$ for $s < u$. Consequently $\mathcal I \mathcal I \psi(s) = \pi \int_s^{\overline t} \psi$ for $\psi \in L^1(\mathcal T)$, and $\mathcal I$ is injective on $L^1(\mathcal T)$.
\item[(b)] If $\psi$ is bounded, then $|\mathcal I \psi(s)| \le 2 (\overline t - s)^{1/2} \| \psi \|_\infty$, and $\mathcal I \psi$ is H\"older continuous with exponent $1/2$ and seminorm at most $C \| \psi \|_\infty$.
\item[(c)] If $\psi$ is H\"older continuous on $\mathcal T$ with exponent $\lambda \in (0, 1/2)$, then $\mathcal I \psi(s) = 2 \psi(\overline t) (\overline t - s)^{1/2} + \varrho(s)$, where $\varrho$ is H\"older continuous on $\mathcal T$ with exponent $1/2 + \lambda$ and $\varrho(\overline t) = 0$.
\end{enumerate}
\end{proposition}

\begin{proof}
(a) and (b) are the beta integral $B(1/2,1/2) = \pi$, the semigroup property of the Riemann--Liouville integral and its mapping into H\"older spaces, \cite{SamkoKilbasMarichev1993}. Injectivity follows from (a) by differentiation of $s \mapsto \int_s^{\overline t} \psi$.
(c) Write $\psi = \psi(\overline t) + \widetilde\psi$ with $\widetilde\psi(\overline t) = 0$. The constant gives $2 \psi(\overline t) (\overline t - s)^{1/2}$. After the reflection $t \mapsto \underline t + \overline t - t$, the operator $\mathcal I$ becomes $\sqrt\pi$ times the left-sided Riemann--Liouville integral of order $1/2$, and the Hardy--Littlewood theorem for H\"older spaces, \cite{SamkoKilbasMarichev1993} gives the H\"older continuity of $\mathcal I \widetilde\psi$ with exponent $1/2 + \lambda$.
\end{proof}

\subsection{Reduction on an elementary interval}

Fix an interval $\mathcal T = [\underline t, \overline t] \subset [0, T - \ell]$ that lies in the closure of one bucket $k$ and has length at most $\ell/2$. Let $h$ be continuous on $[\overline t, T]$, and suppose there are $\alpha \in (1/2, 1]$ and $C_h$ with $|h(u) - h(\overline t)| \le C_h (u - \overline t)^\alpha$ for $u \in [\overline t, T]$. For $t \in \mathcal T$, recall $v^+(t) = T$, $v^-(t) = t + \ell$ and $q(t) = Q^+(t, T) + Q^-(t, t + \ell)$. Define
\begin{align}
\mathfrak f_{\mathcal T}(t) &= q(t) h(\overline t) - d_g^+(t, T) - \sum_\pm \int_{(\overline t, v^\pm(t)]} \left( h(u) - h(\overline t) \right) \left( -\dd_u Q^\pm(t, u) \right), \label{eq:fdata} \\
(\mathcal B^{\mathrm r}_{\mathcal T} \phi)(t) &= \sum_\pm \left[ \mathcal R^\pm(t, \overline t) \phi(\overline t) - \int_{(t, \overline t]} \phi(u) \, \dd_u \mathcal R^\pm(t, u) \right], \label{eq:Bremainder}
\end{align}
for bounded Borel $\phi$ on $\mathcal T$, with the convention $\mathcal R^\pm(t, t) = 0$ justified by \cref{prop:kernelstruct}(a). Note that $v^-(t) \ge \overline t + \ell/2$ and that $(\mathcal B^{\mathrm r}_{\mathcal T} \phi)(\overline t) = 0$.

\begin{proposition}[Regularity of the data] \label{prop:datareg}
\leavevmode
\begin{enumerate}
\item[(a)] $\mathfrak f_{\mathcal T}$ is H\"older continuous on $\mathcal T$ with exponent $\lambda = \min(1/2, \alpha - 1/2)$.
\item[(b)] For bounded Borel $\phi$, the function $\mathcal B^{\mathrm r}_{\mathcal T} \phi$ is Lipschitz continuous on $\mathcal T$ with constant $C \| \phi \|_\infty$. If $\phi_1(\overline t) = \phi_2(\overline t)$, then $\| \mathcal B^{\mathrm r}_{\mathcal T} \phi_1 - \mathcal B^{\mathrm r}_{\mathcal T} \phi_2 \|_\infty \le C_{\mathcal R} \| \phi_1 - \phi_2 \|_\infty$.
\end{enumerate}
\end{proposition}

\begin{proof}
\leavevmode

(b) For $t < t'$ in $\mathcal T$,
\[
\mathcal B^{\mathrm r}_{\mathcal T} \phi(t) - \mathcal B^{\mathrm r}_{\mathcal T} \phi(t') = \sum_\pm \left[ \left( \mathcal R^\pm(t, \overline t) - \mathcal R^\pm(t', \overline t) \right) \phi(\overline t) - \int_{(t, t']} \phi \, \dd \mathcal R^\pm(t, \cdot) - \int_{(t', \overline t]} \phi \, \dd \left( \mathcal R^\pm(t, \cdot) - \mathcal R^\pm(t', \cdot) \right) \right],
\]
and \cref{prop:kernelstruct}[(b),(c)] bound the right-hand side by $C \| \phi \|_\infty (t' - t)$. The second statement follows from \cref{prop:kernelstruct}(b).

(a) Let $e(u) = h(u) - h(\overline t)$ and $t < t'$ in $\mathcal T$. By \cref{prop:kernelstruct}[(c),(d)], $|q(t) - q(t')| \le C (t' - t)^{1/2}$ and $|d_g^+(t, T) - d_g^+(t', T)| \le C (t' - t)$. For the upper integral write $Q^+ = Q_0^+ + \mathcal R^+$. The remainder contributes at most $\| e \|_\infty C (t' - t)$ by \cref{prop:kernelstruct}(c). For the principal part, $-\partial_u Q_0^+(t, u) = \frac{1}{2} \sqrt{2/\pi} \, \mathcal V(t, u)^{-3/2} \varsigma^2(u)$ and $\mathcal V(t, u) = \mathcal V(t', u) + a$ with $a = \varsigma_k^2(B^+) (t' - t)$. Hence, using $\mathcal V(t', u) \ge \underline\varsigma^2 (u - \overline t)$,
\[
\left| \mathcal V(t, u)^{-3/2} - \mathcal V(t', u)^{-3/2} \right| \le C \min\left\{ (t' - t) (u - \overline t)^{-5/2}, (u - \overline t)^{-3/2} \right\}.
\]
Multiplying by $|e(u)| \le C_h (u - \overline t)^\alpha$ and integrating over $u > \overline t$ gives at most $C (t' - t)^{\alpha - 1/2}$. The lower integral is treated in the same way, except that its upper limit moves from $t + \ell$ to $t' + \ell$. The resulting extra term is at most $\| e \|_\infty \left( Q^-(t', t + \ell) - Q^-(t', t' + \ell) \right) \le C (t' - t)^{1/2}$ by \cref{prop:kernelstruct}(d), since $t + \ell - t' \ge \ell/2$.
\end{proof}

Put
\[
\mathcal D_{\mathcal T} \phi(t) = (\overline t - t)^{-1/2} \left( \phi(\overline t) - \phi(t) \right) + \frac{1}{2} \int_t^{\overline t} (u - t)^{-3/2} \left( \phi(u) - \phi(t) \right) \dd u, \qquad t \in [\underline t, \overline t).
\]

\begin{proposition}[Reduction to a Volterra equation of the second kind] \label{prop:reduction}
Let $h$ be defined on $\mathcal T$ by $h(s) = h(\overline t) + a (\overline t - s)^{1/2} + h_1(s)$, where $a \in \mathbb R$ and $h_1$ is H\"older continuous on $\mathcal T$ with an exponent greater than $1/2$ and $h_1(\overline t) = 0$. If
\begin{equation} \label{eq:reducedvolterra}
h(s) = h(\overline t) + \frac{1}{\pi c^{(k)}} \, \mathcal I \left[ \mathcal B^{\mathrm r}_{\mathcal T} h - \mathfrak f_{\mathcal T} \right](s), \qquad s \in \mathcal T,
\end{equation}
then $\mathcal B h(t) = d_g^+(t, T)$ for every $t \in [\underline t, \overline t)$.
\end{proposition}

\begin{proof}
For $t \in [\underline t, \overline t)$ the function $h$ is H\"older continuous with an exponent greater than $1/2$ to the right of $t$, so $\mathcal B h(t)$ is well defined. Split the integrals in \eqref{eq:stieltjesbarrier} at $\overline t$, and write $h(t) - h(u) = (h(t) - h(\overline t)) - e(u)$ on $(\overline t, v^\pm(t)]$. This gives
\[
\mathcal B h(t) - d_g^+(t, T) = \mathfrak f_{\mathcal T}(t) - \sum_\pm \left[ Q^\pm(t, \overline t) \left( h(\overline t) - h(t) \right) + \int_{(t, \overline t]} \left( h(u) - h(t) \right) \left( -\dd_u Q^\pm(t, u) \right) \right].
\]
For $t < u$ in $\mathcal T$, $Q_0^\pm(t, u) = \sqrt{2/\pi} \, \varsigma_k(B^\pm)^{-1} (u - t)^{-1/2}$, so the principal parts of the bracket add up to $c^{(k)} \mathcal D_{\mathcal T} h(t)$. Since $\mathcal R^\pm(t, t+) = 0$ by \cref{prop:kernelstruct}(a), an integration by parts turns the remainder parts into $\mathcal B^{\mathrm r}_{\mathcal T} h(t)$. Hence $\mathcal B h(t) - d_g^+(t, T) = -\Phi(t)$ with
\[
\Phi = c^{(k)} \mathcal D_{\mathcal T} h + \mathcal B^{\mathrm r}_{\mathcal T} h - \mathfrak f_{\mathcal T}.
\]
A direct computation gives
\[
\mathcal D_{\mathcal T} \left[ (\overline t - \cdot)^{1/2} \right] = -1 + \frac{1}{2} \int_0^1 y^{-3/2} \left( \sqrt{1 - y} - 1 \right) \dd y = -\pi/2,
\]
and $\mathcal D_{\mathcal T}$ annihilates constants. For a continuously differentiable $h_1$, an integration by parts gives $\mathcal D_{\mathcal T} h_1(t) = \int_t^{\overline t} (u - t)^{-1/2} h_1'(u) \, \dd u$, and \cref{prop:abel}(a) yields $\mathcal I \mathcal D_{\mathcal T} h_1 = \pi (h_1(\overline t) - h_1)$. Since $\mathcal D_{\mathcal T}$ is bounded from H\"older functions with an exponent above $1/2$ into bounded functions, this identity extends to $h_1$ by smooth approximation in a slightly weaker H\"older norm. Altogether, $\mathcal I \mathcal D_{\mathcal T} h = \pi (h(\overline t) - h)$. By \cref{prop:datareg}, $\Phi$ is bounded and continuous on $[\underline t, \overline t)$, and \eqref{eq:reducedvolterra} gives $\mathcal I \Phi = 0$. By \cref{prop:abel}(a), $\Phi = 0$ almost everywhere, hence everywhere on $[\underline t, \overline t)$ by continuity.
\end{proof}

\subsection{The onset of possible knockout}

\begin{proposition}[Boundary limit] \label{prop:stieltjeslimit}
Let $t < v \le T$, and let $e$ be continuous on $[t, v]$ with $|e(u)| \le C_e (u - t)^\alpha$ for some $\alpha > 1/2$. Then
\[
\lim_{x \downarrow 0} \frac{1}{x} \int_{(t, v]} e(u) \, \dd_u F(t, u; B + x) = \int_{(t, v]} e(u) \left( -\dd_u Q(t, u) \right).
\]
\end{proposition}

\begin{proof}
By \eqref{eq:stripF} and the identity in (F3), $F(t, u; B + x) = A_x(u) + N_x(u)$ with
\[
A_x(u) = \int_0^{\mathcal V(t, u)} \mathfrak h_d(r; x) \, \dd r, \qquad
N_x(u) = \int_t^u \mathfrak g_d(\mathcal V(t, w); x) \, \varsigma^2(w) \, F(w, u; B + d) \, \dd w.
\]
By (F3) and dominated convergence, with the integrable bound $C_e (u - t)^{\alpha - 3/2}$, we have
\[
x^{-1} \int e \, \dd A_x \to -\int_{(t, v]} e(u) \left( \Theta_d' + \Upsilon_d \right)(\mathcal V(t, u)) \, \varsigma^2(u) \, \dd u.
\]
Let $\mu_w$ be the measure $\dd_u F(w, u; B + d)$ on $(w, T]$, whose mass is at most one. Then
\[
\dd N_x = \int_t^{\cdot} \mathfrak g_d(\mathcal V(t, w); x) \varsigma^2(w) \mu_w \, \dd w,
\]
and Fubini's theorem gives
\[
\frac{1}{x} \int_{(t, v]} e \, \dd N_x = \int_t^v \frac{\mathfrak g_d(\mathcal V(t, w); x)}{x} \, \varsigma^2(w) \int_{(w, v]} e \, \dd \mu_w \, \dd w \to \int_t^v \Upsilon_d(\mathcal V(t, w)) \, \varsigma^2(w) \int_{(w, v]} e \, \dd \mu_w \, \dd w
\]
by (F2) and dominated convergence. By \eqref{eq:stripQ}, the sum of the two limits equals $\int_{(t, v]} e \, (-\dd_u Q(t, \cdot))$.
\end{proof}

\begin{proposition}[Compatibility at the onset] \label{prop:onsetcompat}
\leavevmode
\begin{enumerate}
\item[(a)] $h^{\mathrm v}$ is Lipschitz continuous on $[T - \ell, T - \ell/2]$.
\item[(b)] If $\overline t = T - \ell$ and $h = h^{\mathrm v}$ on $[T - \ell, T]$, then $\mathfrak f_{\mathcal T}(T - \ell) = d_g^-(T - \ell, T)$.
\end{enumerate}
\end{proposition}

\begin{proof}
\leavevmode
(a) Let $T - \ell \le t < t' \le T - \ell/2$ and $\mathfrak w = P^D_{t',T} g$. By the Markov property, $h^{\mathrm v}(t) = \EE_{t,B}[\mathfrak w(S_{t' \wedge \tau_D})]$, where $\mathfrak w$ vanishes at $B_\pm$. By \cref{prop:eigsmooth}(iii), $\mathfrak w'$ is Lipschitz with a constant $L$ independent of $t'$. Since the stopped price is a martingale, we have
\[
|h^{\mathrm v}(t) - h^{\mathrm v}(t')| \le \frac{1}{2} L \, \EE (S_{t' \wedge \tau_D} - B)^2 \le \frac{1}{2} L \overline\varsigma^2 (t' - t).
\]

(b) Let $t = T - \ell$, so that $v^\pm(t) = T$ and $q(t) = Q^+(t, T) + Q^-(t, T)$. The vanilla value $\mathfrak w = P^D_{t,T} g$ is continuously differentiable at $B$ by \cref{prop:eigsmooth}(iii). Conditioning on the first hitting time of $B$ gives
\[
\mathfrak w(B \pm x) - h^{\mathrm v}(t) = [P^\pm_{t,T} g](B \pm x) - h^{\mathrm v}(t) \left( 1 - F^\pm(t, T; B \pm x) \right) + \int_{(t, T]} \left( h^{\mathrm v}(u) - h^{\mathrm v}(t) \right) \dd_u F^\pm(t, u; B \pm x).
\]
By (a) and \cref{prop:stieltjeslimit}, the inward derivatives are $d_g^\pm(t, T) - h^{\mathrm v}(t) Q^\pm(t, T) + \int_{(t, T]} (h^{\mathrm v}(u) - h^{\mathrm v}(t)) (-\dd_u Q^\pm(t, u))$. Their sum vanishes because $\mathfrak w$ is continuously differentiable at $B$. Comparing with \eqref{eq:fdata} at $t = T - \ell$ gives the claim.
\end{proof}

\subsection{Proof of \texorpdfstring{\Cref{thm:wellposed}}{the well-posedness theorem}} \label{app:proofwellposed}

Fix $\varepsilon \in (0, 1/4)$. Let $C_{\mathcal R}$ be the constant of \cref{prop:kernelstruct}(b), let $\underline c = \min_k c^{(k)}$, and put $\delta_0 = (\pi \underline c / (4 C_{\mathcal R}))^2$. Choose points $T - \ell = \beta_0 > \beta_1 > \dots > \beta_{N_{\mathcal T}} = 0$ that include all bucket endpoints in $[0, T - \ell]$ and satisfy $\beta_{m-1} - \beta_m \le \min(\ell/2, \delta_0)$. Put $\mathcal T_m = [\beta_m, \beta_{m-1}]$. Let $k_m$ be the bucket whose closure contains $\mathcal T_m$, so that $k_1 = k_0$. We prove by induction on $m$ that there is a continuous function $h$ on $[\beta_m, T]$ with the following properties: $h = h^{\mathrm v}$ on $[T - \ell, T]$; $\mathcal B h(t) = d_g^+(t, T)$ for $t \in [\beta_m, T - \ell)$; and $h + C \sqrt{(T - \ell - \cdot)^+}$ is H\"older continuous with exponent $1 - \varepsilon$ on $[\beta_m, T - \ell]$, with $C$ as in the theorem. For $m = 0$ only the first property is required.

Let $m \ge 1$ and $\overline t = \beta_{m-1}$. By \cref{prop:onsetcompat}(a) if $m = 1$, and by the induction hypothesis if $m \ge 2$, there is $C_h$ with $|h(u) - h(\overline t)| \le C_h (u - \overline t)^\alpha$ for $u \in [\overline t, T]$, where $\alpha = 1$ if $m = 1$ and $\alpha = 1 - \varepsilon$ if $m \ge 2$. For $m \ge 2$ we use that $\sqrt{T - \ell - \cdot}$ is Lipschitz near $\overline t \le \beta_1 < T - \ell$. In both cases $\lambda = \min(1/2, \alpha - 1/2) \ge 1/2 - \varepsilon$ in \cref{prop:datareg}.

\paragraph*{Existence on $\mathcal T_m$.} On $X = \{ \phi \in C(\mathcal T_m) : \phi(\overline t) = h(\overline t) \}$ define
\[
\Gamma \phi = h(\overline t) + \frac{1}{\pi c^{(k_m)}} \, \mathcal I \left[ \mathcal B^{\mathrm r}_{\mathcal T_m} \phi - \mathfrak f_{\mathcal T_m} \right].
\]
By \cref{prop:abel}(b) and \cref{prop:datareg}, $\Gamma$ maps $X$ into $X$, and
\[
\| \Gamma \phi_1 - \Gamma \phi_2 \|_\infty \le \frac{2 |\mathcal T_m|^{1/2}}{\pi \underline c} \, C_{\mathcal R} \, \| \phi_1 - \phi_2 \|_\infty \le \frac{1}{2} \| \phi_1 - \phi_2 \|_\infty.
\]
Hence $\Gamma$ has a unique fixed point $h_m \in X$.

\paragraph*{Regularity.} By \cref{prop:datareg}, $\psi = \mathcal B^{\mathrm r}_{\mathcal T_m} h_m - \mathfrak f_{\mathcal T_m}$ is H\"older continuous with exponent $1/2 - \varepsilon$, and $\psi(\overline t) = -\mathfrak f_{\mathcal T_m}(\overline t)$. By \cref{prop:abel}(c),
\[
h_m(s) = h(\overline t) - \frac{2 \mathfrak f_{\mathcal T_m}(\overline t)}{\pi c^{(k_m)}} (\overline t - s)^{1/2} + \frac{\varrho(s)}{\pi c^{(k_m)}},
\]
where $\varrho$ is H\"older continuous with exponent $1 - \varepsilon$ and $\varrho(\overline t) = 0$. If $m \ge 2$, then $\overline t < T - \ell$. The definitions give $\mathcal B h(\overline t) - d_g^+(\overline t, T) = \mathfrak f_{\mathcal T_m}(\overline t)$, and the induction hypothesis gives $\mathcal B h(\overline t) = d_g^+(\overline t, T)$. Hence $\mathfrak f_{\mathcal T_m}(\overline t) = 0$, and $h_m$ is H\"older continuous with exponent $1 - \varepsilon$ on $\mathcal T_m$. If $m = 1$, then $\mathfrak f_{\mathcal T_1}(T - \ell) = d_g^-(T - \ell, T)$ by \cref{prop:onsetcompat}(b). Hence $h_1(s) = h^{\mathrm v}(T - \ell) - C (T - \ell - s)^{1/2} + \varrho(s) / (\pi c^{(k_0)})$.

\paragraph*{The barrier equation.} In both cases $h_m$ has the form required in \cref{prop:reduction}. Extend $h$ by $h_m$ on $\mathcal T_m$. The extension is continuous at $\overline t$, and \cref{prop:reduction} gives $\mathcal B h(t) = d_g^+(t, T)$ for $t \in [\beta_m, \beta_{m-1})$. For $t \ge \beta_{m-1}$ the value $\mathcal B h(t)$ depends only on $h$ on $[t, T]$, which is unchanged. This completes the induction.

After $N_{\mathcal T}$ steps, $h$ is defined on $[0, T]$. For every $t < T - \ell$ it is H\"older continuous with exponent $1 - \varepsilon > 1/2$ to the right of $t$, and it is bounded. Hence $h \in \mathcal H_\ell$ by \eqref{eq:uniformkernelbound}. Uniqueness in $\mathcal H_\ell$ follows from \cref{prop:barriercompare}. The function constructed above therefore does not depend on $\varepsilon$, and properties (i)--(iii) follow because $\varepsilon$ is arbitrary. \hfill $\square$

\subsection{Identification with the probabilistic barrier value}

Let $\widehat h$ denote the solution of \cref{thm:wellposed}. Define $\widehat v^+(t, s)$ and $\widehat v^-(t, s, a)$ by the right-hand sides of \eqref{eq:vplus} and \eqref{eq:vminus} with $\widehat h$ in place of $h$. Let $V(t, s, a)$ denote the probabilistic undiscounted value of a live contract with excursion age $a$, so that $V = v^+$ above $B$, $V = v^-$ below $B$ and $V(t, B, a) = h(t)$, with $V = 0$ after knockout. Define $\widehat V$ in the same way from $\widehat v^\pm$ and $\widehat h$. Fix $\eta \in (0, \ell/2)$. In this subsection the constants $C$ may also depend on $\eta$. For $s \in [0, T - \ell)$ put $e_s(u) = \widehat h(u) - \widehat h(s)$ and
\begin{align*}
\Lambda^+(s) &= d_g^+(s, T) - \widehat h(s) Q^+(s, T) + \int_{(s, T]} e_s(u) \left( -\dd_u Q^+(s, u) \right), \\
\Lambda^-(s) &= -\widehat h(s) Q^-(s, s + \ell) + \int_{(s, s + \ell]} e_s(u) \left( -\dd_u Q^-(s, u) \right).
\end{align*}
By the definition of $\mathcal B$ in \eqref{eq:stieltjesbarrier}, $\Lambda^+(s) + \Lambda^-(s) = d_g^+(s, T) - \mathcal B \widehat h(s) = 0$.

\begin{proposition}[Expansion at the barrier] \label{prop:expansionB}
There is $x_0 > 0$ such that, for $s \in [0, T - \ell - \eta]$, $0 < x \le x_0$ and $0 \le a \le \ell/2$,
\begin{align*}
C x^{3/2} &\ge \left| \widehat v^+(s, B + x) - \widehat h(s) - x \Lambda^+(s) \right| + \left| \widehat v^-(s, B - x, 0) - \widehat h(s) - x \Lambda^-(s) \right|, \\
C x a^{1/2} &\ge \left| \widehat v^-(s, B - x, a) - \widehat v^-(s, B - x, 0) \right|.
\end{align*}
Moreover, $\Lambda^+$ and $\Lambda^-$ are uniformly continuous on $[0, T - \ell - \eta]$.
\end{proposition}

\begin{proof}
For the upper side, \eqref{eq:vplus} with $\widehat h$ gives
\[
\widehat v^+(s, B + x) - \widehat h(s) = [P^+_{s,T} g](B + x) - \widehat h(s) \left( 1 - F^+(s, T; B + x) \right) + \int_{(s, T]} e_s(u) \, \dd_u F^+(s, u; B + x).
\]
By \cref{prop:eigsmooth}(iii) on $D^+$, the function $P^+_{s,T} g$ has a Lipschitz derivative, uniformly in $s \le T - \ell$, and it vanishes at $B$. Hence the first term equals $x \, d_g^+(s, T) + O(x^2)$. With zero drift, \eqref{eq:FfromP} gives $1 - F^+(s, T; B + x) = x / L_+ + [P^+_{s,T} \eta^+](B + x)$, and the same argument together with \eqref{eq:QfromP} gives $x Q^+(s, T) + O(x^2)$. For the third term we follow the proof of \cref{prop:stieltjeslimit}. By \cref{thm:wellposed}(i), $\widehat h$ is H\"older continuous with exponent $3/4$ on $[0, T - \ell - \eta/2]$. Hence $|e_s(u)| \le C (u - s)^{3/4}$ for $u \in (s, T]$, where boundedness of $\widehat h$ is used for $u > T - \ell - \eta/2$. The image series give $|\mathfrak h_d(v; x) / x - \lim_{y \downarrow 0} \mathfrak h_d(v; y) / y| \le C v^{-3/2} \min(1, x^2 / v)$ and $|\mathfrak g_d(v; x) / x - \Upsilon_d(v)| \le C x$ for $v \le \overline V$ and $x \le d/2$. The two error terms in that proof are therefore at most $C x \int_0^T r^{-3/4} \min(1, x^2 / r) \, \dd r + C x^2 \le C x^{3/2}$. The lower side is identical, with $s + \ell < T$ in place of $T$ and without the terminal term.

For the age, \eqref{eq:vminus} gives
\[
\widehat v^-(s, B - x, a) - \widehat v^-(s, B - x, 0) = -\int_{(s + \ell - a, s + \ell]} \widehat h(u) \, \dd_u F^-(s, u; B - x).
\]
Its absolute value is at most $\| \widehat h \|_\infty$ times the increment of $F^-(s, \cdot\,; B - x)$ over an interval of length $a$ that lies at elapsed times of at least $\ell/2$. By \eqref{eq:stripF} for the lower side, this increment consists of an increment of $\Psi_d(\mathcal V(s, \cdot); x)$, which is at most $C x a$, and of an integral term. The argument of \cref{prop:kernelstruct}(d), with $\mathfrak g_d(\cdot\,; x) \le C x$ in place of $\Upsilon_d$, bounds the integral term by $C x (a + a^{1/2})$.

Finally, let $s < s'$ lie in $[0, T - \ell - \eta]$ and in the closure of one bucket, and put $\delta = s' - s$. The terms $d_g^+(\cdot, T)$, $\widehat h \, Q^+(\cdot, T)$ and $\widehat h \, Q^-(\cdot, \cdot + \ell)$ are H\"older continuous by \cref{prop:kernelstruct}(c),(d). For the integral in $\Lambda^+$, split the range at $s'$ and write $e_s = e_{s'} + (\widehat h(s') - \widehat h(s))$ on $(s', T]$. The contribution of $(s, s']$ is at most $C \int_0^\delta r^{3/4} r^{-3/2} \, \dd r = C \delta^{1/4}$. The constant shift contributes
\[
|\widehat h(s') - \widehat h(s)| (Q^+(s, s') - Q^+(s, T)) \le C \delta^{3/4} \delta^{-1/2}.
\]
The change of the kernel from $Q^+(s, \cdot)$ to $Q^+(s', \cdot)$ on $(s', T]$ contributes at most $C \delta^{1/4}$, by the argument in the proof of \cref{prop:datareg}(a) with $s'$ in place of $\overline t$. The same holds for $\Lambda^-$, where the moving upper limit is controlled by \cref{prop:kernelstruct}(d). Since there are finitely many buckets, $\Lambda^\pm$ are uniformly continuous.
\end{proof}

\begin{proposition}[Near the cutoff] \label{prop:nearcutoff}
Let $h$ be the probabilistic barrier value. For $\max(0, T - 3\ell/2) < t < T - \ell$,
\[
|h(t) - h^{\mathrm v}(t)| + |\widehat h(t) - h^{\mathrm v}(t)| \le C \sqrt{T - \ell - t}.
\]
\end{proposition}

\begin{proof}
Start at $B$ at time $t$ with zero age. A knockout by time $T$ requires an excursion below $B$ that starts at some $u \in [t, T - \ell]$ and stays below $B$ on $(u, u + \ell]$. Since $u + \ell \ge t + \ell > T - \ell/2$, such an excursion covers $[T - \ell, T - \ell/2]$. Hence the knockout probability is at most
\[
\EE_{t,B} \left[ \one_{\{S_{T - \ell} < B\}} \left( 1 - F^-(T - \ell, T - \ell/2; S_{T - \ell}) \right) \right] \le C \, \EE_{t,B} |S_{T - \ell} - B| \le C \overline\varsigma \sqrt{T - \ell - t},
\]
by \eqref{eq:uniformkernelbound} for $|S_{T - \ell} - B| < d_-$ and by the trivial bound $1 \le |S_{T - \ell} - B| / d_-$ otherwise. Since $h(t)$ and $h^{\mathrm v}(t)$ differ only on the knockout event, $|h(t) - h^{\mathrm v}(t)| \le \| g \|_\infty C \sqrt{T - \ell - t}$. The bound for $\widehat h$ follows from \cref{thm:wellposed}(ii) and \cref{prop:onsetcompat}(a).
\end{proof}

For $\rho \in (0, \min(d_+, d_-))$ and a start at $B$ at time $t \le T - \ell - \eta$ with zero age, let $\sigma_\rho$ be the minimum of $t + \eta/2$ and the first exit time of the price from $(B - \rho, B + \rho)$, and let $a_\rho$ be the excursion age at $\sigma_\rho$. Since $a_\rho \le \eta/2 < \ell$, no knockout occurs before $\sigma_\rho$.

\begin{proposition}[Consistency at the barrier] \label{prop:consistency}
As $\rho \downarrow 0$,
\[
\sup_{t \in [0, T - \ell - \eta]} \left| \widehat h(t) - \EE_{t,B} \left[ \widehat V(\sigma_\rho, S_{\sigma_\rho}, a_\rho) \right] \right| = o(\rho).
\]
\end{proposition}

\begin{proof}
With zero drift the price is a martingale. Applying the stopped It\^o formula to $(S - B)^2$ gives
\[
\underline\varsigma^2 \EE_{t,B}(\sigma_\rho - t) \le \EE_{t,B}(S_{\sigma_\rho} - B)^2 \le \rho^2.
\]
Consequently, the probability of not leaving $(B - \rho,B + \rho)$ before $t + \eta/2$ is at most $C \rho^2$. By the martingale property, the probabilities of reaching either exit point before this time are both $1/2 + O(\rho^2)$. On the event of no exit we use the boundedness of $\widehat V$ and $\widehat h$. On its complement, $\sigma_\rho \le T - \ell - \eta/2$ and $a_\rho \le \sigma_\rho - t$, and \cref{prop:expansionB}, applied with $\eta/2$ in place of $\eta$, gives
\[
\widehat V(\sigma_\rho, S_{\sigma_\rho}, a_\rho) - \widehat h(t) = \widehat h(\sigma_\rho) - \widehat h(t) + \rho \Lambda^\pm(\sigma_\rho) + O(\rho^{3/2}) + O\left( \rho (\sigma_\rho - t)^{1/2} \right),
\]
with the sign of the exit. Since $\EE(\sigma_\rho - t) \le \rho^2 / \underline\varsigma^2$, the H\"older continuity of $\widehat h$ with exponent $3/4$ gives $\EE |\widehat h(\sigma_\rho) - \widehat h(t)| \le C (\EE(\sigma_\rho - t))^{3/4} \le C \rho^{3/2}$. Let $\omega$ be a common modulus of continuity of $\Lambda^\pm$ on $[0, T - \ell - \eta/2]$. Then
\[
\rho \, \EE \left[ \Lambda^+(\sigma_\rho) \one_{\{\text{up}\}} + \Lambda^-(\sigma_\rho) \one_{\{\text{down}\}} \right] = \frac{\rho}{2} \left( \Lambda^+(t) + \Lambda^-(t) \right) + O\left( \rho \, \EE \, \omega(\sigma_\rho - t) \right) = o(\rho),
\]
because $\Lambda^+ + \Lambda^- = 0$ and $\sigma_\rho - t \to 0$ in probability, uniformly in $t$. The remaining terms are $O(\rho^{3/2})$.
\end{proof}

\subsection{Proof of \texorpdfstring{\Cref{thm:identification}}{the identification theorem}} \label{app:proofident}

Let $h$ be the probabilistic barrier value and $D = h - \widehat h$. This is a bounded Borel function on $[0, T]$ that vanishes on $[T - \ell, T]$. By the strong Markov property the probabilistic values satisfy \eqref{eq:vplus} and \eqref{eq:vminus}, and $\widehat v^\pm$ satisfy them with $\widehat h$ by definition. Subtracting,
\begin{align*}
V(s, B + x) - \widehat V(s, B + x) &= \EE_{s, B + x} \left[ D(\tau_B) ; \tau_B \le T, \ \tau_B < \tau_{B_+} \right], \\
V(s, B - x, a) - \widehat V(s, B - x, a) &= \EE_{s, B - x} \left[ D(\tau_B) ; \tau_B \le \min(s + \ell - a, T), \ \tau_B < \tau_{B_-} \right],
\end{align*}
where $\tau_B$ and $\tau_{B_\pm}$ are the first hitting times of $B$ and of the outer barriers after $s$. With zero drift the price is a martingale. The affine function equal to one at $B$ and zero at $B_\pm$ is nonnegative on $D^\pm$ and is a martingale along the price stopped on exit. Optional stopping at the first exit or at $v$, whichever comes first, yields
\[
\PP_{s,B \pm x}(\tau_B \le v,\ \tau_B < \tau_{B_\pm}) \le 1 - \frac{x}{L_\pm}, \qquad s \le v \le T.
\] Put $\overline L = \max(L_+, L_-)$ and $M = \sup_{[0, T]} D$.

Suppose $M > 0$. By \cref{prop:nearcutoff}, we may choose $\eta \in (0, \ell/2)$ such that $|D| < M/2$ on $(T - \ell - \eta, T - \ell)$, so that $M = \sup_{[0, T - \ell - \eta]} D$. Let $t \in [0, T - \ell - \eta]$ and $\rho > 0$. By the strong Markov property at $\sigma_\rho$, $h(t) = \EE_{t,B} [ V(\sigma_\rho, S_{\sigma_\rho}, a_\rho) ]$. Hence
\[
D(t) = \EE_{t,B} \left[ (V - \widehat V)(\sigma_\rho, S_{\sigma_\rho}, a_\rho) \right] + \EE_{t,B} \left[ \widehat V(\sigma_\rho, S_{\sigma_\rho}, a_\rho) \right] - \widehat h(t) \le M \left( 1 - \frac{\rho}{\overline L} \right) + C M \rho^2 + o(\rho),
\]
by the representation of $V - \widehat V$ above at the exit points, by the bound $V - \widehat V \le M$ on the event of no exit, whose probability is at most $C \rho^2$, and by \cref{prop:consistency}. The term $o(\rho)$ is uniform in $t$. Taking the supremum over $t \in [0, T - \ell - \eta]$ gives $M \rho / \overline L \le o(\rho)$, which is impossible for small $\rho$. Hence $M \le 0$. The same argument applied to $-D$ gives $D \ge 0$. Therefore $h = \widehat h$, and $V = \widehat V$ by the representations above.

Finally, let $t < T - \ell$ and choose $\eta < T - \ell - t$. Since $V = \widehat V$, \cref{prop:expansionB} shows that the inward derivatives of $v^+(t, \cdot)$ and $v^-(t, \cdot, 0)$ at $B$ exist and equal $\Lambda^+(t)$ and $\Lambda^-(t)$. Their sum vanishes, which is \eqref{eq:matching}. \hfill $\square$

\end{document}